\documentclass[preprint,12pt,authoryear]{elsarticle}
\usepackage{amsmath,amssymb}
\usepackage{booktabs}
\usepackage{xcolor}
\usepackage{graphicx}
\usepackage{xurl}
\usepackage[hidelinks]{hyperref}
\usepackage{etoolbox}
\AtBeginEnvironment{tabular}{\selectfont}

\journal{Journal of Systems and Software}

\expandafter\newcommand\csname mc@H3-n-cells\endcsname{275}
\expandafter\newcommand\csname mc@H3-ols-ci-hi\endcsname{0.665}
\expandafter\newcommand\csname mc@H3-ols-ci-lo\endcsname{0.287}
\expandafter\newcommand\csname mc@H3-ols-slope\endcsname{0.475}
\expandafter\newcommand\csname mc@H3-spearman-ci-hi\endcsname{0.572}
\expandafter\newcommand\csname mc@H3-spearman-ci-lo\endcsname{0.111}
\expandafter\newcommand\csname mc@H3-spearman-rho\endcsname{0.359}
\expandafter\newcommand\csname mc@H3-strict-excluded-n-cells\endcsname{272}
\expandafter\newcommand\csname mc@H3-strict-excluded-spearman-ci-hi\endcsname{0.596}
\expandafter\newcommand\csname mc@H3-strict-excluded-spearman-ci-lo\endcsname{0.111}
\expandafter\newcommand\csname mc@H3-strict-excluded-spearman-rho\endcsname{0.370}
\expandafter\newcommand\csname mc@H3-verdict-flip-closed-set-kmeans-reversals\endcsname{4}
\expandafter\newcommand\csname mc@H3-verdict-flip-configurations-compared\endcsname{6}
\expandafter\newcommand\csname mc@H3-verdict-flip-counted-pairs\endcsname{6/14 (0.429)}
\expandafter\newcommand\csname mc@H3-verdict-flip-near-tie-reversals\endcsname{2}
\expandafter\newcommand\csname mc@H3-verdict-flip-rate\endcsname{0.429}
\expandafter\newcommand\csname mc@T3-oracle-rho-0.0-collateral-damage-count\endcsname{1527}
\expandafter\newcommand\csname mc@T3-oracle-rho-0.0-heldout-pass-rate\endcsname{389/450 (86.4\%)}
\expandafter\newcommand\csname mc@T3-oracle-rho-0.0-strict-excluded-heldout-pass-rate\endcsname{389/439 (88.6\%)}
\expandafter\newcommand\csname mc@T3-oracle-rho-0.0-wilson-hi\endcsname{0.893}
\expandafter\newcommand\csname mc@T3-oracle-rho-0.0-wilson-lo\endcsname{0.830}
\expandafter\newcommand\csname mc@T4-avg-linkage-support-floor-rho-0.4-collateral-damage-count\endcsname{27}
\expandafter\newcommand\csname mc@T4-avg-linkage-support-floor-rho-0.4-heldout-pass-rate\endcsname{313/360 (86.9\%)}
\expandafter\newcommand\csname mc@T4-avg-linkage-support-floor-rho-0.4-strict-excluded-heldout-pass-rate\endcsname{313/341 (91.8\%)}
\expandafter\newcommand\csname mc@T4-avg-linkage-support-floor-rho-0.4-wilson-hi\endcsname{0.900}
\expandafter\newcommand\csname mc@T4-avg-linkage-support-floor-rho-0.4-wilson-lo\endcsname{0.831}
\expandafter\newcommand\csname mc@T4-closed-set-kmeans-oraclek-rho-0.4-collateral-damage-count\endcsname{39}
\expandafter\newcommand\csname mc@T4-closed-set-kmeans-oraclek-rho-0.4-heldout-pass-rate\endcsname{294/360 (81.7\%)}
\expandafter\newcommand\csname mc@T4-closed-set-kmeans-oraclek-rho-0.4-strict-excluded-heldout-pass-rate\endcsname{294/348 (84.5\%)}
\expandafter\newcommand\csname mc@T4-closed-set-kmeans-oraclek-rho-0.4-wilson-hi\endcsname{0.853}
\expandafter\newcommand\csname mc@T4-closed-set-kmeans-oraclek-rho-0.4-wilson-lo\endcsname{0.773}
\expandafter\newcommand\csname mc@T4-hybrid-signature-skeleton-rho-0.4-collateral-damage-count\endcsname{30}
\expandafter\newcommand\csname mc@T4-hybrid-signature-skeleton-rho-0.4-heldout-pass-rate\endcsname{271/330 (82.1\%)}
\expandafter\newcommand\csname mc@T4-hybrid-signature-skeleton-rho-0.4-strict-excluded-heldout-pass-rate\endcsname{271/318 (85.2\%)}
\expandafter\newcommand\csname mc@T4-hybrid-signature-skeleton-rho-0.4-wilson-hi\endcsname{0.859}
\expandafter\newcommand\csname mc@T4-hybrid-signature-skeleton-rho-0.4-wilson-lo\endcsname{0.776}
\expandafter\newcommand\csname mc@T4-structural-cosine-rho-0.4-collateral-damage-count\endcsname{39}
\expandafter\newcommand\csname mc@T4-structural-cosine-rho-0.4-heldout-pass-rate\endcsname{255/345 (73.9\%)}
\expandafter\newcommand\csname mc@T4-structural-cosine-rho-0.4-strict-excluded-heldout-pass-rate\endcsname{255/336 (75.9\%)}
\expandafter\newcommand\csname mc@T4-structural-cosine-rho-0.4-wilson-hi\endcsname{0.783}
\expandafter\newcommand\csname mc@T4-structural-cosine-rho-0.4-wilson-lo\endcsname{0.690}
\expandafter\newcommand\csname mc@T5-closed-set-kmeans-oraclek-rho-0.2-collateral-damage-count\endcsname{15}
\expandafter\newcommand\csname mc@T5-closed-set-kmeans-oraclek-rho-0.2-heldout-pass-rate\endcsname{116/130 (89.2\%)}
\expandafter\newcommand\csname mc@T5-closed-set-kmeans-oraclek-rho-0.2-strict-excluded-heldout-pass-rate\endcsname{116/128 (90.6\%)}
\expandafter\newcommand\csname mc@T5-closed-set-kmeans-oraclek-rho-0.2-wilson-hi\endcsname{0.935}
\expandafter\newcommand\csname mc@T5-closed-set-kmeans-oraclek-rho-0.2-wilson-lo\endcsname{0.827}
\expandafter\newcommand\csname mc@T5-closed-set-kmeans-oraclek-rho-0.6-collateral-damage-count\endcsname{9}
\expandafter\newcommand\csname mc@T5-closed-set-kmeans-oraclek-rho-0.6-heldout-pass-rate\endcsname{76/100 (76.0\%)}
\expandafter\newcommand\csname mc@T5-closed-set-kmeans-oraclek-rho-0.6-strict-excluded-heldout-pass-rate\endcsname{76/93 (81.7\%)}
\expandafter\newcommand\csname mc@T5-closed-set-kmeans-oraclek-rho-0.6-wilson-hi\endcsname{0.833}
\expandafter\newcommand\csname mc@T5-closed-set-kmeans-oraclek-rho-0.6-wilson-lo\endcsname{0.668}
\expandafter\newcommand\csname mc@T5-hybrid-signature-skeleton-rho-0.2-collateral-damage-count\endcsname{15}
\expandafter\newcommand\csname mc@T5-hybrid-signature-skeleton-rho-0.2-heldout-pass-rate\endcsname{95/110 (86.4\%)}
\expandafter\newcommand\csname mc@T5-hybrid-signature-skeleton-rho-0.2-strict-excluded-heldout-pass-rate\endcsname{95/110 (86.4\%)}
\expandafter\newcommand\csname mc@T5-hybrid-signature-skeleton-rho-0.2-wilson-hi\endcsname{0.916}
\expandafter\newcommand\csname mc@T5-hybrid-signature-skeleton-rho-0.2-wilson-lo\endcsname{0.787}
\expandafter\newcommand\csname mc@T5-hybrid-signature-skeleton-rho-0.6-collateral-damage-count\endcsname{15}
\expandafter\newcommand\csname mc@T5-hybrid-signature-skeleton-rho-0.6-heldout-pass-rate\endcsname{86/115 (74.8\%)}
\expandafter\newcommand\csname mc@T5-hybrid-signature-skeleton-rho-0.6-strict-excluded-heldout-pass-rate\endcsname{86/110 (78.2\%)}
\expandafter\newcommand\csname mc@T5-hybrid-signature-skeleton-rho-0.6-wilson-hi\endcsname{0.818}
\expandafter\newcommand\csname mc@T5-hybrid-signature-skeleton-rho-0.6-wilson-lo\endcsname{0.661}
\expandafter\newcommand\csname mc@T5-structural-cosine-rho-0.2-collateral-damage-count\endcsname{15}
\expandafter\newcommand\csname mc@T5-structural-cosine-rho-0.2-heldout-pass-rate\endcsname{78/110 (70.9\%)}
\expandafter\newcommand\csname mc@T5-structural-cosine-rho-0.2-strict-excluded-heldout-pass-rate\endcsname{78/110 (70.9\%)}
\expandafter\newcommand\csname mc@T5-structural-cosine-rho-0.2-wilson-hi\endcsname{0.786}
\expandafter\newcommand\csname mc@T5-structural-cosine-rho-0.2-wilson-lo\endcsname{0.618}
\expandafter\newcommand\csname mc@T5-structural-cosine-rho-0.6-collateral-damage-count\endcsname{15}
\expandafter\newcommand\csname mc@T5-structural-cosine-rho-0.6-heldout-pass-rate\endcsname{85/115 (73.9\%)}
\expandafter\newcommand\csname mc@T5-structural-cosine-rho-0.6-strict-excluded-heldout-pass-rate\endcsname{85/113 (75.2\%)}
\expandafter\newcommand\csname mc@T5-structural-cosine-rho-0.6-wilson-hi\endcsname{0.811}
\expandafter\newcommand\csname mc@T5-structural-cosine-rho-0.6-wilson-lo\endcsname{0.652}
\expandafter\newcommand\csname mc@T6-no-discovery-control-rho-0.0-collateral-damage-count\endcsname{510}
\expandafter\newcommand\csname mc@T6-no-discovery-control-rho-0.0-heldout-pass-rate\endcsname{83/150 (55.3\%)}
\expandafter\newcommand\csname mc@T6-no-discovery-control-rho-0.0-strict-excluded-heldout-pass-rate\endcsname{83/147 (56.5\%)}
\expandafter\newcommand\csname mc@T6-no-discovery-control-rho-0.0-wilson-hi\endcsname{0.631}
\expandafter\newcommand\csname mc@T6-no-discovery-control-rho-0.0-wilson-lo\endcsname{0.473}
\expandafter\newcommand\csname mc@T7-full-agent-damage-events\endcsname{942}
\expandafter\newcommand\csname mc@T7-full-agent-damage-runs\endcsname{6}
\expandafter\newcommand\csname mc@T7-full-agent-heldout-pass-rate\endcsname{134/150 (89.3\%)}
\expandafter\newcommand\csname mc@T7-full-agent-strengthened-heldout-pass-rate\endcsname{134/150 (89.3\%)}
\expandafter\newcommand\csname mc@T8-no-filter-control-rho-0.4-collateral-damage-count\endcsname{0}
\expandafter\newcommand\csname mc@T8-no-filter-control-rho-0.4-heldout-pass-rate\endcsname{84/115 (73.0\%)}
\expandafter\newcommand\csname mc@T8-no-filter-control-rho-0.4-strict-excluded-heldout-pass-rate\endcsname{84/105 (80.0\%)}
\expandafter\newcommand\csname mc@T8-no-filter-control-rho-0.4-wilson-hi\endcsname{0.803}
\expandafter\newcommand\csname mc@T8-no-filter-control-rho-0.4-wilson-lo\endcsname{0.643}
\expandafter\newcommand\csname mc@T9-compilability-guided-filter-rho-0.4-collateral-damage-count\endcsname{3}
\expandafter\newcommand\csname mc@T9-compilability-guided-filter-rho-0.4-heldout-pass-rate\endcsname{80/115 (69.6\%)}
\expandafter\newcommand\csname mc@T9-compilability-guided-filter-rho-0.4-strict-excluded-heldout-pass-rate\endcsname{80/105 (76.2\%)}
\expandafter\newcommand\csname mc@T9-compilability-guided-filter-rho-0.4-wilson-hi\endcsname{0.772}
\expandafter\newcommand\csname mc@T9-compilability-guided-filter-rho-0.4-wilson-lo\endcsname{0.606}
\expandafter\newcommand\csname mc@adversarial-slice-arms-checked\endcsname{10}
\expandafter\newcommand\csname mc@adversarial-slice-co-merge-arms\endcsname{llm-signature and whole-log process mining, each at all three ratios; no other arm co-clusters the pair}
\expandafter\newcommand\csname mc@adversarial-slice-co-merge-cells\endcsname{6}
\expandafter\newcommand\csname mc@adversarial-slice-llm-signature-2a163ab-rho-0.2-b-cubed\endcsname{0.383}
\expandafter\newcommand\csname mc@adversarial-slice-llm-signature-2a163ab-rho-0.4-b-cubed\endcsname{0.140}
\expandafter\newcommand\csname mc@adversarial-slice-llm-signature-2a163ab-rho-0.6-b-cubed\endcsname{0.125}
\expandafter\newcommand\csname mc@adversarial-slice-llm-signature-d0b1f43-rho-0.2-b-cubed\endcsname{0.144}
\expandafter\newcommand\csname mc@adversarial-slice-llm-signature-d0b1f43-rho-0.4-b-cubed\endcsname{0.140}
\expandafter\newcommand\csname mc@adversarial-slice-llm-signature-d0b1f43-rho-0.6-b-cubed\endcsname{0.125}
\expandafter\newcommand\csname mc@adversarial-slice-pair\endcsname{2a163ab + d0b1f43 (phone/venmo)}
\expandafter\newcommand\csname mc@adversarial-slice-structural-cosine-2a163ab-rho-0.2-b-cubed\endcsname{1.000}
\expandafter\newcommand\csname mc@adversarial-slice-structural-cosine-2a163ab-rho-0.4-b-cubed\endcsname{1.000}
\expandafter\newcommand\csname mc@adversarial-slice-structural-cosine-2a163ab-rho-0.6-b-cubed\endcsname{1.000}
\expandafter\newcommand\csname mc@adversarial-slice-structural-cosine-d0b1f43-rho-0.2-b-cubed\endcsname{0.175}
\expandafter\newcommand\csname mc@adversarial-slice-structural-cosine-d0b1f43-rho-0.4-b-cubed\endcsname{0.134}
\expandafter\newcommand\csname mc@adversarial-slice-structural-cosine-d0b1f43-rho-0.6-b-cubed\endcsname{0.237}
\expandafter\newcommand\csname mc@adversarial-slice-surface-bge-hdbscan-2a163ab-rho-0.2-b-cubed\endcsname{0.667}
\expandafter\newcommand\csname mc@adversarial-slice-surface-bge-hdbscan-2a163ab-rho-0.4-b-cubed\endcsname{0.667}
\expandafter\newcommand\csname mc@adversarial-slice-surface-bge-hdbscan-2a163ab-rho-0.6-b-cubed\endcsname{0.667}
\expandafter\newcommand\csname mc@adversarial-slice-surface-bge-hdbscan-d0b1f43-rho-0.2-b-cubed\endcsname{0.889}
\expandafter\newcommand\csname mc@adversarial-slice-surface-bge-hdbscan-d0b1f43-rho-0.4-b-cubed\endcsname{0.667}
\expandafter\newcommand\csname mc@adversarial-slice-surface-bge-hdbscan-d0b1f43-rho-0.6-b-cubed\endcsname{0.667}

\expandafter\newcommand\csname mc@audit-oracle-damage-family-60d0b5b\endcsname{42}
\expandafter\newcommand\csname mc@audit-oracle-damage-family-68ee2c9\endcsname{1485}

\expandafter\newcommand\csname mc@clustered-H2a-rho-0.2-open-minus-closed-ci-hi\endcsname{0.067}
\expandafter\newcommand\csname mc@clustered-H2a-rho-0.2-open-minus-closed-ci-lo\endcsname{-0.190}
\expandafter\newcommand\csname mc@clustered-H2a-rho-0.4-open-minus-closed-ci-hi\endcsname{0.043}
\expandafter\newcommand\csname mc@clustered-H2a-rho-0.4-open-minus-closed-ci-lo\endcsname{-0.207}
\expandafter\newcommand\csname mc@clustered-H2a-rho-0.6-open-minus-closed-ci-hi\endcsname{0.211}
\expandafter\newcommand\csname mc@clustered-H2a-rho-0.6-open-minus-closed-ci-lo\endcsname{-0.211}
\expandafter\newcommand\csname mc@clustered-contrast-cosine-rho0.2-minus-rho0.6-ci-hi\endcsname{0.109}
\expandafter\newcommand\csname mc@clustered-contrast-cosine-rho0.2-minus-rho0.6-ci-lo\endcsname{-0.200}
\expandafter\newcommand\csname mc@clustered-contrast-hybrid-minus-oracle-ci-hi\endcsname{0.048}
\expandafter\newcommand\csname mc@clustered-contrast-hybrid-minus-oracle-ci-lo\endcsname{-0.212}
\expandafter\newcommand\csname mc@clustered-contrast-structural-minus-guided-filter-ci-hi\endcsname{0.191}
\expandafter\newcommand\csname mc@clustered-contrast-structural-minus-guided-filter-ci-lo\endcsname{-0.104}
\expandafter\newcommand\csname mc@clustered-contrast-structural-minus-hybrid-ci-hi\endcsname{-0.003}
\expandafter\newcommand\csname mc@clustered-contrast-structural-minus-hybrid-ci-lo\endcsname{-0.095}
\expandafter\newcommand\csname mc@clustered-contrast-structural-minus-no-filter-ci-hi\endcsname{0.165}
\expandafter\newcommand\csname mc@clustered-contrast-structural-minus-no-filter-ci-lo\endcsname{-0.148}
\expandafter\newcommand\csname mc@clustered-contrast-structural-minus-single-trace-ci-hi\endcsname{0.348}
\expandafter\newcommand\csname mc@clustered-contrast-structural-minus-single-trace-ci-lo\endcsname{-0.009}
\expandafter\newcommand\csname mc@contrast-T4-hybrid-vs-T3-oracle-ci-hi\endcsname{-0.009}
\expandafter\newcommand\csname mc@contrast-T4-hybrid-vs-T3-oracle-ci-lo\endcsname{-0.136}
\expandafter\newcommand\csname mc@contrast-T4-hybrid-vs-T3-oracle-mean-delta\endcsname{-0.070}
\expandafter\newcommand\csname mc@contrast-T4-hybrid-vs-T3-oracle-n-pairs\endcsname{110}
\expandafter\newcommand\csname mc@contrast-T4-hybrid-vs-T3-oracle-p-holm\endcsname{0.156}
\expandafter\newcommand\csname mc@contrast-T4-hybrid-vs-T3-oracle-p-value\endcsname{0.039}
\expandafter\newcommand\csname mc@contrast-T4-structural-vs-T6-no-discovery-ci-hi\endcsname{0.270}
\expandafter\newcommand\csname mc@contrast-T4-structural-vs-T6-no-discovery-ci-lo\endcsname{0.078}
\expandafter\newcommand\csname mc@contrast-T4-structural-vs-T6-no-discovery-mean-delta\endcsname{0.174}
\expandafter\newcommand\csname mc@contrast-T4-structural-vs-T6-no-discovery-n-pairs\endcsname{115}
\expandafter\newcommand\csname mc@contrast-T4-structural-vs-T6-no-discovery-p-holm\endcsname{0.001}
\expandafter\newcommand\csname mc@contrast-T4-structural-vs-T6-no-discovery-p-value\endcsname{0.000}
\expandafter\newcommand\csname mc@contrast-T4-structural-vs-T8-no-filter-ci-hi\endcsname{0.055}
\expandafter\newcommand\csname mc@contrast-T4-structural-vs-T8-no-filter-ci-lo\endcsname{-0.038}
\expandafter\newcommand\csname mc@contrast-T4-structural-vs-T8-no-filter-mean-delta\endcsname{0.009}
\expandafter\newcommand\csname mc@contrast-T4-structural-vs-T8-no-filter-n-pairs\endcsname{115}
\expandafter\newcommand\csname mc@contrast-T4-structural-vs-T8-no-filter-p-holm\endcsname{0.807}
\expandafter\newcommand\csname mc@contrast-T4-structural-vs-T8-no-filter-p-value\endcsname{0.807}
\expandafter\newcommand\csname mc@contrast-T4-structural-vs-T9-compilability-ci-hi\endcsname{0.090}
\expandafter\newcommand\csname mc@contrast-T4-structural-vs-T9-compilability-ci-lo\endcsname{-0.000}
\expandafter\newcommand\csname mc@contrast-T4-structural-vs-T9-compilability-mean-delta\endcsname{0.043}
\expandafter\newcommand\csname mc@contrast-T4-structural-vs-T9-compilability-n-pairs\endcsname{115}
\expandafter\newcommand\csname mc@contrast-T4-structural-vs-T9-compilability-p-holm\endcsname{0.259}
\expandafter\newcommand\csname mc@contrast-T4-structural-vs-T9-compilability-p-value\endcsname{0.086}
\expandafter\newcommand\csname mc@contrast-T4-structural-vs-hybrid-ci-hi\endcsname{-0.016}
\expandafter\newcommand\csname mc@contrast-T4-structural-vs-hybrid-ci-lo\endcsname{-0.073}
\expandafter\newcommand\csname mc@contrast-T4-structural-vs-hybrid-mean-delta\endcsname{-0.044}
\expandafter\newcommand\csname mc@contrast-T4-structural-vs-hybrid-n-pairs\endcsname{105}
\expandafter\newcommand\csname mc@contrast-T4-structural-vs-hybrid-p-holm\endcsname{0.033}
\expandafter\newcommand\csname mc@contrast-T4-structural-vs-hybrid-p-value\endcsname{0.007}
\expandafter\newcommand\csname mc@contrast-T5-rho-0.2-vs-rho-0.6-structural-ci-hi\endcsname{0.036}
\expandafter\newcommand\csname mc@contrast-T5-rho-0.2-vs-rho-0.6-structural-ci-lo\endcsname{-0.127}
\expandafter\newcommand\csname mc@contrast-T5-rho-0.2-vs-rho-0.6-structural-mean-delta\endcsname{-0.045}
\expandafter\newcommand\csname mc@contrast-T5-rho-0.2-vs-rho-0.6-structural-n-pairs\endcsname{110}
\expandafter\newcommand\csname mc@contrast-T5-rho-0.2-vs-rho-0.6-structural-p-holm\endcsname{0.762}
\expandafter\newcommand\csname mc@contrast-T5-rho-0.2-vs-rho-0.6-structural-p-value\endcsname{0.381}
\expandafter\newcommand\csname mc@coverage-avg-linkage-support-floor-rho-0.4-families\endcsname{24}
\expandafter\newcommand\csname mc@coverage-closed-set-kmeans-oraclek-rho-0.2-families\endcsname{26}
\expandafter\newcommand\csname mc@coverage-closed-set-kmeans-oraclek-rho-0.4-families\endcsname{24}
\expandafter\newcommand\csname mc@coverage-closed-set-kmeans-oraclek-rho-0.6-families\endcsname{20}
\expandafter\newcommand\csname mc@coverage-compilability-guided-filter-rho-0.4-families\endcsname{23}
\expandafter\newcommand\csname mc@coverage-hybrid-signature-skeleton-rho-0.2-families\endcsname{22}
\expandafter\newcommand\csname mc@coverage-hybrid-signature-skeleton-rho-0.4-families\endcsname{22}
\expandafter\newcommand\csname mc@coverage-hybrid-signature-skeleton-rho-0.6-families\endcsname{23}
\expandafter\newcommand\csname mc@coverage-no-discovery-control-rho-0.0-families\endcsname{30}
\expandafter\newcommand\csname mc@coverage-no-filter-control-rho-0.4-families\endcsname{23}
\expandafter\newcommand\csname mc@coverage-oracle-rho-0.0-families\endcsname{30}
\expandafter\newcommand\csname mc@coverage-structural-cosine-rho-0.2-families\endcsname{22}
\expandafter\newcommand\csname mc@coverage-structural-cosine-rho-0.4-families\endcsname{23}
\expandafter\newcommand\csname mc@coverage-structural-cosine-rho-0.6-families\endcsname{23}
\newcommand{\MetricFullCompensatingClusters}{30}

\expandafter\newcommand\csname mc@intrinsic-avg-linkage-support-floor-rho-0.2-ari\endcsname{0.642}
\expandafter\newcommand\csname mc@intrinsic-avg-linkage-support-floor-rho-0.2-b-cubed-f1\endcsname{0.781}
\expandafter\newcommand\csname mc@intrinsic-avg-linkage-support-floor-rho-0.2-contamination-mean\endcsname{0.174}
\expandafter\newcommand\csname mc@intrinsic-avg-linkage-support-floor-rho-0.2-coverage\endcsname{0.804}
\expandafter\newcommand\csname mc@intrinsic-avg-linkage-support-floor-rho-0.2-disco\endcsname{0.129}
\expandafter\newcommand\csname mc@intrinsic-avg-linkage-support-floor-rho-0.2-family-count-mae\endcsname{4}
\expandafter\newcommand\csname mc@intrinsic-avg-linkage-support-floor-rho-0.2-nmi\endcsname{0.887}
\expandafter\newcommand\csname mc@intrinsic-avg-linkage-support-floor-rho-0.2-per-family-min-b3\endcsname{0.251}
\expandafter\newcommand\csname mc@intrinsic-avg-linkage-support-floor-rho-0.2-singleton-f1\endcsname{0.814}
\expandafter\newcommand\csname mc@intrinsic-avg-linkage-support-floor-rho-0.2-v-measure\endcsname{0.887}
\expandafter\newcommand\csname mc@intrinsic-avg-linkage-support-floor-rho-0.4-ari\endcsname{0.784}
\expandafter\newcommand\csname mc@intrinsic-avg-linkage-support-floor-rho-0.4-b-cubed-f1\endcsname{0.812}
\expandafter\newcommand\csname mc@intrinsic-avg-linkage-support-floor-rho-0.4-contamination-mean\endcsname{0.195}
\expandafter\newcommand\csname mc@intrinsic-avg-linkage-support-floor-rho-0.4-coverage\endcsname{0.812}
\expandafter\newcommand\csname mc@intrinsic-avg-linkage-support-floor-rho-0.4-disco\endcsname{0.044}
\expandafter\newcommand\csname mc@intrinsic-avg-linkage-support-floor-rho-0.4-family-count-mae\endcsname{4}
\expandafter\newcommand\csname mc@intrinsic-avg-linkage-support-floor-rho-0.4-nmi\endcsname{0.874}
\expandafter\newcommand\csname mc@intrinsic-avg-linkage-support-floor-rho-0.4-per-family-min-b3\endcsname{0.243}
\expandafter\newcommand\csname mc@intrinsic-avg-linkage-support-floor-rho-0.4-singleton-f1\endcsname{0.913}
\expandafter\newcommand\csname mc@intrinsic-avg-linkage-support-floor-rho-0.4-v-measure\endcsname{0.874}
\expandafter\newcommand\csname mc@intrinsic-avg-linkage-support-floor-rho-0.6-ari\endcsname{0.847}
\expandafter\newcommand\csname mc@intrinsic-avg-linkage-support-floor-rho-0.6-b-cubed-f1\endcsname{0.853}
\expandafter\newcommand\csname mc@intrinsic-avg-linkage-support-floor-rho-0.6-contamination-mean\endcsname{0.216}
\expandafter\newcommand\csname mc@intrinsic-avg-linkage-support-floor-rho-0.6-coverage\endcsname{0.812}
\expandafter\newcommand\csname mc@intrinsic-avg-linkage-support-floor-rho-0.6-disco\endcsname{-0.045}
\expandafter\newcommand\csname mc@intrinsic-avg-linkage-support-floor-rho-0.6-family-count-mae\endcsname{4}
\expandafter\newcommand\csname mc@intrinsic-avg-linkage-support-floor-rho-0.6-nmi\endcsname{0.861}
\expandafter\newcommand\csname mc@intrinsic-avg-linkage-support-floor-rho-0.6-per-family-min-b3\endcsname{0.240}
\expandafter\newcommand\csname mc@intrinsic-avg-linkage-support-floor-rho-0.6-singleton-f1\endcsname{0.952}
\expandafter\newcommand\csname mc@intrinsic-avg-linkage-support-floor-rho-0.6-v-measure\endcsname{0.861}
\expandafter\newcommand\csname mc@intrinsic-closed-set-kmeans-oraclek-rho-0.2-ari\endcsname{0.401}
\expandafter\newcommand\csname mc@intrinsic-closed-set-kmeans-oraclek-rho-0.2-b-cubed-f1\endcsname{0.712}
\expandafter\newcommand\csname mc@intrinsic-closed-set-kmeans-oraclek-rho-0.2-contamination-mean\endcsname{0.248}
\expandafter\newcommand\csname mc@intrinsic-closed-set-kmeans-oraclek-rho-0.2-coverage\endcsname{0.893}
\expandafter\newcommand\csname mc@intrinsic-closed-set-kmeans-oraclek-rho-0.2-disco\endcsname{0.163}
\expandafter\newcommand\csname mc@intrinsic-closed-set-kmeans-oraclek-rho-0.2-family-count-mae\endcsname{2}
\expandafter\newcommand\csname mc@intrinsic-closed-set-kmeans-oraclek-rho-0.2-nmi\endcsname{0.853}
\expandafter\newcommand\csname mc@intrinsic-closed-set-kmeans-oraclek-rho-0.2-per-family-min-b3\endcsname{0.545}
\expandafter\newcommand\csname mc@intrinsic-closed-set-kmeans-oraclek-rho-0.2-singleton-f1\endcsname{0.171}
\expandafter\newcommand\csname mc@intrinsic-closed-set-kmeans-oraclek-rho-0.2-v-measure\endcsname{0.853}
\expandafter\newcommand\csname mc@intrinsic-closed-set-kmeans-oraclek-rho-0.4-ari\endcsname{0.125}
\expandafter\newcommand\csname mc@intrinsic-closed-set-kmeans-oraclek-rho-0.4-b-cubed-f1\endcsname{0.483}
\expandafter\newcommand\csname mc@intrinsic-closed-set-kmeans-oraclek-rho-0.4-contamination-mean\endcsname{0.474}
\expandafter\newcommand\csname mc@intrinsic-closed-set-kmeans-oraclek-rho-0.4-coverage\endcsname{0.821}
\expandafter\newcommand\csname mc@intrinsic-closed-set-kmeans-oraclek-rho-0.4-disco\endcsname{0.115}
\expandafter\newcommand\csname mc@intrinsic-closed-set-kmeans-oraclek-rho-0.4-family-count-mae\endcsname{2}
\expandafter\newcommand\csname mc@intrinsic-closed-set-kmeans-oraclek-rho-0.4-nmi\endcsname{0.710}
\expandafter\newcommand\csname mc@intrinsic-closed-set-kmeans-oraclek-rho-0.4-per-family-min-b3\endcsname{0.336}
\expandafter\newcommand\csname mc@intrinsic-closed-set-kmeans-oraclek-rho-0.4-singleton-f1\endcsname{0.184}
\expandafter\newcommand\csname mc@intrinsic-closed-set-kmeans-oraclek-rho-0.4-v-measure\endcsname{0.710}
\expandafter\newcommand\csname mc@intrinsic-closed-set-kmeans-oraclek-rho-0.6-ari\endcsname{0.100}
\expandafter\newcommand\csname mc@intrinsic-closed-set-kmeans-oraclek-rho-0.6-b-cubed-f1\endcsname{0.340}
\expandafter\newcommand\csname mc@intrinsic-closed-set-kmeans-oraclek-rho-0.6-contamination-mean\endcsname{0.665}
\expandafter\newcommand\csname mc@intrinsic-closed-set-kmeans-oraclek-rho-0.6-coverage\endcsname{0.688}
\expandafter\newcommand\csname mc@intrinsic-closed-set-kmeans-oraclek-rho-0.6-disco\endcsname{0.015}
\expandafter\newcommand\csname mc@intrinsic-closed-set-kmeans-oraclek-rho-0.6-family-count-mae\endcsname{2}
\expandafter\newcommand\csname mc@intrinsic-closed-set-kmeans-oraclek-rho-0.6-nmi\endcsname{0.561}
\expandafter\newcommand\csname mc@intrinsic-closed-set-kmeans-oraclek-rho-0.6-per-family-min-b3\endcsname{0.250}
\expandafter\newcommand\csname mc@intrinsic-closed-set-kmeans-oraclek-rho-0.6-singleton-f1\endcsname{0.422}
\expandafter\newcommand\csname mc@intrinsic-closed-set-kmeans-oraclek-rho-0.6-v-measure\endcsname{0.561}
\expandafter\newcommand\csname mc@intrinsic-compilability-guided-filter-rho-0.2-ari\endcsname{0.401}
\expandafter\newcommand\csname mc@intrinsic-compilability-guided-filter-rho-0.2-b-cubed-f1\endcsname{0.651}
\expandafter\newcommand\csname mc@intrinsic-compilability-guided-filter-rho-0.2-contamination-mean\endcsname{0.212}
\expandafter\newcommand\csname mc@intrinsic-compilability-guided-filter-rho-0.2-coverage\endcsname{0.732}
\expandafter\newcommand\csname mc@intrinsic-compilability-guided-filter-rho-0.2-disco\endcsname{0.090}
\expandafter\newcommand\csname mc@intrinsic-compilability-guided-filter-rho-0.2-family-count-mae\endcsname{6}
\expandafter\newcommand\csname mc@intrinsic-compilability-guided-filter-rho-0.2-nmi\endcsname{0.801}
\expandafter\newcommand\csname mc@intrinsic-compilability-guided-filter-rho-0.2-per-family-min-b3\endcsname{0.175}
\expandafter\newcommand\csname mc@intrinsic-compilability-guided-filter-rho-0.2-singleton-f1\endcsname{0.594}
\expandafter\newcommand\csname mc@intrinsic-compilability-guided-filter-rho-0.2-v-measure\endcsname{0.801}
\expandafter\newcommand\csname mc@intrinsic-compilability-guided-filter-rho-0.4-ari\endcsname{0.371}
\expandafter\newcommand\csname mc@intrinsic-compilability-guided-filter-rho-0.4-b-cubed-f1\endcsname{0.588}
\expandafter\newcommand\csname mc@intrinsic-compilability-guided-filter-rho-0.4-contamination-mean\endcsname{0.352}
\expandafter\newcommand\csname mc@intrinsic-compilability-guided-filter-rho-0.4-coverage\endcsname{0.741}
\expandafter\newcommand\csname mc@intrinsic-compilability-guided-filter-rho-0.4-disco\endcsname{0.065}
\expandafter\newcommand\csname mc@intrinsic-compilability-guided-filter-rho-0.4-family-count-mae\endcsname{2}
\expandafter\newcommand\csname mc@intrinsic-compilability-guided-filter-rho-0.4-nmi\endcsname{0.739}
\expandafter\newcommand\csname mc@intrinsic-compilability-guided-filter-rho-0.4-per-family-min-b3\endcsname{0.127}
\expandafter\newcommand\csname mc@intrinsic-compilability-guided-filter-rho-0.4-singleton-f1\endcsname{0.657}
\expandafter\newcommand\csname mc@intrinsic-compilability-guided-filter-rho-0.4-v-measure\endcsname{0.739}
\expandafter\newcommand\csname mc@intrinsic-compilability-guided-filter-rho-0.6-ari\endcsname{0.472}
\expandafter\newcommand\csname mc@intrinsic-compilability-guided-filter-rho-0.6-b-cubed-f1\endcsname{0.622}
\expandafter\newcommand\csname mc@intrinsic-compilability-guided-filter-rho-0.6-contamination-mean\endcsname{0.435}
\expandafter\newcommand\csname mc@intrinsic-compilability-guided-filter-rho-0.6-coverage\endcsname{0.741}
\expandafter\newcommand\csname mc@intrinsic-compilability-guided-filter-rho-0.6-disco\endcsname{-0.010}
\expandafter\newcommand\csname mc@intrinsic-compilability-guided-filter-rho-0.6-family-count-mae\endcsname{1}
\expandafter\newcommand\csname mc@intrinsic-compilability-guided-filter-rho-0.6-nmi\endcsname{0.692}
\expandafter\newcommand\csname mc@intrinsic-compilability-guided-filter-rho-0.6-per-family-min-b3\endcsname{0.088}
\expandafter\newcommand\csname mc@intrinsic-compilability-guided-filter-rho-0.6-singleton-f1\endcsname{0.791}
\expandafter\newcommand\csname mc@intrinsic-compilability-guided-filter-rho-0.6-v-measure\endcsname{0.692}
\expandafter\newcommand\csname mc@intrinsic-hybrid-signature-skeleton-rho-0.2-ari\endcsname{0.520}
\expandafter\newcommand\csname mc@intrinsic-hybrid-signature-skeleton-rho-0.2-b-cubed-f1\endcsname{0.697}
\expandafter\newcommand\csname mc@intrinsic-hybrid-signature-skeleton-rho-0.2-contamination-mean\endcsname{0.224}
\expandafter\newcommand\csname mc@intrinsic-hybrid-signature-skeleton-rho-0.2-coverage\endcsname{0.741}
\expandafter\newcommand\csname mc@intrinsic-hybrid-signature-skeleton-rho-0.2-disco\endcsname{0.123}
\expandafter\newcommand\csname mc@intrinsic-hybrid-signature-skeleton-rho-0.2-family-count-mae\endcsname{6}
\expandafter\newcommand\csname mc@intrinsic-hybrid-signature-skeleton-rho-0.2-nmi\endcsname{0.835}
\expandafter\newcommand\csname mc@intrinsic-hybrid-signature-skeleton-rho-0.2-per-family-min-b3\endcsname{0.184}
\expandafter\newcommand\csname mc@intrinsic-hybrid-signature-skeleton-rho-0.2-singleton-f1\endcsname{0.721}
\expandafter\newcommand\csname mc@intrinsic-hybrid-signature-skeleton-rho-0.2-v-measure\endcsname{0.835}
\expandafter\newcommand\csname mc@intrinsic-hybrid-signature-skeleton-rho-0.4-ari\endcsname{0.549}
\expandafter\newcommand\csname mc@intrinsic-hybrid-signature-skeleton-rho-0.4-b-cubed-f1\endcsname{0.677}
\expandafter\newcommand\csname mc@intrinsic-hybrid-signature-skeleton-rho-0.4-contamination-mean\endcsname{0.303}
\expandafter\newcommand\csname mc@intrinsic-hybrid-signature-skeleton-rho-0.4-coverage\endcsname{0.741}
\expandafter\newcommand\csname mc@intrinsic-hybrid-signature-skeleton-rho-0.4-disco\endcsname{0.083}
\expandafter\newcommand\csname mc@intrinsic-hybrid-signature-skeleton-rho-0.4-family-count-mae\endcsname{4}
\expandafter\newcommand\csname mc@intrinsic-hybrid-signature-skeleton-rho-0.4-nmi\endcsname{0.796}
\expandafter\newcommand\csname mc@intrinsic-hybrid-signature-skeleton-rho-0.4-per-family-min-b3\endcsname{0.125}
\expandafter\newcommand\csname mc@intrinsic-hybrid-signature-skeleton-rho-0.4-singleton-f1\endcsname{0.783}
\expandafter\newcommand\csname mc@intrinsic-hybrid-signature-skeleton-rho-0.4-v-measure\endcsname{0.796}
\expandafter\newcommand\csname mc@intrinsic-hybrid-signature-skeleton-rho-0.6-ari\endcsname{0.563}
\expandafter\newcommand\csname mc@intrinsic-hybrid-signature-skeleton-rho-0.6-b-cubed-f1\endcsname{0.685}
\expandafter\newcommand\csname mc@intrinsic-hybrid-signature-skeleton-rho-0.6-contamination-mean\endcsname{0.378}
\expandafter\newcommand\csname mc@intrinsic-hybrid-signature-skeleton-rho-0.6-coverage\endcsname{0.750}
\expandafter\newcommand\csname mc@intrinsic-hybrid-signature-skeleton-rho-0.6-disco\endcsname{0.031}
\expandafter\newcommand\csname mc@intrinsic-hybrid-signature-skeleton-rho-0.6-family-count-mae\endcsname{0}
\expandafter\newcommand\csname mc@intrinsic-hybrid-signature-skeleton-rho-0.6-nmi\endcsname{0.737}
\expandafter\newcommand\csname mc@intrinsic-hybrid-signature-skeleton-rho-0.6-per-family-min-b3\endcsname{0.054}
\expandafter\newcommand\csname mc@intrinsic-hybrid-signature-skeleton-rho-0.6-singleton-f1\endcsname{0.837}
\expandafter\newcommand\csname mc@intrinsic-hybrid-signature-skeleton-rho-0.6-v-measure\endcsname{0.737}
\expandafter\newcommand\csname mc@intrinsic-inductive-miner-single-rho-0.2-ari\endcsname{-0.008}
\expandafter\newcommand\csname mc@intrinsic-inductive-miner-single-rho-0.2-b-cubed-f1\endcsname{0.108}
\expandafter\newcommand\csname mc@intrinsic-inductive-miner-single-rho-0.2-contamination-mean\endcsname{0.970}
\expandafter\newcommand\csname mc@intrinsic-inductive-miner-single-rho-0.2-coverage\endcsname{0.036}
\expandafter\newcommand\csname mc@intrinsic-inductive-miner-single-rho-0.2-disco\endcsname{-0.009}
\expandafter\newcommand\csname mc@intrinsic-inductive-miner-single-rho-0.2-family-count-mae\endcsname{27}
\expandafter\newcommand\csname mc@intrinsic-inductive-miner-single-rho-0.2-nmi\endcsname{0.039}
\expandafter\newcommand\csname mc@intrinsic-inductive-miner-single-rho-0.2-per-family-min-b3\endcsname{0.058}
\expandafter\newcommand\csname mc@intrinsic-inductive-miner-single-rho-0.2-singleton-f1\endcsname{0.171}
\expandafter\newcommand\csname mc@intrinsic-inductive-miner-single-rho-0.2-v-measure\endcsname{0.039}
\expandafter\newcommand\csname mc@intrinsic-inductive-miner-single-rho-0.4-ari\endcsname{-0.030}
\expandafter\newcommand\csname mc@intrinsic-inductive-miner-single-rho-0.4-b-cubed-f1\endcsname{0.228}
\expandafter\newcommand\csname mc@intrinsic-inductive-miner-single-rho-0.4-contamination-mean\endcsname{0.977}
\expandafter\newcommand\csname mc@intrinsic-inductive-miner-single-rho-0.4-coverage\endcsname{0.036}
\expandafter\newcommand\csname mc@intrinsic-inductive-miner-single-rho-0.4-disco\endcsname{-0.036}
\expandafter\newcommand\csname mc@intrinsic-inductive-miner-single-rho-0.4-family-count-mae\endcsname{27}
\expandafter\newcommand\csname mc@intrinsic-inductive-miner-single-rho-0.4-nmi\endcsname{0.037}
\expandafter\newcommand\csname mc@intrinsic-inductive-miner-single-rho-0.4-per-family-min-b3\endcsname{0.045}
\expandafter\newcommand\csname mc@intrinsic-inductive-miner-single-rho-0.4-singleton-f1\endcsname{0.184}
\expandafter\newcommand\csname mc@intrinsic-inductive-miner-single-rho-0.4-v-measure\endcsname{0.037}
\expandafter\newcommand\csname mc@intrinsic-inductive-miner-single-rho-0.6-ari\endcsname{-0.133}
\expandafter\newcommand\csname mc@intrinsic-inductive-miner-single-rho-0.6-b-cubed-f1\endcsname{0.350}
\expandafter\newcommand\csname mc@intrinsic-inductive-miner-single-rho-0.6-contamination-mean\endcsname{0.983}
\expandafter\newcommand\csname mc@intrinsic-inductive-miner-single-rho-0.6-coverage\endcsname{0.036}
\expandafter\newcommand\csname mc@intrinsic-inductive-miner-single-rho-0.6-disco\endcsname{-0.079}
\expandafter\newcommand\csname mc@intrinsic-inductive-miner-single-rho-0.6-family-count-mae\endcsname{27}
\expandafter\newcommand\csname mc@intrinsic-inductive-miner-single-rho-0.6-nmi\endcsname{0.069}
\expandafter\newcommand\csname mc@intrinsic-inductive-miner-single-rho-0.6-per-family-min-b3\endcsname{0.028}
\expandafter\newcommand\csname mc@intrinsic-inductive-miner-single-rho-0.6-singleton-f1\endcsname{0.422}
\expandafter\newcommand\csname mc@intrinsic-inductive-miner-single-rho-0.6-v-measure\endcsname{0.069}
\expandafter\newcommand\csname mc@intrinsic-llm-signature-rho-0.2-ari\endcsname{0.186}
\expandafter\newcommand\csname mc@intrinsic-llm-signature-rho-0.2-b-cubed-f1\endcsname{0.468}
\expandafter\newcommand\csname mc@intrinsic-llm-signature-rho-0.2-contamination-mean\endcsname{0.300}
\expandafter\newcommand\csname mc@intrinsic-llm-signature-rho-0.2-coverage\endcsname{0.500}
\expandafter\newcommand\csname mc@intrinsic-llm-signature-rho-0.2-disco\endcsname{0.109}
\expandafter\newcommand\csname mc@intrinsic-llm-signature-rho-0.2-family-count-mae\endcsname{10}
\expandafter\newcommand\csname mc@intrinsic-llm-signature-rho-0.2-nmi\endcsname{0.650}
\expandafter\newcommand\csname mc@intrinsic-llm-signature-rho-0.2-per-family-min-b3\endcsname{0.125}
\expandafter\newcommand\csname mc@intrinsic-llm-signature-rho-0.2-singleton-f1\endcsname{0.477}
\expandafter\newcommand\csname mc@intrinsic-llm-signature-rho-0.2-v-measure\endcsname{0.650}
\expandafter\newcommand\csname mc@intrinsic-llm-signature-rho-0.4-ari\endcsname{0.234}
\expandafter\newcommand\csname mc@intrinsic-llm-signature-rho-0.4-b-cubed-f1\endcsname{0.400}
\expandafter\newcommand\csname mc@intrinsic-llm-signature-rho-0.4-contamination-mean\endcsname{0.664}
\expandafter\newcommand\csname mc@intrinsic-llm-signature-rho-0.4-coverage\endcsname{0.339}
\expandafter\newcommand\csname mc@intrinsic-llm-signature-rho-0.4-disco\endcsname{0.048}
\expandafter\newcommand\csname mc@intrinsic-llm-signature-rho-0.4-family-count-mae\endcsname{17}
\expandafter\newcommand\csname mc@intrinsic-llm-signature-rho-0.4-nmi\endcsname{0.540}
\expandafter\newcommand\csname mc@intrinsic-llm-signature-rho-0.4-per-family-min-b3\endcsname{0.085}
\expandafter\newcommand\csname mc@intrinsic-llm-signature-rho-0.4-singleton-f1\endcsname{0.631}
\expandafter\newcommand\csname mc@intrinsic-llm-signature-rho-0.4-v-measure\endcsname{0.540}
\expandafter\newcommand\csname mc@intrinsic-llm-signature-rho-0.6-ari\endcsname{0.369}
\expandafter\newcommand\csname mc@intrinsic-llm-signature-rho-0.6-b-cubed-f1\endcsname{0.503}
\expandafter\newcommand\csname mc@intrinsic-llm-signature-rho-0.6-contamination-mean\endcsname{0.692}
\expandafter\newcommand\csname mc@intrinsic-llm-signature-rho-0.6-coverage\endcsname{0.366}
\expandafter\newcommand\csname mc@intrinsic-llm-signature-rho-0.6-disco\endcsname{0.030}
\expandafter\newcommand\csname mc@intrinsic-llm-signature-rho-0.6-family-count-mae\endcsname{14}
\expandafter\newcommand\csname mc@intrinsic-llm-signature-rho-0.6-nmi\endcsname{0.524}
\expandafter\newcommand\csname mc@intrinsic-llm-signature-rho-0.6-per-family-min-b3\endcsname{0.053}
\expandafter\newcommand\csname mc@intrinsic-llm-signature-rho-0.6-singleton-f1\endcsname{0.775}
\expandafter\newcommand\csname mc@intrinsic-llm-signature-rho-0.6-v-measure\endcsname{0.524}
\expandafter\newcommand\csname mc@intrinsic-no-filter-control-rho-0.2-ari\endcsname{0.425}
\expandafter\newcommand\csname mc@intrinsic-no-filter-control-rho-0.2-b-cubed-f1\endcsname{0.662}
\expandafter\newcommand\csname mc@intrinsic-no-filter-control-rho-0.2-contamination-mean\endcsname{0.222}
\expandafter\newcommand\csname mc@intrinsic-no-filter-control-rho-0.2-coverage\endcsname{0.750}
\expandafter\newcommand\csname mc@intrinsic-no-filter-control-rho-0.2-disco\endcsname{0.097}
\expandafter\newcommand\csname mc@intrinsic-no-filter-control-rho-0.2-family-count-mae\endcsname{6}
\expandafter\newcommand\csname mc@intrinsic-no-filter-control-rho-0.2-nmi\endcsname{0.812}
\expandafter\newcommand\csname mc@intrinsic-no-filter-control-rho-0.2-per-family-min-b3\endcsname{0.184}
\expandafter\newcommand\csname mc@intrinsic-no-filter-control-rho-0.2-singleton-f1\endcsname{0.600}
\expandafter\newcommand\csname mc@intrinsic-no-filter-control-rho-0.2-v-measure\endcsname{0.812}
\expandafter\newcommand\csname mc@intrinsic-no-filter-control-rho-0.4-ari\endcsname{0.416}
\expandafter\newcommand\csname mc@intrinsic-no-filter-control-rho-0.4-b-cubed-f1\endcsname{0.619}
\expandafter\newcommand\csname mc@intrinsic-no-filter-control-rho-0.4-contamination-mean\endcsname{0.336}
\expandafter\newcommand\csname mc@intrinsic-no-filter-control-rho-0.4-coverage\endcsname{0.777}
\expandafter\newcommand\csname mc@intrinsic-no-filter-control-rho-0.4-disco\endcsname{0.069}
\expandafter\newcommand\csname mc@intrinsic-no-filter-control-rho-0.4-family-count-mae\endcsname{2}
\expandafter\newcommand\csname mc@intrinsic-no-filter-control-rho-0.4-nmi\endcsname{0.762}
\expandafter\newcommand\csname mc@intrinsic-no-filter-control-rho-0.4-per-family-min-b3\endcsname{0.138}
\expandafter\newcommand\csname mc@intrinsic-no-filter-control-rho-0.4-singleton-f1\endcsname{0.687}
\expandafter\newcommand\csname mc@intrinsic-no-filter-control-rho-0.4-v-measure\endcsname{0.762}
\expandafter\newcommand\csname mc@intrinsic-no-filter-control-rho-0.6-ari\endcsname{0.393}
\expandafter\newcommand\csname mc@intrinsic-no-filter-control-rho-0.6-b-cubed-f1\endcsname{0.578}
\expandafter\newcommand\csname mc@intrinsic-no-filter-control-rho-0.6-contamination-mean\endcsname{0.470}
\expandafter\newcommand\csname mc@intrinsic-no-filter-control-rho-0.6-coverage\endcsname{0.786}
\expandafter\newcommand\csname mc@intrinsic-no-filter-control-rho-0.6-disco\endcsname{0.022}
\expandafter\newcommand\csname mc@intrinsic-no-filter-control-rho-0.6-family-count-mae\endcsname{4}
\expandafter\newcommand\csname mc@intrinsic-no-filter-control-rho-0.6-nmi\endcsname{0.680}
\expandafter\newcommand\csname mc@intrinsic-no-filter-control-rho-0.6-per-family-min-b3\endcsname{0.142}
\expandafter\newcommand\csname mc@intrinsic-no-filter-control-rho-0.6-singleton-f1\endcsname{0.738}
\expandafter\newcommand\csname mc@intrinsic-no-filter-control-rho-0.6-v-measure\endcsname{0.680}
\expandafter\newcommand\csname mc@intrinsic-structural-agglomerative-rho-0.2-ari\endcsname{0.479}
\expandafter\newcommand\csname mc@intrinsic-structural-agglomerative-rho-0.2-b-cubed-f1\endcsname{0.720}
\expandafter\newcommand\csname mc@intrinsic-structural-agglomerative-rho-0.2-contamination-mean\endcsname{0.182}
\expandafter\newcommand\csname mc@intrinsic-structural-agglomerative-rho-0.2-coverage\endcsname{0.804}
\expandafter\newcommand\csname mc@intrinsic-structural-agglomerative-rho-0.2-disco\endcsname{0.121}
\expandafter\newcommand\csname mc@intrinsic-structural-agglomerative-rho-0.2-family-count-mae\endcsname{3}
\expandafter\newcommand\csname mc@intrinsic-structural-agglomerative-rho-0.2-nmi\endcsname{0.857}
\expandafter\newcommand\csname mc@intrinsic-structural-agglomerative-rho-0.2-per-family-min-b3\endcsname{0.235}
\expandafter\newcommand\csname mc@intrinsic-structural-agglomerative-rho-0.2-singleton-f1\endcsname{0.621}
\expandafter\newcommand\csname mc@intrinsic-structural-agglomerative-rho-0.2-v-measure\endcsname{0.857}
\expandafter\newcommand\csname mc@intrinsic-structural-agglomerative-rho-0.4-ari\endcsname{0.400}
\expandafter\newcommand\csname mc@intrinsic-structural-agglomerative-rho-0.4-b-cubed-f1\endcsname{0.628}
\expandafter\newcommand\csname mc@intrinsic-structural-agglomerative-rho-0.4-contamination-mean\endcsname{0.298}
\expandafter\newcommand\csname mc@intrinsic-structural-agglomerative-rho-0.4-coverage\endcsname{0.777}
\expandafter\newcommand\csname mc@intrinsic-structural-agglomerative-rho-0.4-disco\endcsname{0.077}
\expandafter\newcommand\csname mc@intrinsic-structural-agglomerative-rho-0.4-family-count-mae\endcsname{1}
\expandafter\newcommand\csname mc@intrinsic-structural-agglomerative-rho-0.4-nmi\endcsname{0.767}
\expandafter\newcommand\csname mc@intrinsic-structural-agglomerative-rho-0.4-per-family-min-b3\endcsname{0.119}
\expandafter\newcommand\csname mc@intrinsic-structural-agglomerative-rho-0.4-singleton-f1\endcsname{0.681}
\expandafter\newcommand\csname mc@intrinsic-structural-agglomerative-rho-0.4-v-measure\endcsname{0.767}
\expandafter\newcommand\csname mc@intrinsic-structural-agglomerative-rho-0.6-ari\endcsname{0.502}
\expandafter\newcommand\csname mc@intrinsic-structural-agglomerative-rho-0.6-b-cubed-f1\endcsname{0.643}
\expandafter\newcommand\csname mc@intrinsic-structural-agglomerative-rho-0.6-contamination-mean\endcsname{0.416}
\expandafter\newcommand\csname mc@intrinsic-structural-agglomerative-rho-0.6-coverage\endcsname{0.786}
\expandafter\newcommand\csname mc@intrinsic-structural-agglomerative-rho-0.6-disco\endcsname{0.015}
\expandafter\newcommand\csname mc@intrinsic-structural-agglomerative-rho-0.6-family-count-mae\endcsname{6}
\expandafter\newcommand\csname mc@intrinsic-structural-agglomerative-rho-0.6-nmi\endcsname{0.719}
\expandafter\newcommand\csname mc@intrinsic-structural-agglomerative-rho-0.6-per-family-min-b3\endcsname{0.062}
\expandafter\newcommand\csname mc@intrinsic-structural-agglomerative-rho-0.6-singleton-f1\endcsname{0.803}
\expandafter\newcommand\csname mc@intrinsic-structural-agglomerative-rho-0.6-v-measure\endcsname{0.719}
\expandafter\newcommand\csname mc@intrinsic-structural-cosine-rho-0.2-ari\endcsname{0.401}
\expandafter\newcommand\csname mc@intrinsic-structural-cosine-rho-0.2-b-cubed-f1\endcsname{0.651}
\expandafter\newcommand\csname mc@intrinsic-structural-cosine-rho-0.2-contamination-mean\endcsname{0.212}
\expandafter\newcommand\csname mc@intrinsic-structural-cosine-rho-0.2-coverage\endcsname{0.732}
\expandafter\newcommand\csname mc@intrinsic-structural-cosine-rho-0.2-disco\endcsname{0.090}
\expandafter\newcommand\csname mc@intrinsic-structural-cosine-rho-0.2-family-count-mae\endcsname{6}
\expandafter\newcommand\csname mc@intrinsic-structural-cosine-rho-0.2-nmi\endcsname{0.801}
\expandafter\newcommand\csname mc@intrinsic-structural-cosine-rho-0.2-per-family-min-b3\endcsname{0.175}
\expandafter\newcommand\csname mc@intrinsic-structural-cosine-rho-0.2-singleton-f1\endcsname{0.594}
\expandafter\newcommand\csname mc@intrinsic-structural-cosine-rho-0.2-v-measure\endcsname{0.801}
\expandafter\newcommand\csname mc@intrinsic-structural-cosine-rho-0.4-ari\endcsname{0.371}
\expandafter\newcommand\csname mc@intrinsic-structural-cosine-rho-0.4-b-cubed-f1\endcsname{0.588}
\expandafter\newcommand\csname mc@intrinsic-structural-cosine-rho-0.4-contamination-mean\endcsname{0.352}
\expandafter\newcommand\csname mc@intrinsic-structural-cosine-rho-0.4-coverage\endcsname{0.741}
\expandafter\newcommand\csname mc@intrinsic-structural-cosine-rho-0.4-disco\endcsname{0.065}
\expandafter\newcommand\csname mc@intrinsic-structural-cosine-rho-0.4-family-count-mae\endcsname{2}
\expandafter\newcommand\csname mc@intrinsic-structural-cosine-rho-0.4-nmi\endcsname{0.739}
\expandafter\newcommand\csname mc@intrinsic-structural-cosine-rho-0.4-per-family-min-b3\endcsname{0.127}
\expandafter\newcommand\csname mc@intrinsic-structural-cosine-rho-0.4-singleton-f1\endcsname{0.657}
\expandafter\newcommand\csname mc@intrinsic-structural-cosine-rho-0.4-v-measure\endcsname{0.739}
\expandafter\newcommand\csname mc@intrinsic-structural-cosine-rho-0.6-ari\endcsname{0.472}
\expandafter\newcommand\csname mc@intrinsic-structural-cosine-rho-0.6-b-cubed-f1\endcsname{0.622}
\expandafter\newcommand\csname mc@intrinsic-structural-cosine-rho-0.6-contamination-mean\endcsname{0.435}
\expandafter\newcommand\csname mc@intrinsic-structural-cosine-rho-0.6-coverage\endcsname{0.741}
\expandafter\newcommand\csname mc@intrinsic-structural-cosine-rho-0.6-disco\endcsname{-0.010}
\expandafter\newcommand\csname mc@intrinsic-structural-cosine-rho-0.6-family-count-mae\endcsname{1}
\expandafter\newcommand\csname mc@intrinsic-structural-cosine-rho-0.6-nmi\endcsname{0.692}
\expandafter\newcommand\csname mc@intrinsic-structural-cosine-rho-0.6-per-family-min-b3\endcsname{0.088}
\expandafter\newcommand\csname mc@intrinsic-structural-cosine-rho-0.6-singleton-f1\endcsname{0.791}
\expandafter\newcommand\csname mc@intrinsic-structural-cosine-rho-0.6-v-measure\endcsname{0.692}
\expandafter\newcommand\csname mc@intrinsic-surface-bge-hdbscan-rho-0.2-ari\endcsname{0.524}
\expandafter\newcommand\csname mc@intrinsic-surface-bge-hdbscan-rho-0.2-b-cubed-f1\endcsname{0.747}
\expandafter\newcommand\csname mc@intrinsic-surface-bge-hdbscan-rho-0.2-contamination-mean\endcsname{0.158}
\expandafter\newcommand\csname mc@intrinsic-surface-bge-hdbscan-rho-0.2-coverage\endcsname{0.857}
\expandafter\newcommand\csname mc@intrinsic-surface-bge-hdbscan-rho-0.2-disco\endcsname{0.121}
\expandafter\newcommand\csname mc@intrinsic-surface-bge-hdbscan-rho-0.2-family-count-mae\endcsname{2}
\expandafter\newcommand\csname mc@intrinsic-surface-bge-hdbscan-rho-0.2-nmi\endcsname{0.860}
\expandafter\newcommand\csname mc@intrinsic-surface-bge-hdbscan-rho-0.2-per-family-min-b3\endcsname{0.579}
\expandafter\newcommand\csname mc@intrinsic-surface-bge-hdbscan-rho-0.2-singleton-f1\endcsname{0.667}
\expandafter\newcommand\csname mc@intrinsic-surface-bge-hdbscan-rho-0.2-v-measure\endcsname{0.860}
\expandafter\newcommand\csname mc@intrinsic-surface-bge-hdbscan-rho-0.4-ari\endcsname{0.605}
\expandafter\newcommand\csname mc@intrinsic-surface-bge-hdbscan-rho-0.4-b-cubed-f1\endcsname{0.730}
\expandafter\newcommand\csname mc@intrinsic-surface-bge-hdbscan-rho-0.4-contamination-mean\endcsname{0.213}
\expandafter\newcommand\csname mc@intrinsic-surface-bge-hdbscan-rho-0.4-coverage\endcsname{0.857}
\expandafter\newcommand\csname mc@intrinsic-surface-bge-hdbscan-rho-0.4-disco\endcsname{0.042}
\expandafter\newcommand\csname mc@intrinsic-surface-bge-hdbscan-rho-0.4-family-count-mae\endcsname{2}
\expandafter\newcommand\csname mc@intrinsic-surface-bge-hdbscan-rho-0.4-nmi\endcsname{0.819}
\expandafter\newcommand\csname mc@intrinsic-surface-bge-hdbscan-rho-0.4-per-family-min-b3\endcsname{0.279}
\expandafter\newcommand\csname mc@intrinsic-surface-bge-hdbscan-rho-0.4-singleton-f1\endcsname{0.814}
\expandafter\newcommand\csname mc@intrinsic-surface-bge-hdbscan-rho-0.4-v-measure\endcsname{0.819}
\expandafter\newcommand\csname mc@intrinsic-surface-bge-hdbscan-rho-0.6-ari\endcsname{0.687}
\expandafter\newcommand\csname mc@intrinsic-surface-bge-hdbscan-rho-0.6-b-cubed-f1\endcsname{0.768}
\expandafter\newcommand\csname mc@intrinsic-surface-bge-hdbscan-rho-0.6-contamination-mean\endcsname{0.264}
\expandafter\newcommand\csname mc@intrinsic-surface-bge-hdbscan-rho-0.6-coverage\endcsname{0.848}
\expandafter\newcommand\csname mc@intrinsic-surface-bge-hdbscan-rho-0.6-disco\endcsname{-0.045}
\expandafter\newcommand\csname mc@intrinsic-surface-bge-hdbscan-rho-0.6-family-count-mae\endcsname{0}
\expandafter\newcommand\csname mc@intrinsic-surface-bge-hdbscan-rho-0.6-nmi\endcsname{0.788}
\expandafter\newcommand\csname mc@intrinsic-surface-bge-hdbscan-rho-0.6-per-family-min-b3\endcsname{0.263}
\expandafter\newcommand\csname mc@intrinsic-surface-bge-hdbscan-rho-0.6-singleton-f1\endcsname{0.890}
\expandafter\newcommand\csname mc@intrinsic-surface-bge-hdbscan-rho-0.6-v-measure\endcsname{0.788}
\expandafter\newcommand\csname mc@ledger-anchor-break-even-executions\endcsname{40.5}

\expandafter\newcommand\csname mc@oracle-on-common-keys-avg-linkage-support-floor-rho-0.4-native-pass-rate\endcsname{338/360 (93.9\%)}
\expandafter\newcommand\csname mc@oracle-on-common-keys-avg-linkage-support-floor-rho-0.4-pass-rate\endcsname{324/360 (90.0\%)}
\expandafter\newcommand\csname mc@oracle-on-common-keys-closed-set-kmeans-oraclek-rho-0.4-native-pass-rate\endcsname{338/360 (93.9\%)}
\expandafter\newcommand\csname mc@oracle-on-common-keys-closed-set-kmeans-oraclek-rho-0.4-pass-rate\endcsname{324/360 (90.0\%)}
\expandafter\newcommand\csname mc@oracle-on-common-keys-hybrid-signature-skeleton-rho-0.4-native-pass-rate\endcsname{308/330 (93.3\%)}
\expandafter\newcommand\csname mc@oracle-on-common-keys-hybrid-signature-skeleton-rho-0.4-pass-rate\endcsname{294/330 (89.1\%)}
\expandafter\newcommand\csname mc@oracle-on-common-keys-structural-cosine-rho-0.4-native-pass-rate\endcsname{323/345 (93.6\%)}
\expandafter\newcommand\csname mc@oracle-on-common-keys-structural-cosine-rho-0.4-pass-rate\endcsname{309/345 (89.6\%)}
\expandafter\newcommand\csname mc@post-hoc-grouping-density-minus-kmeans-rho-0.2-ci-hi\endcsname{0.029}
\expandafter\newcommand\csname mc@post-hoc-grouping-density-minus-kmeans-rho-0.2-ci-lo\endcsname{-0.098}
\expandafter\newcommand\csname mc@post-hoc-grouping-density-minus-kmeans-rho-0.2-mean-delta\endcsname{-0.034}
\expandafter\newcommand\csname mc@post-hoc-grouping-density-minus-kmeans-rho-0.2-n-families\endcsname{28}
\expandafter\newcommand\csname mc@post-hoc-grouping-density-minus-kmeans-rho-0.2-p-holm\endcsname{1.000}
\expandafter\newcommand\csname mc@post-hoc-grouping-density-minus-kmeans-rho-0.2-p-value\endcsname{0.333}
\expandafter\newcommand\csname mc@post-hoc-grouping-density-minus-kmeans-rho-0.2-wins\endcsname{6}
\expandafter\newcommand\csname mc@post-hoc-grouping-density-minus-kmeans-rho-0.4-ci-hi\endcsname{0.134}
\expandafter\newcommand\csname mc@post-hoc-grouping-density-minus-kmeans-rho-0.4-ci-lo\endcsname{0.014}
\expandafter\newcommand\csname mc@post-hoc-grouping-density-minus-kmeans-rho-0.4-mean-delta\endcsname{0.073}
\expandafter\newcommand\csname mc@post-hoc-grouping-density-minus-kmeans-rho-0.4-n-families\endcsname{28}
\expandafter\newcommand\csname mc@post-hoc-grouping-density-minus-kmeans-rho-0.4-p-holm\endcsname{0.258}
\expandafter\newcommand\csname mc@post-hoc-grouping-density-minus-kmeans-rho-0.4-p-value\endcsname{0.023}
\expandafter\newcommand\csname mc@post-hoc-grouping-density-minus-kmeans-rho-0.4-wins\endcsname{14}
\expandafter\newcommand\csname mc@post-hoc-grouping-density-minus-kmeans-rho-0.6-ci-hi\endcsname{0.279}
\expandafter\newcommand\csname mc@post-hoc-grouping-density-minus-kmeans-rho-0.6-ci-lo\endcsname{0.111}
\expandafter\newcommand\csname mc@post-hoc-grouping-density-minus-kmeans-rho-0.6-mean-delta\endcsname{0.193}
\expandafter\newcommand\csname mc@post-hoc-grouping-density-minus-kmeans-rho-0.6-n-families\endcsname{28}
\expandafter\newcommand\csname mc@post-hoc-grouping-density-minus-kmeans-rho-0.6-p-holm\endcsname{0.003}
\expandafter\newcommand\csname mc@post-hoc-grouping-density-minus-kmeans-rho-0.6-p-value\endcsname{0.000}
\expandafter\newcommand\csname mc@post-hoc-grouping-density-minus-kmeans-rho-0.6-wins\endcsname{19}
\expandafter\newcommand\csname mc@prereg-H1a-agglomerative-minus-surface-rho-0.2-ci-hi\endcsname{0.060}
\expandafter\newcommand\csname mc@prereg-H1a-agglomerative-minus-surface-rho-0.2-ci-lo\endcsname{-0.126}
\expandafter\newcommand\csname mc@prereg-H1a-agglomerative-minus-surface-rho-0.2-mean-delta\endcsname{-0.031}
\expandafter\newcommand\csname mc@prereg-H1a-agglomerative-minus-surface-rho-0.2-p-holm\endcsname{1.000}
\expandafter\newcommand\csname mc@prereg-H1a-agglomerative-minus-surface-rho-0.2-p-value\endcsname{0.532}
\expandafter\newcommand\csname mc@prereg-H1a-agglomerative-minus-surface-rho-0.2-wins\endcsname{8}
\expandafter\newcommand\csname mc@prereg-H1a-agglomerative-minus-surface-rho-0.4-ci-hi\endcsname{0.039}
\expandafter\newcommand\csname mc@prereg-H1a-agglomerative-minus-surface-rho-0.4-ci-lo\endcsname{-0.147}
\expandafter\newcommand\csname mc@prereg-H1a-agglomerative-minus-surface-rho-0.4-mean-delta\endcsname{-0.053}
\expandafter\newcommand\csname mc@prereg-H1a-agglomerative-minus-surface-rho-0.4-p-holm\endcsname{1.000}
\expandafter\newcommand\csname mc@prereg-H1a-agglomerative-minus-surface-rho-0.4-p-value\endcsname{0.297}
\expandafter\newcommand\csname mc@prereg-H1a-agglomerative-minus-surface-rho-0.4-wins\endcsname{10}
\expandafter\newcommand\csname mc@prereg-H1a-agglomerative-minus-surface-rho-0.6-ci-hi\endcsname{0.037}
\expandafter\newcommand\csname mc@prereg-H1a-agglomerative-minus-surface-rho-0.6-ci-lo\endcsname{-0.124}
\expandafter\newcommand\csname mc@prereg-H1a-agglomerative-minus-surface-rho-0.6-mean-delta\endcsname{-0.040}
\expandafter\newcommand\csname mc@prereg-H1a-agglomerative-minus-surface-rho-0.6-p-holm\endcsname{1.000}
\expandafter\newcommand\csname mc@prereg-H1a-agglomerative-minus-surface-rho-0.6-p-value\endcsname{0.359}
\expandafter\newcommand\csname mc@prereg-H1a-agglomerative-minus-surface-rho-0.6-wins\endcsname{12}
\expandafter\newcommand\csname mc@prereg-H1a-cosine-minus-surface-rho-0.2-ci-hi\endcsname{-0.025}
\expandafter\newcommand\csname mc@prereg-H1a-cosine-minus-surface-rho-0.2-ci-lo\endcsname{-0.209}
\expandafter\newcommand\csname mc@prereg-H1a-cosine-minus-surface-rho-0.2-mean-delta\endcsname{-0.116}
\expandafter\newcommand\csname mc@prereg-H1a-cosine-minus-surface-rho-0.2-p-holm\endcsname{0.214}
\expandafter\newcommand\csname mc@prereg-H1a-cosine-minus-surface-rho-0.2-p-value\endcsname{0.024}
\expandafter\newcommand\csname mc@prereg-H1a-cosine-minus-surface-rho-0.2-wins\endcsname{7}
\expandafter\newcommand\csname mc@prereg-H1a-cosine-minus-surface-rho-0.4-ci-hi\endcsname{-0.015}
\expandafter\newcommand\csname mc@prereg-H1a-cosine-minus-surface-rho-0.4-ci-lo\endcsname{-0.195}
\expandafter\newcommand\csname mc@prereg-H1a-cosine-minus-surface-rho-0.4-mean-delta\endcsname{-0.103}
\expandafter\newcommand\csname mc@prereg-H1a-cosine-minus-surface-rho-0.4-p-holm\endcsname{0.270}
\expandafter\newcommand\csname mc@prereg-H1a-cosine-minus-surface-rho-0.4-p-value\endcsname{0.038}
\expandafter\newcommand\csname mc@prereg-H1a-cosine-minus-surface-rho-0.4-wins\endcsname{8}
\expandafter\newcommand\csname mc@prereg-H1a-cosine-minus-surface-rho-0.6-ci-hi\endcsname{-0.015}
\expandafter\newcommand\csname mc@prereg-H1a-cosine-minus-surface-rho-0.6-ci-lo\endcsname{-0.175}
\expandafter\newcommand\csname mc@prereg-H1a-cosine-minus-surface-rho-0.6-mean-delta\endcsname{-0.095}
\expandafter\newcommand\csname mc@prereg-H1a-cosine-minus-surface-rho-0.6-p-holm\endcsname{0.270}
\expandafter\newcommand\csname mc@prereg-H1a-cosine-minus-surface-rho-0.6-p-value\endcsname{0.034}
\expandafter\newcommand\csname mc@prereg-H1a-cosine-minus-surface-rho-0.6-wins\endcsname{8}
\expandafter\newcommand\csname mc@prereg-H1b-hybrid-minus-best-component-rho-0.2-ci-hi\endcsname{-0.079}
\expandafter\newcommand\csname mc@prereg-H1b-hybrid-minus-best-component-rho-0.2-ci-lo\endcsname{-0.264}
\expandafter\newcommand\csname mc@prereg-H1b-hybrid-minus-best-component-rho-0.2-mean-delta\endcsname{-0.168}
\expandafter\newcommand\csname mc@prereg-H1b-hybrid-minus-best-component-rho-0.2-p-holm\endcsname{0.014}
\expandafter\newcommand\csname mc@prereg-H1b-hybrid-minus-best-component-rho-0.2-p-value\endcsname{0.001}
\expandafter\newcommand\csname mc@prereg-H1b-hybrid-minus-best-component-rho-0.2-wins\endcsname{1}
\expandafter\newcommand\csname mc@prereg-H1b-hybrid-minus-best-component-rho-0.4-ci-hi\endcsname{-0.054}
\expandafter\newcommand\csname mc@prereg-H1b-hybrid-minus-best-component-rho-0.4-ci-lo\endcsname{-0.238}
\expandafter\newcommand\csname mc@prereg-H1b-hybrid-minus-best-component-rho-0.4-mean-delta\endcsname{-0.142}
\expandafter\newcommand\csname mc@prereg-H1b-hybrid-minus-best-component-rho-0.4-p-holm\endcsname{0.048}
\expandafter\newcommand\csname mc@prereg-H1b-hybrid-minus-best-component-rho-0.4-p-value\endcsname{0.004}
\expandafter\newcommand\csname mc@prereg-H1b-hybrid-minus-best-component-rho-0.4-wins\endcsname{2}
\expandafter\newcommand\csname mc@prereg-H1b-hybrid-minus-best-component-rho-0.6-ci-hi\endcsname{-0.057}
\expandafter\newcommand\csname mc@prereg-H1b-hybrid-minus-best-component-rho-0.6-ci-lo\endcsname{-0.194}
\expandafter\newcommand\csname mc@prereg-H1b-hybrid-minus-best-component-rho-0.6-mean-delta\endcsname{-0.123}
\expandafter\newcommand\csname mc@prereg-H1b-hybrid-minus-best-component-rho-0.6-p-holm\endcsname{0.019}
\expandafter\newcommand\csname mc@prereg-H1b-hybrid-minus-best-component-rho-0.6-p-value\endcsname{0.002}
\expandafter\newcommand\csname mc@prereg-H1b-hybrid-minus-best-component-rho-0.6-wins\endcsname{2}
\expandafter\newcommand\csname mc@prereg-H2a-open-minus-closed-rho-0.2-ci-hi\endcsname{0.019}
\expandafter\newcommand\csname mc@prereg-H2a-open-minus-closed-rho-0.2-ci-lo\endcsname{-0.124}
\expandafter\newcommand\csname mc@prereg-H2a-open-minus-closed-rho-0.2-discordant-closed-only\endcsname{10}
\expandafter\newcommand\csname mc@prereg-H2a-open-minus-closed-rho-0.2-discordant-open-only\endcsname{5}
\expandafter\newcommand\csname mc@prereg-H2a-open-minus-closed-rho-0.2-mean-delta\endcsname{-0.048}
\expandafter\newcommand\csname mc@prereg-H2a-open-minus-closed-rho-0.2-n-pairs\endcsname{105}
\expandafter\newcommand\csname mc@prereg-H2a-open-minus-closed-rho-0.2-p-holm\endcsname{1.000}
\expandafter\newcommand\csname mc@prereg-H2a-open-minus-closed-rho-0.2-p-value\endcsname{0.234}
\expandafter\newcommand\csname mc@prereg-H2a-open-minus-closed-rho-0.4-ci-hi\endcsname{-0.013}
\expandafter\newcommand\csname mc@prereg-H2a-open-minus-closed-rho-0.4-ci-lo\endcsname{-0.113}
\expandafter\newcommand\csname mc@prereg-H2a-open-minus-closed-rho-0.4-discordant-closed-only\endcsname{38}
\expandafter\newcommand\csname mc@prereg-H2a-open-minus-closed-rho-0.4-discordant-open-only\endcsname{19}
\expandafter\newcommand\csname mc@prereg-H2a-open-minus-closed-rho-0.4-mean-delta\endcsname{-0.063}
\expandafter\newcommand\csname mc@prereg-H2a-open-minus-closed-rho-0.4-n-pairs\endcsname{300}
\expandafter\newcommand\csname mc@prereg-H2a-open-minus-closed-rho-0.4-p-holm\endcsname{0.136}
\expandafter\newcommand\csname mc@prereg-H2a-open-minus-closed-rho-0.4-p-value\endcsname{0.014}
\expandafter\newcommand\csname mc@prereg-H2a-open-minus-closed-rho-0.6-ci-hi\endcsname{0.111}
\expandafter\newcommand\csname mc@prereg-H2a-open-minus-closed-rho-0.6-ci-lo\endcsname{-0.111}
\expandafter\newcommand\csname mc@prereg-H2a-open-minus-closed-rho-0.6-discordant-closed-only\endcsname{13}
\expandafter\newcommand\csname mc@prereg-H2a-open-minus-closed-rho-0.6-discordant-open-only\endcsname{13}
\expandafter\newcommand\csname mc@prereg-H2a-open-minus-closed-rho-0.6-mean-delta\endcsname{0.000}
\expandafter\newcommand\csname mc@prereg-H2a-open-minus-closed-rho-0.6-n-pairs\endcsname{90}
\expandafter\newcommand\csname mc@prereg-H2a-open-minus-closed-rho-0.6-p-holm\endcsname{1.000}
\expandafter\newcommand\csname mc@prereg-H2a-open-minus-closed-rho-0.6-p-value\endcsname{1.000}
\expandafter\newcommand\csname mc@prereg-H2b-ci-hi\endcsname{0.317}
\expandafter\newcommand\csname mc@prereg-H2b-ci-lo\endcsname{-0.079}
\expandafter\newcommand\csname mc@prereg-H2b-p-value\endcsname{0.618}
\expandafter\newcommand\csname mc@prereg-H2b-slope\endcsname{0.119}
\expandafter\newcommand\csname mc@prereg-H2b-widening-slope-p-holm\endcsname{1.000}
\expandafter\newcommand\csname mc@prereg-H3-contam-ci-hi\endcsname{-0.096}
\expandafter\newcommand\csname mc@prereg-H3-contam-ci-lo\endcsname{-0.500}
\expandafter\newcommand\csname mc@prereg-H3-contam-n-cells\endcsname{256}
\expandafter\newcommand\csname mc@prereg-H3-contam-rho\endcsname{-0.296}

\expandafter\newcommand\csname mc@group-aa8502b-b3\endcsname{0.743}
\expandafter\newcommand\csname mc@group-api-overlap\endcsname{0.106}
\expandafter\newcommand\csname mc@group-average-mean-b3\endcsname{0.546}
\expandafter\newcommand\csname mc@group-bge-calls-mean-b3\endcsname{0.222}
\expandafter\newcommand\csname mc@group-bge-combined-avg-rho0.6-b3\endcsname{0.166}
\expandafter\newcommand\csname mc@group-bge-combined-rho0.6-b3\endcsname{0.356}
\expandafter\newcommand\csname mc@group-bge-distinct4-rho0.2\endcsname{0.886}
\expandafter\newcommand\csname mc@group-bge-distinct4-rho0.4\endcsname{0.903}
\expandafter\newcommand\csname mc@group-bge-distinct4-rho0.6\endcsname{0.893}
\expandafter\newcommand\csname mc@group-bge-inst-avg-rho0.2-b3\endcsname{0.820}
\expandafter\newcommand\csname mc@group-bge-inst-mean-b3\endcsname{0.695}
\expandafter\newcommand\csname mc@group-bge-inst-rho0.2-b3\endcsname{0.820}
\expandafter\newcommand\csname mc@group-bge-inst-rho0.4-b3\endcsname{0.820}
\expandafter\newcommand\csname mc@group-bge-inst-rho0.6-b3\endcsname{0.806}
\expandafter\newcommand\csname mc@group-call-cos-gap-bge\endcsname{0.090}
\expandafter\newcommand\csname mc@group-call-cos-gap-bge-inst\endcsname{0.367}
\expandafter\newcommand\csname mc@group-call-cos-gap-minilm\endcsname{0.164}
\expandafter\newcommand\csname mc@group-call-cos-gap-qwen\endcsname{0.112}
\expandafter\newcommand\csname mc@group-call-text-max-chars\endcsname{5023}
\expandafter\newcommand\csname mc@group-call-text-max-words\endcsname{105}
\expandafter\newcommand\csname mc@group-call-text-median-chars\endcsname{851.0}
\expandafter\newcommand\csname mc@group-call-text-median-words\endcsname{19.0}
\expandafter\newcommand\csname mc@group-call-text-min-chars\endcsname{223}
\expandafter\newcommand\csname mc@group-call-text-min-words\endcsname{6}
\expandafter\newcommand\csname mc@group-ceiling-b3\endcsname{0.963}
\expandafter\newcommand\csname mc@group-ceiling-gap-pp\endcsname{0.92}
\expandafter\newcommand\csname mc@group-clusterers\endcsname{6}
\expandafter\newcommand\csname mc@group-complete-linkage-rho0.2-b3\endcsname{0.963}
\expandafter\newcommand\csname mc@group-complete-linkage-rho0.4-b3\endcsname{0.939}
\expandafter\newcommand\csname mc@group-complete-linkage-rho0.6-b3\endcsname{0.939}
\expandafter\newcommand\csname mc@group-complete-mean-b3\endcsname{0.580}
\expandafter\newcommand\csname mc@group-cross-dup-groups\endcsname{0}
\expandafter\newcommand\csname mc@group-dbscan-fraction-l28\endcsname{57.8}
\expandafter\newcommand\csname mc@group-dbscan-mean-b3\endcsname{0.388}
\expandafter\newcommand\csname mc@group-dbscan-pairs-l28\endcsname{45}
\expandafter\newcommand\csname mc@group-dbscan-pairs-l30\endcsname{45}
\expandafter\newcommand\csname mc@group-dbscan-pairs-l30-failed\endcsname{45}
\expandafter\newcommand\csname mc@group-dbscan-redundant-l28\endcsname{26}
\expandafter\newcommand\csname mc@group-dbscan-redundant-l30\endcsname{22}
\expandafter\newcommand\csname mc@group-dbscan-redundant-l30-failed\endcsname{27}
\expandafter\newcommand\csname mc@group-distinct-instructions\endcsname{87}
\expandafter\newcommand\csname mc@group-distinct4-vs-fulldup-pp\endcsname{2.18}
\expandafter\newcommand\csname mc@group-distinct4-vs-reduced-pp\endcsname{10.23}
\expandafter\newcommand\csname mc@group-distinct4-vs-rest-cells\endcsname{270}
\expandafter\newcommand\csname mc@group-distinct4-vs-rest-mean-pp\endcsname{4.48}
\expandafter\newcommand\csname mc@group-distinct4-vs-rest-median-pp\endcsname{4.28}
\expandafter\newcommand\csname mc@group-distinct4-vs-rest-positive-cells\endcsname{202}
\expandafter\newcommand\csname mc@group-duplicate-extra\endcsname{21}
\expandafter\newcommand\csname mc@group-fig3-representations\endcsname{5}
\expandafter\newcommand\csname mc@group-fit-recurring-traces\endcsname{108}
\expandafter\newcommand\csname mc@group-fixed-hdbscan-l28\endcsname{0.757}
\expandafter\newcommand\csname mc@group-full-distinct-families\endcsname{14}
\expandafter\newcommand\csname mc@group-full-dup-families\endcsname{10}
\expandafter\newcommand\csname mc@group-h1b-bge-max-pp\endcsname{42.92}
\expandafter\newcommand\csname mc@group-h1b-bge-min-pp\endcsname{-10.36}
\expandafter\newcommand\csname mc@group-h1b-bge-p05\endcsname{4}
\expandafter\newcommand\csname mc@group-h1b-bge-positive\endcsname{4}
\expandafter\newcommand\csname mc@group-h1b-contrasts\endcsname{18}
\expandafter\newcommand\csname mc@group-h1b-signature-max-pp\endcsname{30.00}
\expandafter\newcommand\csname mc@group-h1b-signature-min-pp\endcsname{8.21}
\expandafter\newcommand\csname mc@group-h1b-signature-p05\endcsname{15}
\expandafter\newcommand\csname mc@group-h1b-signature-positive\endcsname{18}
\expandafter\newcommand\csname mc@group-h1b-skeleton-max-pp\endcsname{20.58}
\expandafter\newcommand\csname mc@group-h1b-skeleton-min-pp\endcsname{-3.74}
\expandafter\newcommand\csname mc@group-h1b-skeleton-p05\endcsname{6}
\expandafter\newcommand\csname mc@group-h1b-skeleton-positive\endcsname{13}
\expandafter\newcommand\csname mc@group-hdbscan-mean-b3\endcsname{0.616}
\expandafter\newcommand\csname mc@group-hybrid-mean-b3\endcsname{0.710}
\expandafter\newcommand\csname mc@group-hybrid-w25-mean\endcsname{0.643}
\expandafter\newcommand\csname mc@group-hybrid-w75-mean\endcsname{0.666}
\expandafter\newcommand\csname mc@group-l28-families\endcsname{28}
\expandafter\newcommand\csname mc@group-l28-mean-b3\endcsname{0.532}
\expandafter\newcommand\csname mc@group-l28-oneoffs-rho0.2\endcsname{28}
\expandafter\newcommand\csname mc@group-l28-oneoffs-rho0.4\endcsname{75}
\expandafter\newcommand\csname mc@group-l28-oneoffs-rho0.6\endcsname{168}
\expandafter\newcommand\csname mc@group-l28-recurring-traces\endcsname{112}
\expandafter\newcommand\csname mc@group-l28-rho0.2-mean-b3\endcsname{0.625}
\expandafter\newcommand\csname mc@group-l28-rho0.4-mean-b3\endcsname{0.509}
\expandafter\newcommand\csname mc@group-l28-rho0.6-mean-b3\endcsname{0.462}
\expandafter\newcommand\csname mc@group-l30-families\endcsname{30}
\expandafter\newcommand\csname mc@group-l30-oneoffs-rho0.2\endcsname{30}
\expandafter\newcommand\csname mc@group-l30-oneoffs-rho0.4\endcsname{80}
\expandafter\newcommand\csname mc@group-l30-oneoffs-rho0.6\endcsname{180}
\expandafter\newcommand\csname mc@group-l30-recurring-traces\endcsname{120}
\expandafter\newcommand\csname mc@group-lex-across\endcsname{0.125}
\expandafter\newcommand\csname mc@group-lex-within\endcsname{0.856}
\expandafter\newcommand\csname mc@group-minilm-calls-mean-b3\endcsname{0.193}
\expandafter\newcommand\csname mc@group-n-cells\endcsname{810}
\expandafter\newcommand\csname mc@group-n-l28-cells\endcsname{270}
\expandafter\newcommand\csname mc@group-n-l30-cells\endcsname{540}
\expandafter\newcommand\csname mc@group-oracle-kmeans-mean-b3\endcsname{0.648}
\expandafter\newcommand\csname mc@group-qwen-calls-mean-b3\endcsname{0.213}
\expandafter\newcommand\csname mc@group-ratios\endcsname{3}
\expandafter\newcommand\csname mc@group-reduced-families\endcsname{4}
\expandafter\newcommand\csname mc@group-representations\endcsname{15}
\expandafter\newcommand\csname mc@group-selected-hdbscan-l28\endcsname{0.616}
\expandafter\newcommand\csname mc@group-singleton-families\endcsname{180}
\expandafter\newcommand\csname mc@group-singletons-total\endcsname{180}
\expandafter\newcommand\csname mc@group-support-floor2-mean-b3\endcsname{0.535}
\expandafter\newcommand\csname mc@group-support-floor3-mean-b3\endcsname{0.532}
\expandafter\newcommand\csname mc@group-support-floor4-mean-b3\endcsname{0.512}
\expandafter\newcommand\csname mc@group-tfidf-avg-b3\endcsname{0.954}
\expandafter\newcommand\csname mc@group-tfidf-best-b3\endcsname{0.963}
\expandafter\newcommand\csname mc@group-tfidf-distinct4-b3\endcsname{1.000}
\expandafter\newcommand\csname mc@group-tfidf-mean-b3\endcsname{0.786}
\expandafter\newcommand\csname mc@group-tfidf-rho0.2-b3\endcsname{0.954}
\expandafter\newcommand\csname mc@group-tfidf-rho0.4-b3\endcsname{0.954}
\expandafter\newcommand\csname mc@group-tfidf-rho0.6-b3\endcsname{0.954}
\expandafter\newcommand\csname mc@group-tfidf-vs-bge-rho0.2-ci-hi\endcsname{21.06}
\expandafter\newcommand\csname mc@group-tfidf-vs-bge-rho0.2-ci-lo\endcsname{6.45}
\expandafter\newcommand\csname mc@group-tfidf-vs-bge-rho0.2-delta-pp\endcsname{13.38}
\expandafter\newcommand\csname mc@group-tfidf-vs-bge-rho0.2-losses\endcsname{0}
\expandafter\newcommand\csname mc@group-tfidf-vs-bge-rho0.2-ties\endcsname{17}
\expandafter\newcommand\csname mc@group-tfidf-vs-bge-rho0.2-wins\endcsname{11}
\expandafter\newcommand\csname mc@group-tfidf-vs-bge-rho0.4-ci-hi\endcsname{20.94}
\expandafter\newcommand\csname mc@group-tfidf-vs-bge-rho0.4-ci-lo\endcsname{6.72}
\expandafter\newcommand\csname mc@group-tfidf-vs-bge-rho0.4-delta-pp\endcsname{13.45}
\expandafter\newcommand\csname mc@group-tfidf-vs-bge-rho0.4-losses\endcsname{0}
\expandafter\newcommand\csname mc@group-tfidf-vs-bge-rho0.4-ties\endcsname{15}
\expandafter\newcommand\csname mc@group-tfidf-vs-bge-rho0.4-wins\endcsname{13}
\expandafter\newcommand\csname mc@group-tfidf-vs-bge-rho0.6-ci-hi\endcsname{22.38}
\expandafter\newcommand\csname mc@group-tfidf-vs-bge-rho0.6-ci-lo\endcsname{7.75}
\expandafter\newcommand\csname mc@group-tfidf-vs-bge-rho0.6-delta-pp\endcsname{14.79}
\expandafter\newcommand\csname mc@group-tfidf-vs-bge-rho0.6-losses\endcsname{0}
\expandafter\newcommand\csname mc@group-tfidf-vs-bge-rho0.6-ties\endcsname{15}
\expandafter\newcommand\csname mc@group-tfidf-vs-bge-rho0.6-wins\endcsname{13}
\expandafter\newcommand\csname mc@group-threshold-mean-b3\endcsname{0.417}
\expandafter\newcommand\csname mc@group-within-dup-groups\endcsname{11}

\providecommand{\D}[1]{\csname dsmc@#1\endcsname}
\expandafter\newcommand\csname dsmc@adj-avg04\endcsname{69.6\%}
\expandafter\newcommand\csname dsmc@adj-full\endcsname{89.3\%}
\expandafter\newcommand\csname dsmc@adj-guided\endcsname{53.3\%}
\expandafter\newcommand\csname dsmc@adj-hybrid02\endcsname{63.3\%}
\expandafter\newcommand\csname dsmc@adj-hybrid04\endcsname{60.2\%}
\expandafter\newcommand\csname dsmc@adj-hybrid06\endcsname{57.3\%}
\expandafter\newcommand\csname dsmc@adj-kmeans02\endcsname{77.3\%}
\expandafter\newcommand\csname dsmc@adj-kmeans04\endcsname{65.3\%}
\expandafter\newcommand\csname dsmc@adj-kmeans06\endcsname{50.7\%}
\expandafter\newcommand\csname dsmc@adj-nofilter\endcsname{56.0\%}
\expandafter\newcommand\csname dsmc@adj-oracle\endcsname{86.4\%}
\expandafter\newcommand\csname dsmc@adj-single\endcsname{55.3\%}
\expandafter\newcommand\csname dsmc@adj-struct02\endcsname{52.0\%}
\expandafter\newcommand\csname dsmc@adj-struct04\endcsname{56.7\%}
\expandafter\newcommand\csname dsmc@adj-struct06\endcsname{56.7\%}
\expandafter\newcommand\csname dsmc@b3flips-cont\endcsname{6/14}
\expandafter\newcommand\csname dsmc@b3flips-cont-common\endcsname{8/13}
\expandafter\newcommand\csname dsmc@b3flips-lower\endcsname{6/14}
\expandafter\newcommand\csname dsmc@b3flips-lower-common\endcsname{4/13}
\expandafter\newcommand\csname dsmc@b3flips-orig\endcsname{6/14}
\expandafter\newcommand\csname dsmc@b3flips-orig-common\endcsname{6/14}
\expandafter\newcommand\csname dsmc@b3flips-upper\endcsname{5/14}
\expandafter\newcommand\csname dsmc@b3flips-upper-common\endcsname{9/14}
\expandafter\newcommand\csname dsmc@best-avg-full\endcsname{-4.4}
\expandafter\newcommand\csname dsmc@best-avg-t3\endcsname{-1.1}
\expandafter\newcommand\csname dsmc@best-avgkm-19\endcsname{0.0}
\expandafter\newcommand\csname dsmc@best-avgkm-23\endcsname{+4.3}
\expandafter\newcommand\csname dsmc@best-h2a-02\endcsname{-5.7}
\expandafter\newcommand\csname dsmc@best-h2a-04\endcsname{-4.7}
\expandafter\newcommand\csname dsmc@best-h2a-06\endcsname{+5.6}
\expandafter\newcommand\csname dsmc@best-hybrid-full\endcsname{-10.3}
\expandafter\newcommand\csname dsmc@best-hybrid-t3\endcsname{-6.7}
\expandafter\newcommand\csname dsmc@best-kmeans-full\endcsname{-10.0}
\expandafter\newcommand\csname dsmc@best-kmeans-t3\endcsname{-6.7}
\expandafter\newcommand\csname dsmc@best-oracle-full\endcsname{-1.1}
\expandafter\newcommand\csname dsmc@best-struct-full\endcsname{-18.8}
\expandafter\newcommand\csname dsmc@best-struct-t3\endcsname{-15.4}
\expandafter\newcommand\csname dsmc@cond-avg04\endcsname{86.9\%}
\expandafter\newcommand\csname dsmc@cond-full\endcsname{89.3\%}
\expandafter\newcommand\csname dsmc@cond-guided\endcsname{69.6\%}
\expandafter\newcommand\csname dsmc@cond-hi-avg04\endcsname{96.4\%}
\expandafter\newcommand\csname dsmc@cond-hi-full\endcsname{96.0\%}
\expandafter\newcommand\csname dsmc@cond-hi-guided\endcsname{84.3\%}
\expandafter\newcommand\csname dsmc@cond-hi-hybrid02\endcsname{99.1\%}
\expandafter\newcommand\csname dsmc@cond-hi-hybrid04\endcsname{94.2\%}
\expandafter\newcommand\csname dsmc@cond-hi-hybrid06\endcsname{88.7\%}
\expandafter\newcommand\csname dsmc@cond-hi-kmeans02\endcsname{97.7\%}
\expandafter\newcommand\csname dsmc@cond-hi-kmeans04\endcsname{93.6\%}
\expandafter\newcommand\csname dsmc@cond-hi-kmeans06\endcsname{92.0\%}
\expandafter\newcommand\csname dsmc@cond-hi-nofilter\endcsname{87.8\%}
\expandafter\newcommand\csname dsmc@cond-hi-oracle\endcsname{95.3\%}
\expandafter\newcommand\csname dsmc@cond-hi-single\endcsname{68.0\%}
\expandafter\newcommand\csname dsmc@cond-hi-struct02\endcsname{87.3\%}
\expandafter\newcommand\csname dsmc@cond-hi-struct04\endcsname{86.4\%}
\expandafter\newcommand\csname dsmc@cond-hi-struct06\endcsname{88.7\%}
\expandafter\newcommand\csname dsmc@cond-hybrid02\endcsname{86.4\%}
\expandafter\newcommand\csname dsmc@cond-hybrid04\endcsname{82.1\%}
\expandafter\newcommand\csname dsmc@cond-hybrid06\endcsname{74.8\%}
\expandafter\newcommand\csname dsmc@cond-kmeans02\endcsname{89.2\%}
\expandafter\newcommand\csname dsmc@cond-kmeans04\endcsname{81.7\%}
\expandafter\newcommand\csname dsmc@cond-kmeans06\endcsname{76.0\%}
\expandafter\newcommand\csname dsmc@cond-lo-avg04\endcsname{75.8\%}
\expandafter\newcommand\csname dsmc@cond-lo-full\endcsname{80.0\%}
\expandafter\newcommand\csname dsmc@cond-lo-guided\endcsname{53.0\%}
\expandafter\newcommand\csname dsmc@cond-lo-hybrid02\endcsname{71.8\%}
\expandafter\newcommand\csname dsmc@cond-lo-hybrid04\endcsname{67.6\%}
\expandafter\newcommand\csname dsmc@cond-lo-hybrid06\endcsname{59.1\%}
\expandafter\newcommand\csname dsmc@cond-lo-kmeans02\endcsname{78.5\%}
\expandafter\newcommand\csname dsmc@cond-lo-kmeans04\endcsname{67.5\%}
\expandafter\newcommand\csname dsmc@cond-lo-kmeans06\endcsname{58.0\%}
\expandafter\newcommand\csname dsmc@cond-lo-nofilter\endcsname{56.5\%}
\expandafter\newcommand\csname dsmc@cond-lo-oracle\endcsname{75.6\%}
\expandafter\newcommand\csname dsmc@cond-lo-single\endcsname{42.7\%}
\expandafter\newcommand\csname dsmc@cond-lo-struct02\endcsname{53.6\%}
\expandafter\newcommand\csname dsmc@cond-lo-struct04\endcsname{59.7\%}
\expandafter\newcommand\csname dsmc@cond-lo-struct06\endcsname{57.4\%}
\expandafter\newcommand\csname dsmc@cond-nofilter\endcsname{73.0\%}
\expandafter\newcommand\csname dsmc@cond-oracle\endcsname{86.4\%}
\expandafter\newcommand\csname dsmc@cond-single\endcsname{55.3\%}
\expandafter\newcommand\csname dsmc@cond-struct02\endcsname{70.9\%}
\expandafter\newcommand\csname dsmc@cond-struct04\endcsname{73.9\%}
\expandafter\newcommand\csname dsmc@cond-struct06\endcsname{73.9\%}
\expandafter\newcommand\csname dsmc@cont-adj-avg04\endcsname{72.4\%}
\expandafter\newcommand\csname dsmc@cont-adj-full\endcsname{89.3\%}
\expandafter\newcommand\csname dsmc@cont-adj-guided\endcsname{57.3\%}
\expandafter\newcommand\csname dsmc@cont-adj-hybrid02\endcsname{63.3\%}
\expandafter\newcommand\csname dsmc@cont-adj-hybrid04\endcsname{61.6\%}
\expandafter\newcommand\csname dsmc@cont-adj-hybrid06\endcsname{60.7\%}
\expandafter\newcommand\csname dsmc@cont-adj-kmeans02\endcsname{78.7\%}
\expandafter\newcommand\csname dsmc@cont-adj-kmeans04\endcsname{67.6\%}
\expandafter\newcommand\csname dsmc@cont-adj-kmeans06\endcsname{54.0\%}
\expandafter\newcommand\csname dsmc@cont-adj-nofilter\endcsname{59.3\%}
\expandafter\newcommand\csname dsmc@cont-adj-oracle\endcsname{88.2\%}
\expandafter\newcommand\csname dsmc@cont-adj-single\endcsname{57.3\%}
\expandafter\newcommand\csname dsmc@cont-adj-struct02\endcsname{52.0\%}
\expandafter\newcommand\csname dsmc@cont-adj-struct04\endcsname{58.2\%}
\expandafter\newcommand\csname dsmc@cont-adj-struct06\endcsname{58.0\%}
\expandafter\newcommand\csname dsmc@cont-avg-full\endcsname{-4.4}
\expandafter\newcommand\csname dsmc@cont-avg-full-left-passes\endcsname{326}
\expandafter\newcommand\csname dsmc@cont-avg-full-left-pct\endcsname{90.6\%}
\expandafter\newcommand\csname dsmc@cont-avg-full-left-runs\endcsname{360}
\expandafter\newcommand\csname dsmc@cont-avg-full-right-passes\endcsname{114}
\expandafter\newcommand\csname dsmc@cont-avg-full-right-pct\endcsname{95.0\%}
\expandafter\newcommand\csname dsmc@cont-avg-full-right-runs\endcsname{120}
\expandafter\newcommand\csname dsmc@cont-avg-t3\endcsname{-1.7}
\expandafter\newcommand\csname dsmc@cont-avg-t3-left-passes\endcsname{326}
\expandafter\newcommand\csname dsmc@cont-avg-t3-left-pct\endcsname{90.6\%}
\expandafter\newcommand\csname dsmc@cont-avg-t3-left-runs\endcsname{360}
\expandafter\newcommand\csname dsmc@cont-avg-t3-right-passes\endcsname{332}
\expandafter\newcommand\csname dsmc@cont-avg-t3-right-pct\endcsname{92.2\%}
\expandafter\newcommand\csname dsmc@cont-avg-t3-right-runs\endcsname{360}
\expandafter\newcommand\csname dsmc@cont-avgkm-19\endcsname{-2.8}
\expandafter\newcommand\csname dsmc@cont-avgkm-19-left-passes\endcsname{251}
\expandafter\newcommand\csname dsmc@cont-avgkm-19-left-pct\endcsname{88.1\%}
\expandafter\newcommand\csname dsmc@cont-avgkm-19-right-passes\endcsname{259}
\expandafter\newcommand\csname dsmc@cont-avgkm-19-right-pct\endcsname{90.9\%}
\expandafter\newcommand\csname dsmc@cont-avgkm-19-runs\endcsname{285}
\expandafter\newcommand\csname dsmc@cont-avgkm-23\endcsname{+2.0}
\expandafter\newcommand\csname dsmc@cont-avgkm-23-left-passes\endcsname{311}
\expandafter\newcommand\csname dsmc@cont-avgkm-23-left-pct\endcsname{90.1\%}
\expandafter\newcommand\csname dsmc@cont-avgkm-23-right-passes\endcsname{304}
\expandafter\newcommand\csname dsmc@cont-avgkm-23-right-pct\endcsname{88.1\%}
\expandafter\newcommand\csname dsmc@cont-avgkm-23-runs\endcsname{345}
\expandafter\newcommand\csname dsmc@cont-cond-avg04\endcsname{90.6\%}
\expandafter\newcommand\csname dsmc@cont-cond-full\endcsname{89.3\%}
\expandafter\newcommand\csname dsmc@cont-cond-guided\endcsname{74.8\%}
\expandafter\newcommand\csname dsmc@cont-cond-hi-avg04\endcsname{98.9\%}
\expandafter\newcommand\csname dsmc@cont-cond-hi-full\endcsname{96.0\%}
\expandafter\newcommand\csname dsmc@cont-cond-hi-guided\endcsname{89.6\%}
\expandafter\newcommand\csname dsmc@cont-cond-hi-hybrid02\endcsname{99.1\%}
\expandafter\newcommand\csname dsmc@cont-cond-hi-hybrid04\endcsname{95.8\%}
\expandafter\newcommand\csname dsmc@cont-cond-hi-hybrid06\endcsname{91.3\%}
\expandafter\newcommand\csname dsmc@cont-cond-hi-kmeans02\endcsname{99.2\%}
\expandafter\newcommand\csname dsmc@cont-cond-hi-kmeans04\endcsname{95.8\%}
\expandafter\newcommand\csname dsmc@cont-cond-hi-kmeans06\endcsname{94.0\%}
\expandafter\newcommand\csname dsmc@cont-cond-hi-nofilter\endcsname{91.3\%}
\expandafter\newcommand\csname dsmc@cont-cond-hi-oracle\endcsname{96.9\%}
\expandafter\newcommand\csname dsmc@cont-cond-hi-single\endcsname{70.0\%}
\expandafter\newcommand\csname dsmc@cont-cond-hi-struct02\endcsname{87.3\%}
\expandafter\newcommand\csname dsmc@cont-cond-hi-struct04\endcsname{88.7\%}
\expandafter\newcommand\csname dsmc@cont-cond-hi-struct06\endcsname{90.4\%}
\expandafter\newcommand\csname dsmc@cont-cond-hybrid02\endcsname{86.4\%}
\expandafter\newcommand\csname dsmc@cont-cond-hybrid04\endcsname{83.9\%}
\expandafter\newcommand\csname dsmc@cont-cond-hybrid06\endcsname{79.1\%}
\expandafter\newcommand\csname dsmc@cont-cond-kmeans02\endcsname{90.8\%}
\expandafter\newcommand\csname dsmc@cont-cond-kmeans04\endcsname{84.4\%}
\expandafter\newcommand\csname dsmc@cont-cond-kmeans06\endcsname{81.0\%}
\expandafter\newcommand\csname dsmc@cont-cond-lo-avg04\endcsname{79.7\%}
\expandafter\newcommand\csname dsmc@cont-cond-lo-full\endcsname{80.0\%}
\expandafter\newcommand\csname dsmc@cont-cond-lo-guided\endcsname{58.3\%}
\expandafter\newcommand\csname dsmc@cont-cond-lo-hybrid02\endcsname{71.8\%}
\expandafter\newcommand\csname dsmc@cont-cond-lo-hybrid04\endcsname{69.1\%}
\expandafter\newcommand\csname dsmc@cont-cond-lo-hybrid06\endcsname{64.3\%}
\expandafter\newcommand\csname dsmc@cont-cond-lo-kmeans02\endcsname{80.0\%}
\expandafter\newcommand\csname dsmc@cont-cond-lo-kmeans04\endcsname{70.3\%}
\expandafter\newcommand\csname dsmc@cont-cond-lo-kmeans06\endcsname{65.0\%}
\expandafter\newcommand\csname dsmc@cont-cond-lo-nofilter\endcsname{60.9\%}
\expandafter\newcommand\csname dsmc@cont-cond-lo-oracle\endcsname{77.3\%}
\expandafter\newcommand\csname dsmc@cont-cond-lo-single\endcsname{44.7\%}
\expandafter\newcommand\csname dsmc@cont-cond-lo-struct02\endcsname{53.6\%}
\expandafter\newcommand\csname dsmc@cont-cond-lo-struct04\endcsname{61.4\%}
\expandafter\newcommand\csname dsmc@cont-cond-lo-struct06\endcsname{59.1\%}
\expandafter\newcommand\csname dsmc@cont-cond-nofilter\endcsname{77.4\%}
\expandafter\newcommand\csname dsmc@cont-cond-oracle\endcsname{88.2\%}
\expandafter\newcommand\csname dsmc@cont-cond-single\endcsname{57.3\%}
\expandafter\newcommand\csname dsmc@cont-cond-struct02\endcsname{70.9\%}
\expandafter\newcommand\csname dsmc@cont-cond-struct04\endcsname{75.9\%}
\expandafter\newcommand\csname dsmc@cont-cond-struct06\endcsname{75.7\%}
\expandafter\newcommand\csname dsmc@cont-fallback-avg04\endcsname{85.8\%}
\expandafter\newcommand\csname dsmc@cont-fallback-full\endcsname{89.3\%}
\expandafter\newcommand\csname dsmc@cont-fallback-guided\endcsname{74.0\%}
\expandafter\newcommand\csname dsmc@cont-fallback-hi-avg04\endcsname{95.3\%}
\expandafter\newcommand\csname dsmc@cont-fallback-hi-full\endcsname{96.0\%}
\expandafter\newcommand\csname dsmc@cont-fallback-hi-guided\endcsname{87.3\%}
\expandafter\newcommand\csname dsmc@cont-fallback-hi-hybrid02\endcsname{94.7\%}
\expandafter\newcommand\csname dsmc@cont-fallback-hi-hybrid04\endcsname{92.9\%}
\expandafter\newcommand\csname dsmc@cont-fallback-hi-hybrid06\endcsname{89.3\%}
\expandafter\newcommand\csname dsmc@cont-fallback-hi-kmeans02\endcsname{95.3\%}
\expandafter\newcommand\csname dsmc@cont-fallback-hi-kmeans04\endcsname{92.9\%}
\expandafter\newcommand\csname dsmc@cont-fallback-hi-kmeans06\endcsname{91.3\%}
\expandafter\newcommand\csname dsmc@cont-fallback-hi-nofilter\endcsname{88.7\%}
\expandafter\newcommand\csname dsmc@cont-fallback-hi-oracle\endcsname{96.9\%}
\expandafter\newcommand\csname dsmc@cont-fallback-hi-single\endcsname{70.0\%}
\expandafter\newcommand\csname dsmc@cont-fallback-hi-struct02\endcsname{86.0\%}
\expandafter\newcommand\csname dsmc@cont-fallback-hi-struct04\endcsname{86.7\%}
\expandafter\newcommand\csname dsmc@cont-fallback-hi-struct06\endcsname{87.3\%}
\expandafter\newcommand\csname dsmc@cont-fallback-hybrid02\endcsname{83.3\%}
\expandafter\newcommand\csname dsmc@cont-fallback-hybrid04\endcsname{81.6\%}
\expandafter\newcommand\csname dsmc@cont-fallback-hybrid06\endcsname{77.3\%}
\expandafter\newcommand\csname dsmc@cont-fallback-kmeans02\endcsname{85.3\%}
\expandafter\newcommand\csname dsmc@cont-fallback-kmeans04\endcsname{80.9\%}
\expandafter\newcommand\csname dsmc@cont-fallback-kmeans06\endcsname{80.0\%}
\expandafter\newcommand\csname dsmc@cont-fallback-lo-avg04\endcsname{74.2\%}
\expandafter\newcommand\csname dsmc@cont-fallback-lo-full\endcsname{80.0\%}
\expandafter\newcommand\csname dsmc@cont-fallback-lo-guided\endcsname{60.0\%}
\expandafter\newcommand\csname dsmc@cont-fallback-lo-hybrid02\endcsname{70.0\%}
\expandafter\newcommand\csname dsmc@cont-fallback-lo-hybrid04\endcsname{68.7\%}
\expandafter\newcommand\csname dsmc@cont-fallback-lo-hybrid06\endcsname{64.0\%}
\expandafter\newcommand\csname dsmc@cont-fallback-lo-kmeans02\endcsname{73.3\%}
\expandafter\newcommand\csname dsmc@cont-fallback-lo-kmeans04\endcsname{67.1\%}
\expandafter\newcommand\csname dsmc@cont-fallback-lo-kmeans06\endcsname{67.3\%}
\expandafter\newcommand\csname dsmc@cont-fallback-lo-nofilter\endcsname{62.0\%}
\expandafter\newcommand\csname dsmc@cont-fallback-lo-oracle\endcsname{77.3\%}
\expandafter\newcommand\csname dsmc@cont-fallback-lo-single\endcsname{44.7\%}
\expandafter\newcommand\csname dsmc@cont-fallback-lo-struct02\endcsname{56.7\%}
\expandafter\newcommand\csname dsmc@cont-fallback-lo-struct04\endcsname{61.8\%}
\expandafter\newcommand\csname dsmc@cont-fallback-lo-struct06\endcsname{60.0\%}
\expandafter\newcommand\csname dsmc@cont-fallback-nofilter\endcsname{76.0\%}
\expandafter\newcommand\csname dsmc@cont-fallback-oracle\endcsname{88.2\%}
\expandafter\newcommand\csname dsmc@cont-fallback-single\endcsname{57.3\%}
\expandafter\newcommand\csname dsmc@cont-fallback-struct02\endcsname{72.0\%}
\expandafter\newcommand\csname dsmc@cont-fallback-struct04\endcsname{74.9\%}
\expandafter\newcommand\csname dsmc@cont-fallback-struct06\endcsname{74.7\%}
\expandafter\newcommand\csname dsmc@cont-fresh-native\endcsname{52}
\expandafter\newcommand\csname dsmc@cont-fresh-native-only\endcsname{7}
\expandafter\newcommand\csname dsmc@cont-fresh-observed\endcsname{52}
\expandafter\newcommand\csname dsmc@cont-fresh-requests\endcsname{100}
\expandafter\newcommand\csname dsmc@cont-fresh-strengthened\endcsname{45}
\expandafter\newcommand\csname dsmc@cont-h2a-02\endcsname{-6.7}
\expandafter\newcommand\csname dsmc@cont-h2a-02-runs\endcsname{105}
\expandafter\newcommand\csname dsmc@cont-h2a-04\endcsname{-7.7}
\expandafter\newcommand\csname dsmc@cont-h2a-04-runs\endcsname{300}
\expandafter\newcommand\csname dsmc@cont-h2a-06\endcsname{0.0}
\expandafter\newcommand\csname dsmc@cont-h2a-06-runs\endcsname{90}
\expandafter\newcommand\csname dsmc@cont-h3-base-fam\endcsname{27}
\expandafter\newcommand\csname dsmc@cont-h3-base-hi\endcsname{0.596}
\expandafter\newcommand\csname dsmc@cont-h3-base-lo\endcsname{0.095}
\expandafter\newcommand\csname dsmc@cont-h3-base-n\endcsname{275}
\expandafter\newcommand\csname dsmc@cont-h3-base-rho\endcsname{0.362}
\expandafter\newcommand\csname dsmc@cont-h3-common-fam\endcsname{16}
\expandafter\newcommand\csname dsmc@cont-h3-common-hi\endcsname{0.645}
\expandafter\newcommand\csname dsmc@cont-h3-common-lo\endcsname{0.041}
\expandafter\newcommand\csname dsmc@cont-h3-common-n\endcsname{192}
\expandafter\newcommand\csname dsmc@cont-h3-common-rho\endcsname{0.348}
\expandafter\newcommand\csname dsmc@cont-h3-contam-common-fam\endcsname{16}
\expandafter\newcommand\csname dsmc@cont-h3-contam-common-hi\endcsname{0.051}
\expandafter\newcommand\csname dsmc@cont-h3-contam-common-lo\endcsname{-0.517}
\expandafter\newcommand\csname dsmc@cont-h3-contam-common-n\endcsname{184}
\expandafter\newcommand\csname dsmc@cont-h3-contam-common-rho\endcsname{-0.227}
\expandafter\newcommand\csname dsmc@cont-h3-contam-fam\endcsname{27}
\expandafter\newcommand\csname dsmc@cont-h3-contam-hi\endcsname{-0.088}
\expandafter\newcommand\csname dsmc@cont-h3-contam-lo\endcsname{-0.536}
\expandafter\newcommand\csname dsmc@cont-h3-contam-n\endcsname{256}
\expandafter\newcommand\csname dsmc@cont-h3-contam-rho\endcsname{-0.312}
\expandafter\newcommand\csname dsmc@cont-h3-covadj-fam\endcsname{28}
\expandafter\newcommand\csname dsmc@cont-h3-covadj-hi\endcsname{0.769}
\expandafter\newcommand\csname dsmc@cont-h3-covadj-lo\endcsname{0.371}
\expandafter\newcommand\csname dsmc@cont-h3-covadj-n\endcsname{336}
\expandafter\newcommand\csname dsmc@cont-h3-covadj-rho\endcsname{0.601}
\expandafter\newcommand\csname dsmc@cont-hi-avg-full\endcsname{+5.0}
\expandafter\newcommand\csname dsmc@cont-hi-avg-t3\endcsname{+2.8}
\expandafter\newcommand\csname dsmc@cont-hi-avgkm-19\endcsname{+6.0}
\expandafter\newcommand\csname dsmc@cont-hi-avgkm-23\endcsname{+14.2}
\expandafter\newcommand\csname dsmc@cont-hi-h2a-02\endcsname{+3.8}
\expandafter\newcommand\csname dsmc@cont-hi-h2a-04\endcsname{+2.3}
\expandafter\newcommand\csname dsmc@cont-hi-h2a-06\endcsname{+21.1}
\expandafter\newcommand\csname dsmc@cont-hi-hybrid-full\endcsname{+2.7}
\expandafter\newcommand\csname dsmc@cont-hi-hybrid-t3\endcsname{+3.3}
\expandafter\newcommand\csname dsmc@cont-hi-kmeans-full\endcsname{+2.8}
\expandafter\newcommand\csname dsmc@cont-hi-kmeans-t3\endcsname{+3.1}
\expandafter\newcommand\csname dsmc@cont-hi-oracle-full\endcsname{+5.1}
\expandafter\newcommand\csname dsmc@cont-hi-struct-full\endcsname{-4.3}
\expandafter\newcommand\csname dsmc@cont-hi-struct-t3\endcsname{-3.5}
\expandafter\newcommand\csname dsmc@cont-hybrid-full\endcsname{-10.6}
\expandafter\newcommand\csname dsmc@cont-hybrid-full-left-passes\endcsname{277}
\expandafter\newcommand\csname dsmc@cont-hybrid-full-left-pct\endcsname{83.9\%}
\expandafter\newcommand\csname dsmc@cont-hybrid-full-left-runs\endcsname{330}
\expandafter\newcommand\csname dsmc@cont-hybrid-full-right-passes\endcsname{104}
\expandafter\newcommand\csname dsmc@cont-hybrid-full-right-pct\endcsname{94.5\%}
\expandafter\newcommand\csname dsmc@cont-hybrid-full-right-runs\endcsname{110}
\expandafter\newcommand\csname dsmc@cont-hybrid-t3\endcsname{-7.6}
\expandafter\newcommand\csname dsmc@cont-hybrid-t3-left-passes\endcsname{277}
\expandafter\newcommand\csname dsmc@cont-hybrid-t3-left-pct\endcsname{83.9\%}
\expandafter\newcommand\csname dsmc@cont-hybrid-t3-left-runs\endcsname{330}
\expandafter\newcommand\csname dsmc@cont-hybrid-t3-right-passes\endcsname{302}
\expandafter\newcommand\csname dsmc@cont-hybrid-t3-right-pct\endcsname{91.5\%}
\expandafter\newcommand\csname dsmc@cont-hybrid-t3-right-runs\endcsname{330}
\expandafter\newcommand\csname dsmc@cont-initial-model-dependent\endcsname{52}
\expandafter\newcommand\csname dsmc@cont-kmeans-full\endcsname{-10.6}
\expandafter\newcommand\csname dsmc@cont-kmeans-full-left-passes\endcsname{304}
\expandafter\newcommand\csname dsmc@cont-kmeans-full-left-pct\endcsname{84.4\%}
\expandafter\newcommand\csname dsmc@cont-kmeans-full-left-runs\endcsname{360}
\expandafter\newcommand\csname dsmc@cont-kmeans-full-right-passes\endcsname{114}
\expandafter\newcommand\csname dsmc@cont-kmeans-full-right-pct\endcsname{95.0\%}
\expandafter\newcommand\csname dsmc@cont-kmeans-full-right-runs\endcsname{120}
\expandafter\newcommand\csname dsmc@cont-kmeans-t3\endcsname{-7.8}
\expandafter\newcommand\csname dsmc@cont-kmeans-t3-left-passes\endcsname{304}
\expandafter\newcommand\csname dsmc@cont-kmeans-t3-left-pct\endcsname{84.4\%}
\expandafter\newcommand\csname dsmc@cont-kmeans-t3-left-runs\endcsname{360}
\expandafter\newcommand\csname dsmc@cont-kmeans-t3-right-passes\endcsname{332}
\expandafter\newcommand\csname dsmc@cont-kmeans-t3-right-pct\endcsname{92.2\%}
\expandafter\newcommand\csname dsmc@cont-kmeans-t3-right-runs\endcsname{360}
\expandafter\newcommand\csname dsmc@cont-lo-avg-full\endcsname{-16.4}
\expandafter\newcommand\csname dsmc@cont-lo-avg-t3\endcsname{-7.2}
\expandafter\newcommand\csname dsmc@cont-lo-avgkm-19\endcsname{-12.6}
\expandafter\newcommand\csname dsmc@cont-lo-avgkm-23\endcsname{-9.0}
\expandafter\newcommand\csname dsmc@cont-lo-h2a-02\endcsname{-21.0}
\expandafter\newcommand\csname dsmc@cont-lo-h2a-04\endcsname{-21.7}
\expandafter\newcommand\csname dsmc@cont-lo-h2a-06\endcsname{-21.1}
\expandafter\newcommand\csname dsmc@cont-lo-hybrid-full\endcsname{-27.0}
\expandafter\newcommand\csname dsmc@cont-lo-hybrid-t3\endcsname{-20.9}
\expandafter\newcommand\csname dsmc@cont-lo-kmeans-full\endcsname{-26.1}
\expandafter\newcommand\csname dsmc@cont-lo-kmeans-t3\endcsname{-21.1}
\expandafter\newcommand\csname dsmc@cont-lo-oracle-full\endcsname{-9.8}
\expandafter\newcommand\csname dsmc@cont-lo-struct-full\endcsname{-34.8}
\expandafter\newcommand\csname dsmc@cont-lo-struct-t3\endcsname{-30.1}
\expandafter\newcommand\csname dsmc@cont-missing\endcsname{0}
\expandafter\newcommand\csname dsmc@cont-oracle-full\endcsname{-1.1}
\expandafter\newcommand\csname dsmc@cont-oracle-full-left-passes\endcsname{397}
\expandafter\newcommand\csname dsmc@cont-oracle-full-left-pct\endcsname{88.2\%}
\expandafter\newcommand\csname dsmc@cont-oracle-full-left-runs\endcsname{450}
\expandafter\newcommand\csname dsmc@cont-oracle-full-right-passes\endcsname{134}
\expandafter\newcommand\csname dsmc@cont-oracle-full-right-pct\endcsname{89.3\%}
\expandafter\newcommand\csname dsmc@cont-oracle-full-right-runs\endcsname{150}
\expandafter\newcommand\csname dsmc@cont-passes-avg04\endcsname{326}
\expandafter\newcommand\csname dsmc@cont-passes-full\endcsname{134}
\expandafter\newcommand\csname dsmc@cont-passes-guided\endcsname{86}
\expandafter\newcommand\csname dsmc@cont-passes-hybrid02\endcsname{95}
\expandafter\newcommand\csname dsmc@cont-passes-hybrid04\endcsname{277}
\expandafter\newcommand\csname dsmc@cont-passes-hybrid06\endcsname{91}
\expandafter\newcommand\csname dsmc@cont-passes-kmeans02\endcsname{118}
\expandafter\newcommand\csname dsmc@cont-passes-kmeans04\endcsname{304}
\expandafter\newcommand\csname dsmc@cont-passes-kmeans06\endcsname{81}
\expandafter\newcommand\csname dsmc@cont-passes-nofilter\endcsname{89}
\expandafter\newcommand\csname dsmc@cont-passes-oracle\endcsname{397}
\expandafter\newcommand\csname dsmc@cont-passes-single\endcsname{86}
\expandafter\newcommand\csname dsmc@cont-passes-struct02\endcsname{78}
\expandafter\newcommand\csname dsmc@cont-passes-struct04\endcsname{262}
\expandafter\newcommand\csname dsmc@cont-passes-struct06\endcsname{87}
\expandafter\newcommand\csname dsmc@cont-prior-offline\endcsname{47}
\expandafter\newcommand\csname dsmc@cont-prior-strengthened\endcsname{27}
\expandafter\newcommand\csname dsmc@cont-prior-vetoed\endcsname{20}
\expandafter\newcommand\csname dsmc@cont-rejected\endcsname{3}
\expandafter\newcommand\csname dsmc@cont-runs-avg04\endcsname{360}
\expandafter\newcommand\csname dsmc@cont-runs-full\endcsname{150}
\expandafter\newcommand\csname dsmc@cont-runs-guided\endcsname{115}
\expandafter\newcommand\csname dsmc@cont-runs-hybrid02\endcsname{110}
\expandafter\newcommand\csname dsmc@cont-runs-hybrid04\endcsname{330}
\expandafter\newcommand\csname dsmc@cont-runs-hybrid06\endcsname{115}
\expandafter\newcommand\csname dsmc@cont-runs-kmeans02\endcsname{130}
\expandafter\newcommand\csname dsmc@cont-runs-kmeans04\endcsname{360}
\expandafter\newcommand\csname dsmc@cont-runs-kmeans06\endcsname{100}
\expandafter\newcommand\csname dsmc@cont-runs-nofilter\endcsname{115}
\expandafter\newcommand\csname dsmc@cont-runs-oracle\endcsname{450}
\expandafter\newcommand\csname dsmc@cont-runs-single\endcsname{150}
\expandafter\newcommand\csname dsmc@cont-runs-struct02\endcsname{110}
\expandafter\newcommand\csname dsmc@cont-runs-struct04\endcsname{345}
\expandafter\newcommand\csname dsmc@cont-runs-struct06\endcsname{115}
\expandafter\newcommand\csname dsmc@cont-struct-full\endcsname{-18.8}
\expandafter\newcommand\csname dsmc@cont-struct-full-left-passes\endcsname{262}
\expandafter\newcommand\csname dsmc@cont-struct-full-left-pct\endcsname{75.9\%}
\expandafter\newcommand\csname dsmc@cont-struct-full-left-runs\endcsname{345}
\expandafter\newcommand\csname dsmc@cont-struct-full-right-passes\endcsname{109}
\expandafter\newcommand\csname dsmc@cont-struct-full-right-pct\endcsname{94.8\%}
\expandafter\newcommand\csname dsmc@cont-struct-full-right-runs\endcsname{115}
\expandafter\newcommand\csname dsmc@cont-struct-t3\endcsname{-15.9}
\expandafter\newcommand\csname dsmc@cont-struct-t3-left-passes\endcsname{262}
\expandafter\newcommand\csname dsmc@cont-struct-t3-left-pct\endcsname{75.9\%}
\expandafter\newcommand\csname dsmc@cont-struct-t3-left-runs\endcsname{345}
\expandafter\newcommand\csname dsmc@cont-struct-t3-right-passes\endcsname{317}
\expandafter\newcommand\csname dsmc@cont-struct-t3-right-pct\endcsname{91.9\%}
\expandafter\newcommand\csname dsmc@cont-struct-t3-right-runs\endcsname{345}
\expandafter\newcommand\csname dsmc@cont-total-native\endcsname{99}
\expandafter\newcommand\csname dsmc@cont-total-strengthened\endcsname{72}
\expandafter\newcommand\csname dsmc@cont-total-strict-failures\endcsname{102}
\expandafter\newcommand\csname dsmc@cov-avg04\endcsname{24/30}
\expandafter\newcommand\csname dsmc@cov-full\endcsname{30/30}
\expandafter\newcommand\csname dsmc@cov-guided\endcsname{23/30}
\expandafter\newcommand\csname dsmc@cov-hybrid02\endcsname{22/30}
\expandafter\newcommand\csname dsmc@cov-hybrid04\endcsname{22/30}
\expandafter\newcommand\csname dsmc@cov-hybrid06\endcsname{23/30}
\expandafter\newcommand\csname dsmc@cov-kmeans02\endcsname{26/30}
\expandafter\newcommand\csname dsmc@cov-kmeans04\endcsname{24/30}
\expandafter\newcommand\csname dsmc@cov-kmeans06\endcsname{20/30}
\expandafter\newcommand\csname dsmc@cov-nofilter\endcsname{23/30}
\expandafter\newcommand\csname dsmc@cov-oracle\endcsname{30/30}
\expandafter\newcommand\csname dsmc@cov-single\endcsname{30/30}
\expandafter\newcommand\csname dsmc@cov-struct02\endcsname{22/30}
\expandafter\newcommand\csname dsmc@cov-struct04\endcsname{23/30}
\expandafter\newcommand\csname dsmc@cov-struct06\endcsname{23/30}
\expandafter\newcommand\csname dsmc@covn-avg04\endcsname{24}
\expandafter\newcommand\csname dsmc@covn-full\endcsname{30}
\expandafter\newcommand\csname dsmc@covn-guided\endcsname{23}
\expandafter\newcommand\csname dsmc@covn-hybrid02\endcsname{22}
\expandafter\newcommand\csname dsmc@covn-hybrid04\endcsname{22}
\expandafter\newcommand\csname dsmc@covn-hybrid06\endcsname{23}
\expandafter\newcommand\csname dsmc@covn-kmeans02\endcsname{26}
\expandafter\newcommand\csname dsmc@covn-kmeans04\endcsname{24}
\expandafter\newcommand\csname dsmc@covn-kmeans06\endcsname{20}
\expandafter\newcommand\csname dsmc@covn-nofilter\endcsname{23}
\expandafter\newcommand\csname dsmc@covn-oracle\endcsname{30}
\expandafter\newcommand\csname dsmc@covn-single\endcsname{30}
\expandafter\newcommand\csname dsmc@covn-struct02\endcsname{22}
\expandafter\newcommand\csname dsmc@covn-struct04\endcsname{23}
\expandafter\newcommand\csname dsmc@covn-struct06\endcsname{23}
\expandafter\newcommand\csname dsmc@disc-adj-max\endcsname{69.6\%}
\expandafter\newcommand\csname dsmc@disc-adj-min\endcsname{56.7\%}
\expandafter\newcommand\csname dsmc@disc-cond-max\endcsname{86.9\%}
\expandafter\newcommand\csname dsmc@disc-cond-min\endcsname{73.9\%}
\expandafter\newcommand\csname dsmc@disc-cov-max\endcsname{24}
\expandafter\newcommand\csname dsmc@disc-cov-min\endcsname{22}
\expandafter\newcommand\csname dsmc@disc-fallback-max\endcsname{82.9\%}
\expandafter\newcommand\csname dsmc@disc-fallback-min\endcsname{73.3\%}
\expandafter\newcommand\csname dsmc@econ-all-packages\endcsname{581}
\expandafter\newcommand\csname dsmc@econ-all-success-median\endcsname{11.22}
\expandafter\newcommand\csname dsmc@econ-anchor\endcsname{40.5}
\expandafter\newcommand\csname dsmc@econ-focus-packages\endcsname{72}
\expandafter\newcommand\csname dsmc@econ-focus-pass-packages\endcsname{67}
\expandafter\newcommand\csname dsmc@econ-price-consistent\endcsname{yes}
\expandafter\newcommand\csname dsmc@econ-qual-median\endcsname{10.54}
\expandafter\newcommand\csname dsmc@econ-raw-median\endcsname{10.51}
\expandafter\newcommand\csname dsmc@econ-success-median\endcsname{11.16}
\expandafter\newcommand\csname dsmc@econ-zero-all\endcsname{65}
\expandafter\newcommand\csname dsmc@econ-zero-all-spend\endcsname{6.109}
\expandafter\newcommand\csname dsmc@econ-zero-focus\endcsname{5}
\expandafter\newcommand\csname dsmc@econ-zero-focus-spend\endcsname{0.452}
\expandafter\newcommand\csname dsmc@eligible-families\endcsname{28}
\expandafter\newcommand\csname dsmc@excluded-families\endcsname{2}
\expandafter\newcommand\csname dsmc@fallback-avg04\endcsname{82.9\%}
\expandafter\newcommand\csname dsmc@fallback-eq-den\endcsname{450}
\expandafter\newcommand\csname dsmc@fallback-eq-num\endcsname{373}
\expandafter\newcommand\csname dsmc@fallback-eq-val\endcsname{82.9\%}
\expandafter\newcommand\csname dsmc@fallback-full\endcsname{89.3\%}
\expandafter\newcommand\csname dsmc@fallback-guided\endcsname{70.0\%}
\expandafter\newcommand\csname dsmc@fallback-hi-avg04\endcsname{93.1\%}
\expandafter\newcommand\csname dsmc@fallback-hi-full\endcsname{96.0\%}
\expandafter\newcommand\csname dsmc@fallback-hi-guided\endcsname{83.3\%}
\expandafter\newcommand\csname dsmc@fallback-hi-hybrid02\endcsname{94.7\%}
\expandafter\newcommand\csname dsmc@fallback-hi-hybrid04\endcsname{91.6\%}
\expandafter\newcommand\csname dsmc@fallback-hi-hybrid06\endcsname{86.7\%}
\expandafter\newcommand\csname dsmc@fallback-hi-kmeans02\endcsname{94.0\%}
\expandafter\newcommand\csname dsmc@fallback-hi-kmeans04\endcsname{90.4\%}
\expandafter\newcommand\csname dsmc@fallback-hi-kmeans06\endcsname{89.3\%}
\expandafter\newcommand\csname dsmc@fallback-hi-nofilter\endcsname{86.0\%}
\expandafter\newcommand\csname dsmc@fallback-hi-oracle\endcsname{95.3\%}
\expandafter\newcommand\csname dsmc@fallback-hi-single\endcsname{68.0\%}
\expandafter\newcommand\csname dsmc@fallback-hi-struct02\endcsname{86.0\%}
\expandafter\newcommand\csname dsmc@fallback-hi-struct04\endcsname{84.9\%}
\expandafter\newcommand\csname dsmc@fallback-hi-struct06\endcsname{86.0\%}
\expandafter\newcommand\csname dsmc@fallback-hybrid02\endcsname{83.3\%}
\expandafter\newcommand\csname dsmc@fallback-hybrid04\endcsname{80.2\%}
\expandafter\newcommand\csname dsmc@fallback-hybrid06\endcsname{74.0\%}
\expandafter\newcommand\csname dsmc@fallback-kmeans02\endcsname{84.0\%}
\expandafter\newcommand\csname dsmc@fallback-kmeans04\endcsname{78.7\%}
\expandafter\newcommand\csname dsmc@fallback-kmeans06\endcsname{76.7\%}
\expandafter\newcommand\csname dsmc@fallback-lo-avg04\endcsname{71.3\%}
\expandafter\newcommand\csname dsmc@fallback-lo-full\endcsname{80.0\%}
\expandafter\newcommand\csname dsmc@fallback-lo-guided\endcsname{55.3\%}
\expandafter\newcommand\csname dsmc@fallback-lo-hybrid02\endcsname{70.0\%}
\expandafter\newcommand\csname dsmc@fallback-lo-hybrid04\endcsname{67.6\%}
\expandafter\newcommand\csname dsmc@fallback-lo-hybrid06\endcsname{60.0\%}
\expandafter\newcommand\csname dsmc@fallback-lo-kmeans02\endcsname{72.0\%}
\expandafter\newcommand\csname dsmc@fallback-lo-kmeans04\endcsname{65.3\%}
\expandafter\newcommand\csname dsmc@fallback-lo-kmeans06\endcsname{62.7\%}
\expandafter\newcommand\csname dsmc@fallback-lo-nofilter\endcsname{58.0\%}
\expandafter\newcommand\csname dsmc@fallback-lo-oracle\endcsname{75.6\%}
\expandafter\newcommand\csname dsmc@fallback-lo-single\endcsname{42.7\%}
\expandafter\newcommand\csname dsmc@fallback-lo-struct02\endcsname{56.7\%}
\expandafter\newcommand\csname dsmc@fallback-lo-struct04\endcsname{60.7\%}
\expandafter\newcommand\csname dsmc@fallback-lo-struct06\endcsname{59.3\%}
\expandafter\newcommand\csname dsmc@fallback-lower-num\endcsname{382}
\expandafter\newcommand\csname dsmc@fallback-nofilter\endcsname{72.7\%}
\expandafter\newcommand\csname dsmc@fallback-oracle\endcsname{86.4\%}
\expandafter\newcommand\csname dsmc@fallback-scale\endcsname{3}
\expandafter\newcommand\csname dsmc@fallback-single\endcsname{55.3\%}
\expandafter\newcommand\csname dsmc@fallback-struct02\endcsname{72.0\%}
\expandafter\newcommand\csname dsmc@fallback-struct04\endcsname{73.3\%}
\expandafter\newcommand\csname dsmc@fallback-struct06\endcsname{73.3\%}
\expandafter\newcommand\csname dsmc@fallback-t7tasks\endcsname{30}
\expandafter\newcommand\csname dsmc@fallback-upper-num\endcsname{386}
\expandafter\newcommand\csname dsmc@families-total\endcsname{30}
\expandafter\newcommand\csname dsmc@h3-base-fam\endcsname{27}
\expandafter\newcommand\csname dsmc@h3-common-fam\endcsname{16}
\expandafter\newcommand\csname dsmc@h3-common-hi\endcsname{0.618}
\expandafter\newcommand\csname dsmc@h3-common-lo\endcsname{0.118}
\expandafter\newcommand\csname dsmc@h3-common-n\endcsname{192}
\expandafter\newcommand\csname dsmc@h3-common-rho\endcsname{0.380}
\expandafter\newcommand\csname dsmc@h3-contam-common-fam\endcsname{16}
\expandafter\newcommand\csname dsmc@h3-contam-common-hi\endcsname{0.018}
\expandafter\newcommand\csname dsmc@h3-contam-common-lo\endcsname{-0.491}
\expandafter\newcommand\csname dsmc@h3-contam-common-n\endcsname{184}
\expandafter\newcommand\csname dsmc@h3-contam-common-rho\endcsname{-0.236}
\expandafter\newcommand\csname dsmc@h3-covadj-fam\endcsname{28}
\expandafter\newcommand\csname dsmc@h3-covadj-hi\endcsname{0.758}
\expandafter\newcommand\csname dsmc@h3-covadj-lo\endcsname{0.373}
\expandafter\newcommand\csname dsmc@h3-covadj-n\endcsname{336}
\expandafter\newcommand\csname dsmc@h3-covadj-rho\endcsname{0.592}
\expandafter\newcommand\csname dsmc@h3-lower-base\endcsname{0.329}
\expandafter\newcommand\csname dsmc@h3-lower-common\endcsname{0.318}
\expandafter\newcommand\csname dsmc@h3-lower-covadj\endcsname{0.578}
\expandafter\newcommand\csname dsmc@h3-scenb-max\endcsname{0.369}
\expandafter\newcommand\csname dsmc@h3-scenb-min\endcsname{0.329}
\expandafter\newcommand\csname dsmc@h3-scenc-max\endcsname{0.611}
\expandafter\newcommand\csname dsmc@h3-scenc-min\endcsname{0.578}
\expandafter\newcommand\csname dsmc@h3-upper-base\endcsname{0.369}
\expandafter\newcommand\csname dsmc@h3-upper-common\endcsname{0.355}
\expandafter\newcommand\csname dsmc@h3-upper-covadj\endcsname{0.611}
\expandafter\newcommand\csname dsmc@lower-adj-avg04\endcsname{71.6\%}
\expandafter\newcommand\csname dsmc@lower-adj-full\endcsname{89.3\%}
\expandafter\newcommand\csname dsmc@lower-adj-guided\endcsname{54.7\%}
\expandafter\newcommand\csname dsmc@lower-adj-hybrid02\endcsname{63.3\%}
\expandafter\newcommand\csname dsmc@lower-adj-hybrid04\endcsname{60.4\%}
\expandafter\newcommand\csname dsmc@lower-adj-hybrid06\endcsname{57.3\%}
\expandafter\newcommand\csname dsmc@lower-adj-kmeans02\endcsname{78.0\%}
\expandafter\newcommand\csname dsmc@lower-adj-kmeans04\endcsname{65.8\%}
\expandafter\newcommand\csname dsmc@lower-adj-kmeans06\endcsname{50.7\%}
\expandafter\newcommand\csname dsmc@lower-adj-nofilter\endcsname{56.7\%}
\expandafter\newcommand\csname dsmc@lower-adj-oracle\endcsname{87.8\%}
\expandafter\newcommand\csname dsmc@lower-adj-single\endcsname{57.3\%}
\expandafter\newcommand\csname dsmc@lower-adj-struct02\endcsname{52.0\%}
\expandafter\newcommand\csname dsmc@lower-adj-struct04\endcsname{56.9\%}
\expandafter\newcommand\csname dsmc@lower-adj-struct06\endcsname{57.3\%}
\expandafter\newcommand\csname dsmc@lower-avg-full\endcsname{-5.6}
\expandafter\newcommand\csname dsmc@lower-avg-t3\endcsname{-2.2}
\expandafter\newcommand\csname dsmc@lower-avgkm-19\endcsname{-1.4}
\expandafter\newcommand\csname dsmc@lower-avgkm-23\endcsname{+3.2}
\expandafter\newcommand\csname dsmc@lower-cond-avg04\endcsname{89.4\%}
\expandafter\newcommand\csname dsmc@lower-cond-full\endcsname{89.3\%}
\expandafter\newcommand\csname dsmc@lower-cond-guided\endcsname{71.3\%}
\expandafter\newcommand\csname dsmc@lower-cond-hybrid02\endcsname{86.4\%}
\expandafter\newcommand\csname dsmc@lower-cond-hybrid04\endcsname{82.4\%}
\expandafter\newcommand\csname dsmc@lower-cond-hybrid06\endcsname{74.8\%}
\expandafter\newcommand\csname dsmc@lower-cond-kmeans02\endcsname{90.0\%}
\expandafter\newcommand\csname dsmc@lower-cond-kmeans04\endcsname{82.2\%}
\expandafter\newcommand\csname dsmc@lower-cond-kmeans06\endcsname{76.0\%}
\expandafter\newcommand\csname dsmc@lower-cond-nofilter\endcsname{73.9\%}
\expandafter\newcommand\csname dsmc@lower-cond-oracle\endcsname{87.8\%}
\expandafter\newcommand\csname dsmc@lower-cond-single\endcsname{57.3\%}
\expandafter\newcommand\csname dsmc@lower-cond-struct02\endcsname{70.9\%}
\expandafter\newcommand\csname dsmc@lower-cond-struct04\endcsname{74.2\%}
\expandafter\newcommand\csname dsmc@lower-cond-struct06\endcsname{74.8\%}
\expandafter\newcommand\csname dsmc@lower-fallback-avg04\endcsname{84.9\%}
\expandafter\newcommand\csname dsmc@lower-fallback-full\endcsname{89.3\%}
\expandafter\newcommand\csname dsmc@lower-fallback-guided\endcsname{71.3\%}
\expandafter\newcommand\csname dsmc@lower-fallback-hybrid02\endcsname{83.3\%}
\expandafter\newcommand\csname dsmc@lower-fallback-hybrid04\endcsname{80.4\%}
\expandafter\newcommand\csname dsmc@lower-fallback-hybrid06\endcsname{74.0\%}
\expandafter\newcommand\csname dsmc@lower-fallback-kmeans02\endcsname{84.7\%}
\expandafter\newcommand\csname dsmc@lower-fallback-kmeans04\endcsname{79.1\%}
\expandafter\newcommand\csname dsmc@lower-fallback-kmeans06\endcsname{76.7\%}
\expandafter\newcommand\csname dsmc@lower-fallback-nofilter\endcsname{73.3\%}
\expandafter\newcommand\csname dsmc@lower-fallback-oracle\endcsname{87.8\%}
\expandafter\newcommand\csname dsmc@lower-fallback-single\endcsname{57.3\%}
\expandafter\newcommand\csname dsmc@lower-fallback-struct02\endcsname{72.0\%}
\expandafter\newcommand\csname dsmc@lower-fallback-struct04\endcsname{73.6\%}
\expandafter\newcommand\csname dsmc@lower-fallback-struct06\endcsname{74.0\%}
\expandafter\newcommand\csname dsmc@lower-h2a-02\endcsname{-5.7}
\expandafter\newcommand\csname dsmc@lower-h2a-04\endcsname{-6.7}
\expandafter\newcommand\csname dsmc@lower-h2a-06\endcsname{0.0}
\expandafter\newcommand\csname dsmc@lower-hybrid-full\endcsname{-12.1}
\expandafter\newcommand\csname dsmc@lower-hybrid-t3\endcsname{-8.5}
\expandafter\newcommand\csname dsmc@lower-kmeans-full\endcsname{-12.8}
\expandafter\newcommand\csname dsmc@lower-kmeans-t3\endcsname{-9.4}
\expandafter\newcommand\csname dsmc@lower-oracle-full\endcsname{-1.6}
\expandafter\newcommand\csname dsmc@lower-struct-full\endcsname{-20.6}
\expandafter\newcommand\csname dsmc@lower-struct-t3\endcsname{-17.1}
\expandafter\newcommand\csname dsmc@n-avg-full\endcsname{24}
\expandafter\newcommand\csname dsmc@n-avg-t3\endcsname{24}
\expandafter\newcommand\csname dsmc@n-avgkm-19\endcsname{19}
\expandafter\newcommand\csname dsmc@n-avgkm-23\endcsname{23}
\expandafter\newcommand\csname dsmc@n-h2a-02\endcsname{21}
\expandafter\newcommand\csname dsmc@n-h2a-04\endcsname{20}
\expandafter\newcommand\csname dsmc@n-h2a-06\endcsname{18}
\expandafter\newcommand\csname dsmc@n-hybrid-full\endcsname{22}
\expandafter\newcommand\csname dsmc@n-hybrid-t3\endcsname{22}
\expandafter\newcommand\csname dsmc@n-kmeans-full\endcsname{24}
\expandafter\newcommand\csname dsmc@n-kmeans-t3\endcsname{24}
\expandafter\newcommand\csname dsmc@n-oracle-full\endcsname{30}
\expandafter\newcommand\csname dsmc@n-struct-full\endcsname{23}
\expandafter\newcommand\csname dsmc@n-struct-t3\endcsname{23}
\expandafter\newcommand\csname dsmc@orig-avg-full\endcsname{-8.1}
\expandafter\newcommand\csname dsmc@orig-avg-full-left-pct\endcsname{86.9\%}
\expandafter\newcommand\csname dsmc@orig-avg-full-right-pct\endcsname{95.0\%}
\expandafter\newcommand\csname dsmc@orig-avg-t3\endcsname{-3.1}
\expandafter\newcommand\csname dsmc@orig-avg-t3-left-pct\endcsname{86.9\%}
\expandafter\newcommand\csname dsmc@orig-avg-t3-right-pct\endcsname{90.0\%}
\expandafter\newcommand\csname dsmc@orig-avgkm-19\endcsname{-3.9}
\expandafter\newcommand\csname dsmc@orig-avgkm-19-left-pct\endcsname{83.5\%}
\expandafter\newcommand\csname dsmc@orig-avgkm-19-right-pct\endcsname{87.4\%}
\expandafter\newcommand\csname dsmc@orig-avgkm-23\endcsname{+1.2}
\expandafter\newcommand\csname dsmc@orig-avgkm-23-left-pct\endcsname{86.4\%}
\expandafter\newcommand\csname dsmc@orig-avgkm-23-right-pct\endcsname{85.2\%}
\expandafter\newcommand\csname dsmc@orig-h2a-02\endcsname{-4.8}
\expandafter\newcommand\csname dsmc@orig-h2a-04\endcsname{-6.3}
\expandafter\newcommand\csname dsmc@orig-h2a-06\endcsname{0.0}
\expandafter\newcommand\csname dsmc@orig-hi-avg-full\endcsname{+1.7}
\expandafter\newcommand\csname dsmc@orig-hi-avg-t3\endcsname{+1.7}
\expandafter\newcommand\csname dsmc@orig-hi-avgkm-19\endcsname{+5.3}
\expandafter\newcommand\csname dsmc@orig-hi-avgkm-23\endcsname{+13.6}
\expandafter\newcommand\csname dsmc@orig-hi-h2a-02\endcsname{+6.7}
\expandafter\newcommand\csname dsmc@orig-hi-h2a-04\endcsname{+4.3}
\expandafter\newcommand\csname dsmc@orig-hi-h2a-06\endcsname{+21.1}
\expandafter\newcommand\csname dsmc@orig-hi-hybrid-full\endcsname{+1.2}
\expandafter\newcommand\csname dsmc@orig-hi-hybrid-t3\endcsname{+4.8}
\expandafter\newcommand\csname dsmc@orig-hi-kmeans-full\endcsname{-0.3}
\expandafter\newcommand\csname dsmc@orig-hi-kmeans-t3\endcsname{+3.6}
\expandafter\newcommand\csname dsmc@orig-hi-oracle-full\endcsname{+3.6}
\expandafter\newcommand\csname dsmc@orig-hi-struct-full\endcsname{-6.7}
\expandafter\newcommand\csname dsmc@orig-hi-struct-t3\endcsname{-2.0}
\expandafter\newcommand\csname dsmc@orig-hybrid-full\endcsname{-12.4}
\expandafter\newcommand\csname dsmc@orig-hybrid-full-left-pct\endcsname{82.1\%}
\expandafter\newcommand\csname dsmc@orig-hybrid-full-right-pct\endcsname{94.5\%}
\expandafter\newcommand\csname dsmc@orig-hybrid-t3\endcsname{-7.0}
\expandafter\newcommand\csname dsmc@orig-hybrid-t3-left-pct\endcsname{82.1\%}
\expandafter\newcommand\csname dsmc@orig-hybrid-t3-right-pct\endcsname{89.1\%}
\expandafter\newcommand\csname dsmc@orig-kmeans-full\endcsname{-13.3}
\expandafter\newcommand\csname dsmc@orig-kmeans-full-left-pct\endcsname{81.7\%}
\expandafter\newcommand\csname dsmc@orig-kmeans-full-right-pct\endcsname{95.0\%}
\expandafter\newcommand\csname dsmc@orig-kmeans-t3\endcsname{-8.3}
\expandafter\newcommand\csname dsmc@orig-kmeans-t3-left-pct\endcsname{81.7\%}
\expandafter\newcommand\csname dsmc@orig-kmeans-t3-right-pct\endcsname{90.0\%}
\expandafter\newcommand\csname dsmc@orig-lo-avg-full\endcsname{-20.0}
\expandafter\newcommand\csname dsmc@orig-lo-avg-t3\endcsname{-8.9}
\expandafter\newcommand\csname dsmc@orig-lo-avgkm-19\endcsname{-14.0}
\expandafter\newcommand\csname dsmc@orig-lo-avgkm-23\endcsname{-10.1}
\expandafter\newcommand\csname dsmc@orig-lo-h2a-02\endcsname{-19.0}
\expandafter\newcommand\csname dsmc@orig-lo-h2a-04\endcsname{-20.7}
\expandafter\newcommand\csname dsmc@orig-lo-h2a-06\endcsname{-21.1}
\expandafter\newcommand\csname dsmc@orig-lo-hybrid-full\endcsname{-28.5}
\expandafter\newcommand\csname dsmc@orig-lo-hybrid-t3\endcsname{-21.2}
\expandafter\newcommand\csname dsmc@orig-lo-kmeans-full\endcsname{-28.6}
\expandafter\newcommand\csname dsmc@orig-lo-kmeans-t3\endcsname{-21.9}
\expandafter\newcommand\csname dsmc@orig-lo-oracle-full\endcsname{-11.3}
\expandafter\newcommand\csname dsmc@orig-lo-struct-full\endcsname{-36.5}
\expandafter\newcommand\csname dsmc@orig-lo-struct-t3\endcsname{-30.7}
\expandafter\newcommand\csname dsmc@orig-oracle-full\endcsname{-2.9}
\expandafter\newcommand\csname dsmc@orig-oracle-full-left-pct\endcsname{86.4\%}
\expandafter\newcommand\csname dsmc@orig-oracle-full-right-pct\endcsname{89.3\%}
\expandafter\newcommand\csname dsmc@orig-struct-full\endcsname{-20.9}
\expandafter\newcommand\csname dsmc@orig-struct-full-left-pct\endcsname{73.9\%}
\expandafter\newcommand\csname dsmc@orig-struct-full-right-pct\endcsname{94.8\%}
\expandafter\newcommand\csname dsmc@orig-struct-t3\endcsname{-15.7}
\expandafter\newcommand\csname dsmc@orig-struct-t3-left-pct\endcsname{73.9\%}
\expandafter\newcommand\csname dsmc@orig-struct-t3-right-pct\endcsname{89.6\%}
\expandafter\newcommand\csname dsmc@passflips-cont-adj\endcsname{6/66}
\expandafter\newcommand\csname dsmc@passflips-cont-common\endcsname{10/57}
\expandafter\newcommand\csname dsmc@passflips-cont-fallback\endcsname{2/66}
\expandafter\newcommand\csname dsmc@passflips-lower-adj\endcsname{8/65}
\expandafter\newcommand\csname dsmc@passflips-lower-common\endcsname{10/61}
\expandafter\newcommand\csname dsmc@passflips-lower-fallback\endcsname{2/65}
\expandafter\newcommand\csname dsmc@passflips-orig-adj\endcsname{9/65}
\expandafter\newcommand\csname dsmc@passflips-orig-common\endcsname{10/59}
\expandafter\newcommand\csname dsmc@passflips-orig-fallback\endcsname{1/65}
\expandafter\newcommand\csname dsmc@passflips-upper-adj\endcsname{6/66}
\expandafter\newcommand\csname dsmc@passflips-upper-common\endcsname{12/62}
\expandafter\newcommand\csname dsmc@passflips-upper-fallback\endcsname{2/66}
\expandafter\newcommand\csname dsmc@replay-matched\endcsname{102}
\expandafter\newcommand\csname dsmc@replay-missing\endcsname{52}
\expandafter\newcommand\csname dsmc@replay-observed\endcsname{47}
\expandafter\newcommand\csname dsmc@replay-observed-fail\endcsname{20}
\expandafter\newcommand\csname dsmc@replay-rejected\endcsname{3}
\expandafter\newcommand\csname dsmc@replay-stock\endcsname{47}
\expandafter\newcommand\csname dsmc@replay-strengthened\endcsname{27}
\expandafter\newcommand\csname dsmc@replay-total\endcsname{102}
\expandafter\newcommand\csname dsmc@runs-avgkm-19\endcsname{285}
\expandafter\newcommand\csname dsmc@runs-avgkm-23\endcsname{345}
\expandafter\newcommand\csname dsmc@runs-h2a-02\endcsname{105}
\expandafter\newcommand\csname dsmc@runs-h2a-04\endcsname{300}
\expandafter\newcommand\csname dsmc@runs-h2a-06\endcsname{90}
\expandafter\newcommand\csname dsmc@seeds-per-discovery-cell\endcsname{3}
\expandafter\newcommand\csname dsmc@seedsn-avgkm-19\endcsname{3}
\expandafter\newcommand\csname dsmc@seedsn-avgkm-23\endcsname{3}
\expandafter\newcommand\csname dsmc@seedsn-h2a-02\endcsname{1}
\expandafter\newcommand\csname dsmc@seedsn-h2a-04\endcsname{3}
\expandafter\newcommand\csname dsmc@seedsn-h2a-06\endcsname{1}
\expandafter\newcommand\csname dsmc@upper-adj-avg04\endcsname{72.4\%}
\expandafter\newcommand\csname dsmc@upper-adj-full\endcsname{89.3\%}
\expandafter\newcommand\csname dsmc@upper-adj-guided\endcsname{60.0\%}
\expandafter\newcommand\csname dsmc@upper-adj-hybrid02\endcsname{63.3\%}
\expandafter\newcommand\csname dsmc@upper-adj-hybrid04\endcsname{61.8\%}
\expandafter\newcommand\csname dsmc@upper-adj-hybrid06\endcsname{60.7\%}
\expandafter\newcommand\csname dsmc@upper-adj-kmeans02\endcsname{78.7\%}
\expandafter\newcommand\csname dsmc@upper-adj-kmeans04\endcsname{68.0\%}
\expandafter\newcommand\csname dsmc@upper-adj-kmeans06\endcsname{54.0\%}
\expandafter\newcommand\csname dsmc@upper-adj-nofilter\endcsname{59.3\%}
\expandafter\newcommand\csname dsmc@upper-adj-oracle\endcsname{88.2\%}
\expandafter\newcommand\csname dsmc@upper-adj-single\endcsname{57.3\%}
\expandafter\newcommand\csname dsmc@upper-adj-struct02\endcsname{52.0\%}
\expandafter\newcommand\csname dsmc@upper-adj-struct04\endcsname{58.2\%}
\expandafter\newcommand\csname dsmc@upper-adj-struct06\endcsname{58.0\%}
\expandafter\newcommand\csname dsmc@upper-avg-full\endcsname{-4.4}
\expandafter\newcommand\csname dsmc@upper-avg-t3\endcsname{-1.7}
\expandafter\newcommand\csname dsmc@upper-avgkm-19\endcsname{-3.5}
\expandafter\newcommand\csname dsmc@upper-avgkm-23\endcsname{+1.4}
\expandafter\newcommand\csname dsmc@upper-cond-avg04\endcsname{90.6\%}
\expandafter\newcommand\csname dsmc@upper-cond-full\endcsname{89.3\%}
\expandafter\newcommand\csname dsmc@upper-cond-guided\endcsname{78.3\%}
\expandafter\newcommand\csname dsmc@upper-cond-hybrid02\endcsname{86.4\%}
\expandafter\newcommand\csname dsmc@upper-cond-hybrid04\endcsname{84.2\%}
\expandafter\newcommand\csname dsmc@upper-cond-hybrid06\endcsname{79.1\%}
\expandafter\newcommand\csname dsmc@upper-cond-kmeans02\endcsname{90.8\%}
\expandafter\newcommand\csname dsmc@upper-cond-kmeans04\endcsname{85.0\%}
\expandafter\newcommand\csname dsmc@upper-cond-kmeans06\endcsname{81.0\%}
\expandafter\newcommand\csname dsmc@upper-cond-nofilter\endcsname{77.4\%}
\expandafter\newcommand\csname dsmc@upper-cond-oracle\endcsname{88.2\%}
\expandafter\newcommand\csname dsmc@upper-cond-single\endcsname{57.3\%}
\expandafter\newcommand\csname dsmc@upper-cond-struct02\endcsname{70.9\%}
\expandafter\newcommand\csname dsmc@upper-cond-struct04\endcsname{75.9\%}
\expandafter\newcommand\csname dsmc@upper-cond-struct06\endcsname{75.7\%}
\expandafter\newcommand\csname dsmc@upper-fallback-avg04\endcsname{85.8\%}
\expandafter\newcommand\csname dsmc@upper-fallback-full\endcsname{89.3\%}
\expandafter\newcommand\csname dsmc@upper-fallback-guided\endcsname{76.7\%}
\expandafter\newcommand\csname dsmc@upper-fallback-hybrid02\endcsname{83.3\%}
\expandafter\newcommand\csname dsmc@upper-fallback-hybrid04\endcsname{81.8\%}
\expandafter\newcommand\csname dsmc@upper-fallback-hybrid06\endcsname{77.3\%}
\expandafter\newcommand\csname dsmc@upper-fallback-kmeans02\endcsname{85.3\%}
\expandafter\newcommand\csname dsmc@upper-fallback-kmeans04\endcsname{81.3\%}
\expandafter\newcommand\csname dsmc@upper-fallback-kmeans06\endcsname{80.0\%}
\expandafter\newcommand\csname dsmc@upper-fallback-nofilter\endcsname{76.0\%}
\expandafter\newcommand\csname dsmc@upper-fallback-oracle\endcsname{88.2\%}
\expandafter\newcommand\csname dsmc@upper-fallback-single\endcsname{57.3\%}
\expandafter\newcommand\csname dsmc@upper-fallback-struct02\endcsname{72.0\%}
\expandafter\newcommand\csname dsmc@upper-fallback-struct04\endcsname{74.9\%}
\expandafter\newcommand\csname dsmc@upper-fallback-struct06\endcsname{74.7\%}
\expandafter\newcommand\csname dsmc@upper-h2a-02\endcsname{-6.7}
\expandafter\newcommand\csname dsmc@upper-h2a-04\endcsname{-8.0}
\expandafter\newcommand\csname dsmc@upper-h2a-06\endcsname{0.0}
\expandafter\newcommand\csname dsmc@upper-hybrid-full\endcsname{-10.3}
\expandafter\newcommand\csname dsmc@upper-hybrid-t3\endcsname{-7.3}
\expandafter\newcommand\csname dsmc@upper-kmeans-full\endcsname{-10.0}
\expandafter\newcommand\csname dsmc@upper-kmeans-t3\endcsname{-7.2}
\expandafter\newcommand\csname dsmc@upper-oracle-full\endcsname{-1.1}
\expandafter\newcommand\csname dsmc@upper-struct-full\endcsname{-18.8}
\expandafter\newcommand\csname dsmc@upper-struct-t3\endcsname{-15.9}
\expandafter\newcommand\csname dsmc@worlds-avgkm-19\endcsname{5}
\expandafter\newcommand\csname dsmc@worlds-avgkm-23\endcsname{5}
\expandafter\newcommand\csname dsmc@worlds-h2a-02\endcsname{5}
\expandafter\newcommand\csname dsmc@worlds-h2a-04\endcsname{5}
\expandafter\newcommand\csname dsmc@worlds-h2a-06\endcsname{5}
\expandafter\newcommand\csname dsmc@worlds-per-family\endcsname{5}
\expandafter\newcommand\csname dsmc@worst-avg-full\endcsname{-5.6}
\expandafter\newcommand\csname dsmc@worst-avg-t3\endcsname{-2.8}
\expandafter\newcommand\csname dsmc@worst-avgkm-19\endcsname{-4.9}
\expandafter\newcommand\csname dsmc@worst-avgkm-23\endcsname{+0.3}
\expandafter\newcommand\csname dsmc@worst-h2a-02\endcsname{-6.7}
\expandafter\newcommand\csname dsmc@worst-h2a-04\endcsname{-10.0}
\expandafter\newcommand\csname dsmc@worst-h2a-06\endcsname{-5.6}
\expandafter\newcommand\csname dsmc@worst-hybrid-full\endcsname{-12.1}
\expandafter\newcommand\csname dsmc@worst-hybrid-t3\endcsname{-9.1}
\expandafter\newcommand\csname dsmc@worst-kmeans-full\endcsname{-12.8}
\expandafter\newcommand\csname dsmc@worst-kmeans-t3\endcsname{-10.0}
\expandafter\newcommand\csname dsmc@worst-oracle-full\endcsname{-1.6}
\expandafter\newcommand\csname dsmc@worst-struct-full\endcsname{-20.6}
\expandafter\newcommand\csname dsmc@worst-struct-t3\endcsname{-17.7}

\newcommand{\M}[1]{\csname mc@#1\endcsname}

\newenvironment{answerbox}
  {\par\medskip\noindent\begin{tabular}{|@{}p{\dimexpr\linewidth-2\fboxsep-2\fboxrule\relax}@{}|}\hline\small}
  {\\[2pt]\hline\end{tabular}\par\medskip}

\begin{document}

\begin{frontmatter}

\title{Discovering Recurring Tasks in Language Model Agent Logs by Clustering Execution Traces}

\author[ua]{Jorge García-Carrasco\corref{cor1}}
\ead{jorge.g@ua.es}
\author[ua]{Alejandro Maté}
\ead{amate@dlsi.ua.es}
\author[ua]{Juan Trujillo}
\ead{jtrujillo@dlsi.ua.es}
\cortext[cor1]{Corresponding author}
\affiliation[ua]{
  organization={Department of Software and Computing Systems, University of Alicante},
  addressline={Carretera San Vicente del Raspeig s/n},
  city={San Vicente del Raspeig},
  postcode={03690},
  country={Spain}
}

\begin{abstract}
Agents based on large language models can carry out requests across software
applications. When similar requests recur, however, the agent may repeatedly
plan the same sequence of operations. Previous work has shown that compiling
past executions into reusable programs can reduce cost and latency. This
requires identifying which executions share a procedure in a log that also
contains one-off tasks and failed attempts.

This study examines how to identify recurring tasks and how accurately
the resulting programs execute new requests. Using AppWorld, we compare
15 ways to represent execution traces and six clustering algorithms.
Among 30 recurring task families, requests from the same template often
share much of their wording. Weighting instruction terms by term
frequency--inverse document frequency (TF-IDF) gave the highest mean
grouping score. With average linkage, it achieved a family-averaged
B-cubed F1 of 0.954 at all three proportions of one-off tasks.

In a separate experiment with 40\% one-off requests, average linkage over
instruction embeddings covered 24 of the 30 families. Compiled programs
passed 86.9\% of held-out runs on these families, compared with 90.0\%
for traces grouped by their known family labels. Grouping quality and
execution accuracy were positively correlated (Spearman 0.359).
Yet in six of fourteen comparisons, choosing the method that best
recovered the task families would have selected the less accurate programs.
\end{abstract}


\end{frontmatter}

\section{Introduction}
\label{sec:intro}
Large language models (LLMs) generate text and code in response to
instructions. An LLM agent uses these capabilities to interact with a
software environment. Given a request, the model can select a tool, supply
its arguments and use the result to decide what to do next
\citep{Yao2023react}. This ability makes it possible to automate tasks
that span several applications, including tasks for which the sequence
of operations depends on the state of those applications
\citep{Trivedi2024appworld,Drouin2024workarena}.

Such flexibility comes at a cost. Even when a request differs from a
previous one only in a name or date, the agent may invoke the model at
every step to reconstruct the same procedure. One way to avoid this
repetition is to compile records of past executions, or \emph{traces},
into a reusable program. In such a \emph{workflow}, routine operations
execute directly and calls to the model are reserved for decisions or
values that depend on the request. Previous work has reported reductions
in both inference cost and execution time when the compiler receives
successful traces of the same task \citep{Carrasco2026compiling}.

In practice, however, an execution log may interleave instances of several
recurring tasks with one-off requests and failed attempts. Before
compilation, it is therefore necessary to identify which traces describe
the same procedure. We refer to the set of requests that share a procedure
as a \emph{task family}. Similarity in the wording of two requests or in
the tools they invoke provides evidence of a shared procedure, but either
can be misleading.

For example, consider two requests to a music service. The first asks
the agent to follow all artists in a genre. The second restricts the
selection to artists with at least 25 followers. Both involve searching
the same catalog and calling the same API. A workflow compiled from both
traces could accommodate the difference by checking whether the request
specifies a threshold. If it always tries to extract a number, however,
it will fail on the first request. The accuracy of the workflow thus
depends both on the examples in the cluster and on how the compiler
interprets their differences.

Recent systems mine procedures from noisy traces, cluster subtasks or
promote repeated behavior into reusable workflows
\citep{Yadouni2026tracecompiler,Guo2026skill,Malik2026progressive}.
These systems differ in the information they extract from traces, the
way they group them and the programs they generate. Consequently,
comparing their execution results alone cannot establish which information
helps identify a task family or how much the quality of the grouping
matters after compilation.

To examine these questions, this study uses AppWorld, where known task
templates provide a reference for clustering and application tests assess
the effects of executing each workflow. The study addresses three research
questions.

\begin{description}
\item[\textbf{RQ1:}] Which information in an agent trace is most useful for identifying
recurring task families?

\item[\textbf{RQ2:}] How does discovering task families affect the coverage and
accuracy of compiled workflows?

\item[\textbf{RQ3:}] Can clustering quality predict the accuracy of compiled workflows?
\end{description}

For RQ1, the study varies the information available to each clustering
algorithm while holding the traces fixed. For RQ2 and RQ3, it evaluates
workflows compiled from selected groupings on previously unseen instances.
Measuring both the proportion of families that receive a workflow and the
pass rate on those families distinguishes two sources of lost utility.
A discovery method may overlook a recurring task altogether, or it may
provide examples from which the compiler produces an unreliable program.

The remainder of the paper is organized as follows.
Section~\ref{sec:background} describes the transition from traces to
workflows. Section~\ref{sec:setup} presents the study design and
Section~\ref{sec:results} reports the results. Section~\ref{sec:discussion}
discusses their implications and threats to validity.
Section~\ref{sec:related} relates the findings to prior work, and
Section~\ref{sec:conclusion} concludes with directions for future research.

\section{Background on Agent Traces and Compiled Workflows}
\label{sec:background}
\begin{figure*}[t]
\centering
\includegraphics[width=\linewidth]{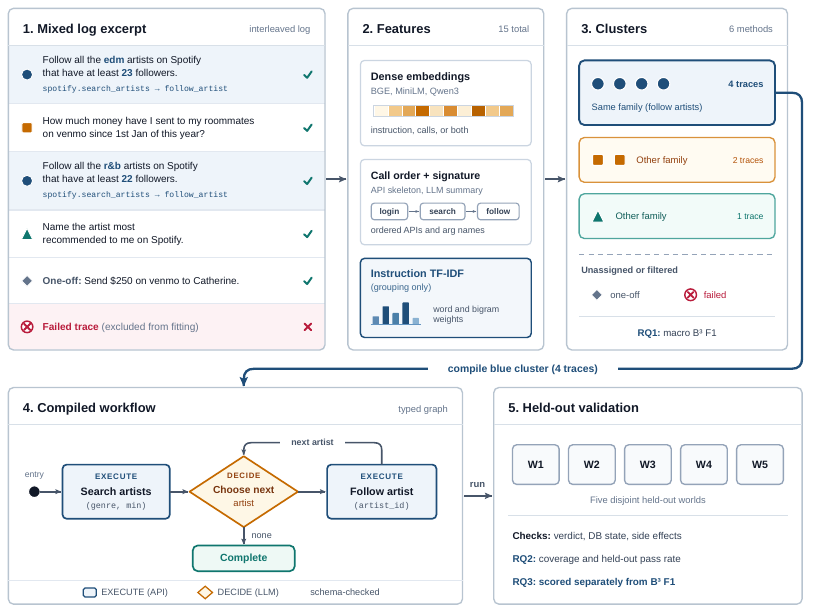}
\caption{From a mixed log to a workflow. Two requests in the excerpt belong
to the four-trace cluster shown in blue. The compiler builds a workflow from
the cluster, and we test it in five held-out environments. We evaluated
TF-IDF only for grouping.}
\label{fig:pipeline}
\end{figure*}

The distinction between discovering a task and compiling its procedure
is central to the evaluation. Figure~\ref{fig:pipeline} illustrates both
steps using the music service example introduced above.

A \emph{trace} records the user's instruction, the sequence of tool calls,
their arguments and results, and the final task verdict. Figure~\ref{fig:pipeline}
shows two requests to follow artists. Changing the genre or the minimum
follower count changes the arguments to the procedure. Removing the minimum
altogether may change which steps the procedure needs.

A discovery method represents each trace using information such as the words
in the instruction or the order of API calls. It then groups similar traces
into candidate families. An open-set method can leave traces unassigned as
noise. A closed-set method assigns every trace to a cluster, so a one-off
request may enter a group of otherwise similar examples.

The compiler takes the examples in a cluster and produces a typed workflow
\citep{Carrasco2026compiling}. The workflow is a directed graph with one entry
point. Each node reads values from the request or from earlier nodes and
stores its result under a name. An \textsc{execute} node performs a
deterministic operation, such as searching the catalog, and checks its
postcondition. A \textsc{decide} node asks the model to choose from a declared
set, such as the artists returned by a search. A \textsc{generate} node
produces a value, such as a message, whose form is checked against a schema.
Only declared choices can determine a route through the graph.

Nodes execute sequentially. A loop can visit each artist in turn, choosing
whom to follow until the list is exhausted. Before execution, the runtime
checks the graph and its bundled operations against the workflow schema.
A valid graph can still implement the wrong procedure. Testing it on new
requests lets us observe the consequences of that error.

\section{Study Design}
\label{sec:setup}
The study separates two decisions in task discovery. The first is which
information to retain from an execution trace. The second is how to group
traces given that information. To isolate their contributions, the
representation study crosses each representation with each clustering
algorithm on the same logs (RQ1). The execution study follows selected
configurations through compilation and testing (RQ2 and RQ3).
The two studies share a benchmark and a pool of traces, but only the
second measures the behavior of executable programs.

\subsection{Benchmark and log construction}

AppWorld provides stateful applications and programmatic tests of task
completion \citep{Trivedi2024appworld}. We used \MetricFullCompensatingClusters{}
recurring families. Each family corresponds to a task template whose instances
vary, for example, in the entities or dates they mention. Each has six
development instances and five test instances. The test instances use
database snapshots disjoint from those used to collect traces.

We required at least three successful development traces to attempt discovery
for a family. Two families had only zero and two successes, respectively.
From each of the remaining 28 families we selected four traces, including
one failed attempt where available. This yielded
\M{group-l28-recurring-traces} recurring traces. We kept the failed traces in
the log so that we could test the effect of filtering them out.

To simulate one-off requests, we drew one instance from each of 180 other
families. We added the first 28, 75 or 168 entries from this pool to the
same recurring traces. We denote the target fraction of one-off entries
by $\rho$, giving three settings of approximately 20\%, 40\% and 60\%.
The reference methods had access to all 30 recurring families.

\subsection{Information in a trace and choice of clustering algorithm}
\label{sec:grouping-methods}

The traces were collected with DeepSeek V4.1 Flash through OpenCode Go
using high reasoning effort and the provider's default sampling settings.
The representation study varies the information available to the clustering
algorithm along the rows of Table~\ref{tab:design}. At one extreme, the
algorithm sees only what the user asked for. At the other, it can also
inspect how the agent attempted the task. Representations based solely
on execution allow us to examine whether the procedure can be recovered
without the wording of the request.

\begin{table*}[tbp]
\centering\small
\caption{The two dimensions of the representation study. Each of the 15
representations was evaluated with every algorithm in the second panel
at each of three proportions of one-off requests.}
\label{tab:design}
\begin{tabular}{@{}p{.29\linewidth}p{.60\linewidth}@{}}
\toprule
Trace information & Representation \\
\midrule
Instruction & Word and word-pair TF-IDF, BGE, MiniLM, Qwen3 \\
Tool calls & API names, ordered calls, call skeleton, BGE, MiniLM, Qwen3 \\
Instruction and calls & BGE, MiniLM, Qwen3 \\
Model description & Structured signature alone or combined with the call skeleton \\
\midrule
Clustering principle & Algorithm \\
\midrule
Hierarchical & Average linkage, complete linkage \\
Density & DBSCAN, HDBSCAN \\
Connectivity & Connected components of a distance-threshold graph \\
Centroid & $k$-means with a specified number of clusters \\
\bottomrule
\end{tabular}
\end{table*}

The lexical representation weights words and adjacent word pairs by
term frequency--inverse document frequency (TF-IDF). For tool calls,
successive representations retain the API names alone, their order, or
a call skeleton that also records argument names. The model-generated
signature describes the execution in a common structured form
(temperature 0.3, top-$p=1.0$). The hybrid gives equal weight to the
signature and the skeleton.

The embedding comparison holds the encoder fixed while changing its
input. Each of BGE, MiniLM and Qwen3 encodes the instruction, a sequence
of API names and argument keys without values, and the concatenation of
these texts. Inputs are truncated at 512 tokens, which can omit late
calls. In this comparison, the lexical and structural vectors use TF-IDF fitted
only to the traces available for clustering. No representation includes task identifiers,
family labels or held-out outcomes.

For each representation, the first five algorithms in Table~\ref{tab:design}
determine the number of groups from the data. Parameter selection maximizes
the mean silhouette of assigned traces multiplied by the fraction assigned.
This penalizes solutions that form compact groups by discarding many
traces. In contrast, $k$-means receives the number of recurring families
in the log. It must still infer which traces belong together, including
where to place one-off requests. Clusters with fewer than three traces
are discarded for all six algorithms.

Crossing the two dimensions at three values of $\rho$ gives 270 settings
on the 28-family log, with failed traces excluded from fitting. To examine
the effect of this selection, we added four traces from each omitted family
and repeated the comparison with 30, 80 and 180 one-off requests, first
retaining all traces and then excluding failures from fitting. The
replication package provides the feature definitions, model revisions,
parameter grids and results for all 810 settings.

\subsection{From discovered groups to executable workflows}

The execution study compares four ways to form the groups supplied to the
compiler. Two use BGE instruction embeddings, paired with either average
linkage or closed-set $k$-means. The other two use cosine similarity between
call skeletons or density clustering of hybrid signatures. Here $k$-means
receives the benchmark count of 30, even though only 28 families were
eligible for discovery. The remaining methods can leave traces unassigned. Failed traces are
excluded from clustering unless explicitly retained by a control.

At $\rho=0.4$, we clustered each log once and compiled the resulting
groups with three seeds. At $\rho=0.2$ and $0.6$, we evaluated the same
configurations except average linkage, using one compiler seed.
Two controls varied the admission of examples for structural cosine
clustering. One retained failed traces and the other required a
successful trial compilation.

Three references establish how much accuracy is attainable when different
parts of the procedure are bypassed. Oracle grouping supplies traces with
their true family membership and uses three compiler seeds. A single-trace
baseline uses one example per workflow. The full agent solves each
held-out task directly. The baseline, controls and full agent each use
one run per task.

\subsection{Assigning and testing workflows}

A cluster contains development traces, whereas the tests describe new
requests. Linking the two requires a rule for deciding which tests to
run against each workflow. For evaluation we assigned each cluster to its most frequent recurring family using known labels.
We broke ties by family identifier in lexicographic order and skipped
clusters with no recurring family. This assignment determines which five
held-out tasks the workflow receives. It does not test whether a system
could route a new request to the right workflow. Although several clusters
could in principle map to the same family, no compiled configuration had
duplicate observations for a task and compiler seed.

We checked that each workflow conformed to its schema and terminated within
the step budget. AppWorld's verdict, the change in database state and the
number of tests passed had to agree with the expected outcome. We also
checked for writes outside the set observed in successful oracle development
runs for that family. Such a write can invalidate an otherwise successful
run \citep{Abrich2026finding}. We applied the same check to the full agent
using its recorded writes. Unless stated otherwise, a pass requires both
the native verifier and the side-effect check.

\subsection{Measures and comparisons}

The analysis follows a request from its placement in a cluster to its
execution on a new database state. A clustering error can affect either
the availability of a workflow or its behavior once invoked. We measure
these outcomes separately.

To quantify the recovery of each family, we use B-cubed F1. For each trace, B-cubed precision is the fraction
of its cluster that belongs to its true family. Recall is the fraction of
that family in the cluster. We compute their harmonic mean for each trace
and average within families. The representation study uses macro
B-cubed F1, which gives each recurring family equal weight. We separately report
F1 for detecting one-off requests.

The execution study treated all one-off requests as one reference class
and all traces labeled as noise as one predicted class. This convention
rewards grouping unrelated requests together if all are one-offs. In the
representation study each one-off request forms its own reference class,
and each unassigned trace forms its own predicted class. A failed trace
excluded from fitting remains in the evaluation as unassigned.
\emph{Contamination} is the fraction of a cluster outside its most frequent
recurring family, including any one-off requests.

A family can lose all its traces to clusters dominated by other
families. It then receives no workflow, even if a program assigned to
another family could handle its requests. Conversely, a single cluster
dominated by the family suffices for coverage even if some of its traces
are misplaced. Coverage is the number of the 30 families
that receive a workflow. We average held-out pass rates within each family
and then across covered families to obtain the conditional pass rate.
For a coverage-adjusted rate, we give uncovered families a score of zero.
To estimate the benefit of perfect routing, we instead substitute the full
agent's observed rate for each uncovered family.

To assess whether better groups yield more accurate workflows, we compute Spearman correlations across
family--configuration combinations with both a grouping score and a compiled
outcome, using the execution study convention. We also compare configurations
in pairs. For each configuration we average whole-log B-cubed F1 across the
three proportions and pass rate across the settings we compiled. A reversal
occurs when the two measures favor different configurations. We exclude
ties on either measure.

For matched comparisons we restrict both methods to the same families.
We average compiler seeds per task before comparing workflows with the
agent's one run. Since tasks and seeds within a family share a procedure,
we resample whole families together for 95\% confidence intervals
(10,000 family-block bootstrap samples, seed 20261214)
\citep{Efron1993bootstrap,Nadeau2003inference}.

The replication package also reports paired comparisons of structural
and textual representations and of open-set and closed-set methods.
These use sign-flip permutations for grouping and paired bootstrap samples
for execution. The set of 13 comparisons for Holm's correction
\citep{Holm1979} was defined after examining the data. The representation
study, matched-family comparisons and the following sensitivity analysis
are exploratory.

\subsection{Sensitivity to the interpretation of model responses}

A workflow that asks the model to select an artist may expect an identifier
and receive the identifier followed by the artist's name. Strict matching
rejects that response even if the intended choice is unambiguous. To assess
how much this behavior affects accuracy, we allowed a leading identifier
or a complete token to identify a unique candidate. Missing and ambiguous
matches still counted as failures.

To check replay fidelity \citep{Liu2026replay}, we examined
70 deterministic passing controls across eight configurations and 14
settings. All reproduced the recorded traces, verdicts and writes.
Affected runs reused their recorded responses until a new model call was
necessary. Those calls used DeepSeek V4.1 Flash via OpenCode Go with
streaming, strict JSON parsing and no JSON response mode. The main
estimates use strict matching throughout.

\section{Results}
\label{sec:results}
A discovery method can separate recurring requests from one-off tasks
and still provide the compiler with examples that lead to an incorrect
program. We first examine how the information in a trace affects the
recovery of task families. We then follow the selected groups through
compilation, accounting for families that receive no workflow. Finally,
we compare the rankings obtained from grouping and execution and estimate
how often a workflow would have to run to recover its compilation cost.

\subsection{Which information in an agent trace is most useful for identifying recurring task families?}
\label{sec:rq1}

\begin{figure*}[tbp]
\centering
\includegraphics[width=\textwidth]{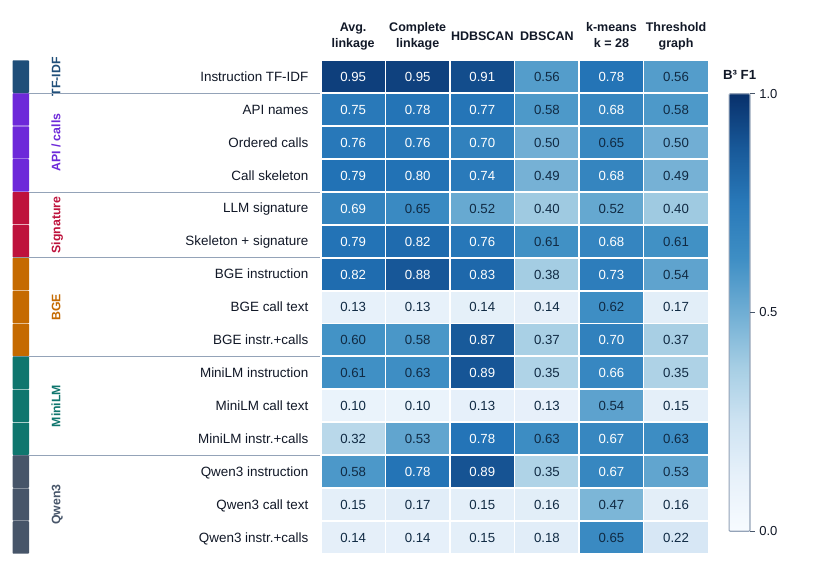}
\caption{Mean macro B-cubed F1 for the 28 recurring families, averaged
over the three proportions of one-off tasks. The $k$-means baseline receives the
number of recurring families ($k=28$), but no labels. Its score can fall
below one because it may merge families, split them or assign one-off
requests to their clusters.}
\label{fig:grouping-heatmap}
\end{figure*}

The strongest clue to the task family was often in the request itself.
Across six clustering algorithms and three proportions of one-off tasks,
TF-IDF over the instruction achieved the highest mean macro B-cubed F1
(\M{group-tfidf-mean-b3}). The next two representations were the hybrid of
call structure and signature (\M{group-hybrid-mean-b3}) and BGE embeddings
of the instruction (\M{group-bge-inst-mean-b3}, Figure~\ref{fig:grouping-heatmap}).

With average linkage, TF-IDF scored \M{group-tfidf-avg-b3} at all three
proportions. When the proportion of one-off requests was $\rho=0.4$, its advantage over BGE was
\M{group-tfidf-vs-bge-rho0.4-delta-pp} percentage points (95\% CI
\M{group-tfidf-vs-bge-rho0.4-ci-lo} to \M{group-tfidf-vs-bge-rho0.4-ci-hi}).
The TF-IDF comparison assesses grouping alone. The execution study used
BGE for its instruction-based configurations.

One possible explanation for the high lexical score is that the log
contains repeated instructions. To examine this possibility, we separated
exact repetitions from variations on a common template.
Of the \M{group-fit-recurring-traces} recurring traces retained for fitting,
\M{group-distinct-instructions} had distinct instructions. No exact duplicate
crossed a family boundary. We examined the \M{group-full-distinct-families}
families with four different instructions, keeping the cluster assignments
from the full log. On this subset, TF-IDF with average linkage scored
\M{group-tfidf-distinct4-b3} at every proportion. BGE scores ranged from
\M{group-bge-distinct4-rho0.2} to \M{group-bge-distinct4-rho0.4}.
Exact duplication therefore cannot fully explain the lexical result.

Four other families each lost a trace during filtering. Since excluded
traces still count in scoring, the highest attainable macro B-cubed F1
was \M{group-ceiling-b3}. TF-IDF with complete linkage reached this value
at $\rho=0.2$. Average linkage fell short in one additional family. It
grouped three identical requests to follow artists but set aside the
request to unfollow them. In the 30-family analysis, TF-IDF with average
linkage scored 0.996 with all traces included and 0.917 after excluding
failures from fitting at each proportion.

\begin{figure*}[tbp]
\centering
\includegraphics[width=\textwidth]{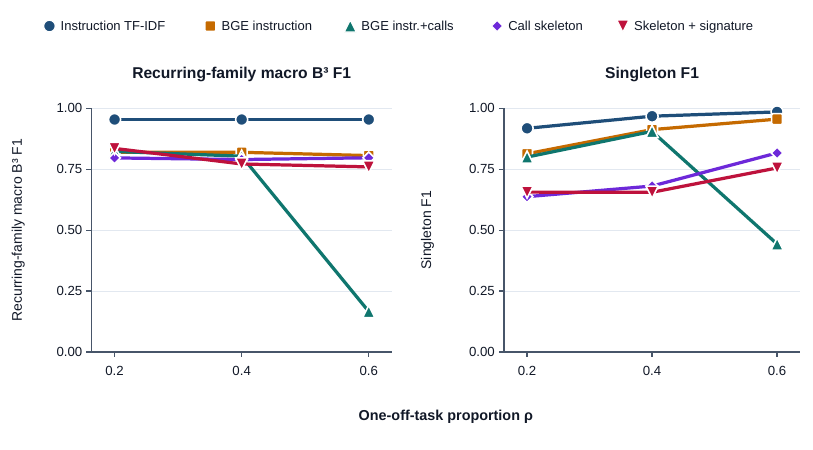}
\caption{Average linkage on the same 28 families. The left panel measures
recovery of recurring families and the right panel measures detection of
one-off requests. Each point uses the full log with a fraction $\rho$ of one-off requests.}
\label{fig:recovery-singletons}
\end{figure*}

The wording of a request reveals what the user wants, whereas the calls
record how the agent tried to achieve it. The distinction matters because
a call sequence may include operations shared across many tasks.
Embedding the call sequence alone gave mean scores of
\M{group-bge-calls-mean-b3} for BGE, \M{group-minilm-calls-mean-b3} for
MiniLM and \M{group-qwen-calls-mean-b3} for Qwen. Even when the instruction
was present, appending calls could hurt recovery. At $\rho=0.6$, BGE with
average linkage fell to \M{group-bge-combined-avg-rho0.6-b3} when it
embedded the combined text (Figure~\ref{fig:recovery-singletons}).

Figure~\ref{fig:recovery-singletons} separates two effects of increasing
the fraction of one-off requests, $\rho$. With TF-IDF, recovery of recurring
families remained constant while F1 for identifying one-off requests rose
from 0.918 to 0.985. With BGE applied to the combined text, increasing
$\rho$ from 0.4 to 0.6 reduced both family recovery (0.804 to 0.166) and
one-off detection (0.905 to 0.443). The deterioration therefore extended
to the grouping of requests that actually recurred.

The paired comparisons reported in the replication package gave no evidence
that the structural methods improved on BGE density clustering. The hybrid
also trailed the best of three baselines selected separately for each family.
Comparing the hybrid directly with its components under the same clustering
algorithm gives a more specific result. Adding the skeleton improved on
the signature alone in all \M{group-h1b-contrasts} combinations of algorithm
and one-off proportion. Adding the signature improved on the skeleton in
\M{group-h1b-skeleton-positive} of those combinations. The hybrid beat BGE
instruction embeddings in only \M{group-h1b-bge-positive}.

Two features of the comparison affect how we interpret Figure~\ref{fig:grouping-heatmap}.
First, DBSCAN with a minimum sample count of two gives the same connected
components as the threshold graph at the same distance cutoff. The methods
agreed on all metrics in \M{group-dbscan-redundant-l28} of
\M{group-dbscan-pairs-l28} comparisons. Second, maximizing the silhouette
objective sometimes selected poor settings. HDBSCAN scored
\M{group-selected-hdbscan-l28} on average with this procedure, compared with
\M{group-fixed-hdbscan-l28} with fixed settings.

\begin{answerbox}
\textbf{Answer to RQ1.} TF-IDF over instructions gave the best average
family recovery on AppWorld. Call structure helped when paired with
a language-model signature. Embedding the calls directly worked poorly.
\end{answerbox}

\subsection{How does discovering task families affect the coverage and accuracy of compiled workflows?}
\label{sec:rq2}

\begin{figure*}[t]
\centering
\includegraphics[width=\textwidth]{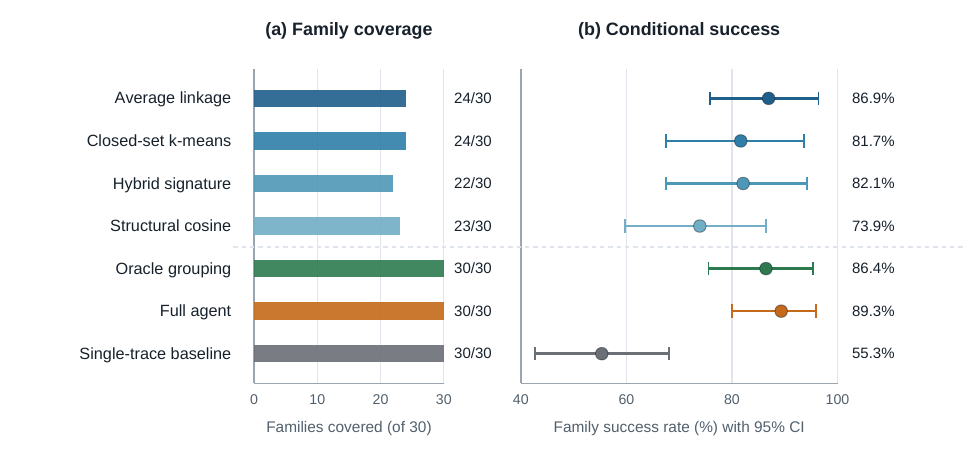}
\caption{How many families received workflows and how often did they pass?
Panel (a) uses all 30 families. Panel (b) averages pass rates over the
families each method covered, with family-block 95\% confidence intervals.
The discovery methods used $\rho=0.4$.}
\label{fig:coverage-conditional}
\end{figure*}

With 40\% one-off requests ($\rho=0.4$), the four discovery methods covered
\D{disc-cov-min}--\D{disc-cov-max} of 30 families
(Figure~\ref{fig:coverage-conditional}). Two families had already dropped
out because they had too few successful development traces. Even with
perfect grouping, therefore, discovery could have covered at most 28.

Consider average linkage over BGE instruction embeddings. On its 24
families, its workflows passed \M{T4-avg-linkage-support-floor-rho-0.4-heldout-pass-rate}
held-out runs. Giving the compiler the true family labels yielded
\D{orig-avg-t3-right-pct} on those same families. The difference was
\D{orig-avg-t3} percentage points (95\% CI \D{orig-lo-avg-t3} to
\D{orig-hi-avg-t3}). Against the full agent, which passed
\D{orig-avg-full-right-pct} of tasks on these families, the difference was
\D{orig-avg-full} points (95\% CI \D{orig-lo-avg-full} to \D{orig-hi-avg-full}).

The six uncovered families change the picture. Counting their tasks as
failures gives average linkage a coverage-adjusted pass rate of
\D{adj-avg04}. If we could identify those requests perfectly and send
them to the full agent, the rate would rise to \D{fallback-avg04}.
This simulation uses the agent's \D{fallback-t7tasks} observed runs on the
six families, giving each family the same weight as a covered family.
Across all four methods, this full-agent fallback yielded
\D{disc-fallback-min}--\D{disc-fallback-max}. Running the agent on
all 30 families yielded \D{cond-full} (Table~\ref{tab:passrates}).

Equal coverage can conceal a difference in the families selected.
Average linkage and $k$-means each covered 24 families, but only
\D{n-avgkm-23} were common to both. On these families, average linkage
minus closed-set $k$-means was \D{orig-avgkm-23} percentage points.
Restricting the comparison to the \D{n-avgkm-19} families covered by all
four methods reversed the order (\D{orig-avgkm-19} points).
Both 95\% intervals include zero
(\D{orig-lo-avgkm-23} to \D{orig-hi-avgkm-23} and
\D{orig-lo-avgkm-19} to \D{orig-hi-avgkm-19} points, respectively). The point estimates
show how the choice of families can change a ranking.

As one-off requests become more common, a method that can leave traces
unassigned might be expected to gain an advantage.
The open-set hybrid did not outperform closed-set $k$-means at any
proportion. We also found no clear increase in its relative advantage
as one-off tasks became more common.
This comparison changes both the representation and the clustering
algorithm. When we held BGE instruction embeddings fixed, density
clustering outperformed $k$-means on grouping after multiplicity correction
only at $\rho=0.6$. We did not compile the BGE density clusters.

\begin{table*}[tbp]
\centering\small
\caption{How uncovered families affect accuracy at 40\% one-off requests.
Conditional rates use the covered families alone. Adjusted rates assign
zero to uncovered families. Fallback substitutes the full agent's observed
rate on those families, assuming perfect routing.}
\label{tab:passrates}
\begin{tabular}{@{}lrrrr@{}}
\toprule
Method & Families & Conditional & Adjusted & Fallback \\
\midrule
Average linkage & \D{cov-avg04} & \D{cond-avg04} & \D{adj-avg04} & \D{fallback-avg04} \\
Closed-set $k$-means & \D{cov-kmeans04} & \D{cond-kmeans04} & \D{adj-kmeans04} & \D{fallback-kmeans04} \\
Hybrid signature & \D{cov-hybrid04} & \D{cond-hybrid04} & \D{adj-hybrid04} & \D{fallback-hybrid04} \\
Structural cosine & \D{cov-struct04} & \D{cond-struct04} & \D{adj-struct04} & \D{fallback-struct04} \\
\bottomrule
\end{tabular}
\end{table*}

The evaluation also reveals how the runtime can affect a comparison.
Strict matching rejected \D{cont-total-strict-failures} responses.
Allowing unambiguous identifiers recovered \D{cont-total-strengthened}
runs that passed both checks. For average linkage the pass rate rose from
\D{cond-avg04} to \D{cont-cond-avg04}, compared with
\D{cont-avg-t3-right-pct} for oracle grouping on the same families.
The replication package details this sensitivity analysis, including
the \D{cont-initial-model-dependent} runs that required fresh responses.

\label{sec:baselines}
The reference methods illustrate the trade-off between coverage and
accuracy. Compiling a single trace per workflow covered every family but yielded a
pass rate of just \D{cond-single}. For structural cosine clustering, keeping
failed traces or requiring a successful trial compilation changed the rate
little. The differences relative to these controls were
\M{contrast-T4-structural-vs-T8-no-filter-mean-delta} and
\M{contrast-T4-structural-vs-T9-compilability-mean-delta}, respectively,
with family-level intervals spanning zero. The controls differed in how
they recorded writes, limiting comparisons of side effects.

For the full agent, all \M{T7-full-agent-damage-events} flagged writes
occurred in \M{T7-full-agent-damage-runs} runs that had already failed
the native verifier. Applying the side-effect check left its pass rate at
\M{T7-full-agent-strengthened-heldout-pass-rate}.

\begin{answerbox}
\textbf{Answer to RQ2.} With 40\% one-off requests, discovery produced
workflows for 22--24 of 30 families. On the 24 families covered by BGE
with average linkage, workflows passed \D{cond-avg04} of runs, compared
with \D{orig-avg-t3-right-pct} under oracle grouping.
\end{answerbox}

\subsection{Can clustering quality predict the accuracy of compiled workflows?}
\label{sec:rq3}

\begin{figure*}[t]
\centering
\includegraphics[width=\textwidth]{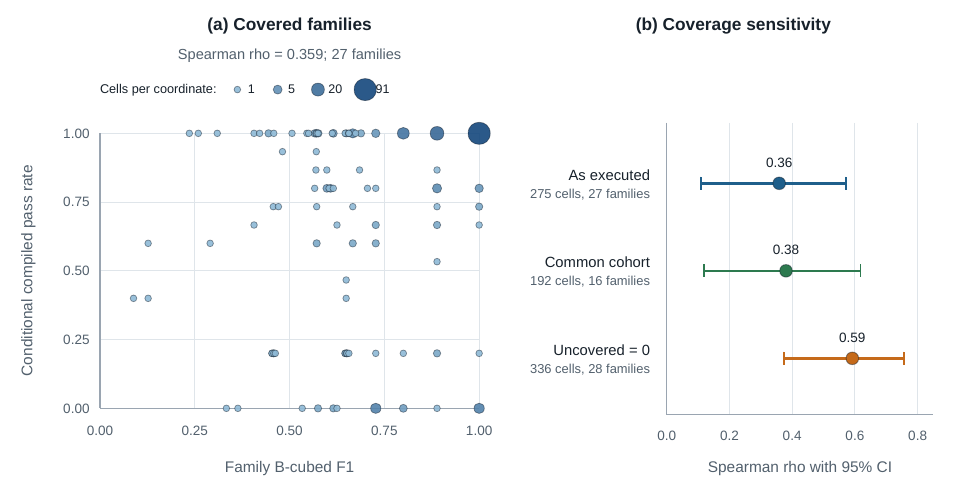}
\caption{Per-family grouping quality (B-cubed F1, horizontal axis) versus conditional compiled pass rate (vertical axis).
Larger, darker circles represent more observations at the same coordinates.
Panel (b) shows Spearman correlations and 95\% intervals for the observed
families, the families shared across settings, and all eligible families
with uncovered cases scored as zero.}
\label{fig:h3-relationship}
\end{figure*}

Figure~\ref{fig:h3-relationship} shows why a grouping score alone is a poor
basis for choosing a workflow. Even among families with perfect grouping
scores, some workflows passed every test and others failed every test.
Across \M{H3-n-cells} observations from 27 families, Spearman's rank
correlation was \M{H3-spearman-rho} (95\% CI \M{H3-spearman-ci-lo} to
\M{H3-spearman-ci-hi}). The data support a positive association but leave
considerable uncertainty about its strength.

The estimate changed little when we restricted the analysis to the
\D{h3-common-fam} families covered in every setting
(\D{h3-common-rho}, 95\% CI \D{h3-common-lo} to \D{h3-common-hi}).
Giving uncovered families a score of zero raised the correlation to
\D{h3-covadj-rho} (\D{h3-covadj-lo} to \D{h3-covadj-hi}) across all
28 eligible families. This last analysis asks whether a family receives a
working workflow at all. The other two ask how well a workflow performs
once it exists.

Clusters containing traces from other families tended to yield lower
pass rates (Spearman \M{prereg-H3-contam-rho}, 95\% CI
\M{prereg-H3-contam-ci-lo} to \M{prereg-H3-contam-ci-hi}). On the common
families, the interval included zero (\D{h3-contam-common-rho}, 95\% CI
\D{h3-contam-common-lo} to \D{h3-contam-common-hi}).

At the configuration level, grouping and execution scores disagreed on
\D{b3flips-orig} comparable pairs. Four disagreements involved closed-set
$k$-means. Two involved differences of less than 0.001 in mean B-cubed F1.
Changing the families used to evaluate a pair can also reverse the order
of its pass rates, as the comparison in Section~\ref{sec:rq2} illustrates.
In that comparison the measure stays fixed and the set of families changes.

After the runtime correction, the correlation between grouping and
conditional pass rate was \D{cont-h3-base-rho}
(95\% CI \D{cont-h3-base-lo} to \D{cont-h3-base-hi}).
The coverage-adjusted estimate was \D{cont-h3-covadj-rho}.
The number of ranking disagreements remained \D{b3flips-cont}.

\begin{answerbox}
\textbf{Answer to RQ3.} Better grouping was associated with higher pass
rates, but the two scores ranked six of fourteen pairs differently.
Selecting a method by grouping quality alone can therefore favor a
workflow that fails more often.
\end{answerbox}

\subsection{How many repetitions recover the cost of compilation?}
\label{sec:cost}
For package $p$, let $C^{\mathrm{compile}}_p$ denote its compilation cost.
We estimated the mean token costs of the agent and the workflow on the
same held-out tasks. If the per-run saving $s_p$ is positive, the number
of executions needed to recover the compilation cost is
\[
  B_p = \frac{C^{\mathrm{compile}}_p}{s_p}, \qquad
  s_p = \bar c^{\mathrm{agent}}_p - \bar c^{\mathrm{compiled}}_p .
\]
This estimate assumes stable token prices and task mix, with no trace-collection,
engineering or validation overhead. To credit savings only on successful
runs, we multiply $s_p$ by the observed pass rate $q_p$. The resulting
break-even count is $B_p/q_p$. A zero-pass package has no finite quality-adjusted break-even.

Across \D{econ-all-packages} packages, \D{econ-zero-all} never passed a
held-out task. Among the \D{econ-focus-packages} packages produced by
average linkage at $\rho=0.4$, \D{econ-zero-focus} never passed. For the
remaining \D{econ-focus-pass-packages}, the median was
\D{econ-qual-median} executions under the first calculation and
\D{econ-success-median} when we credited only successful runs.
The aggregate ledger and the per-package records differ slightly, so
these are approximate costs based on the recorded token usage.

\begin{figure*}[tbp]
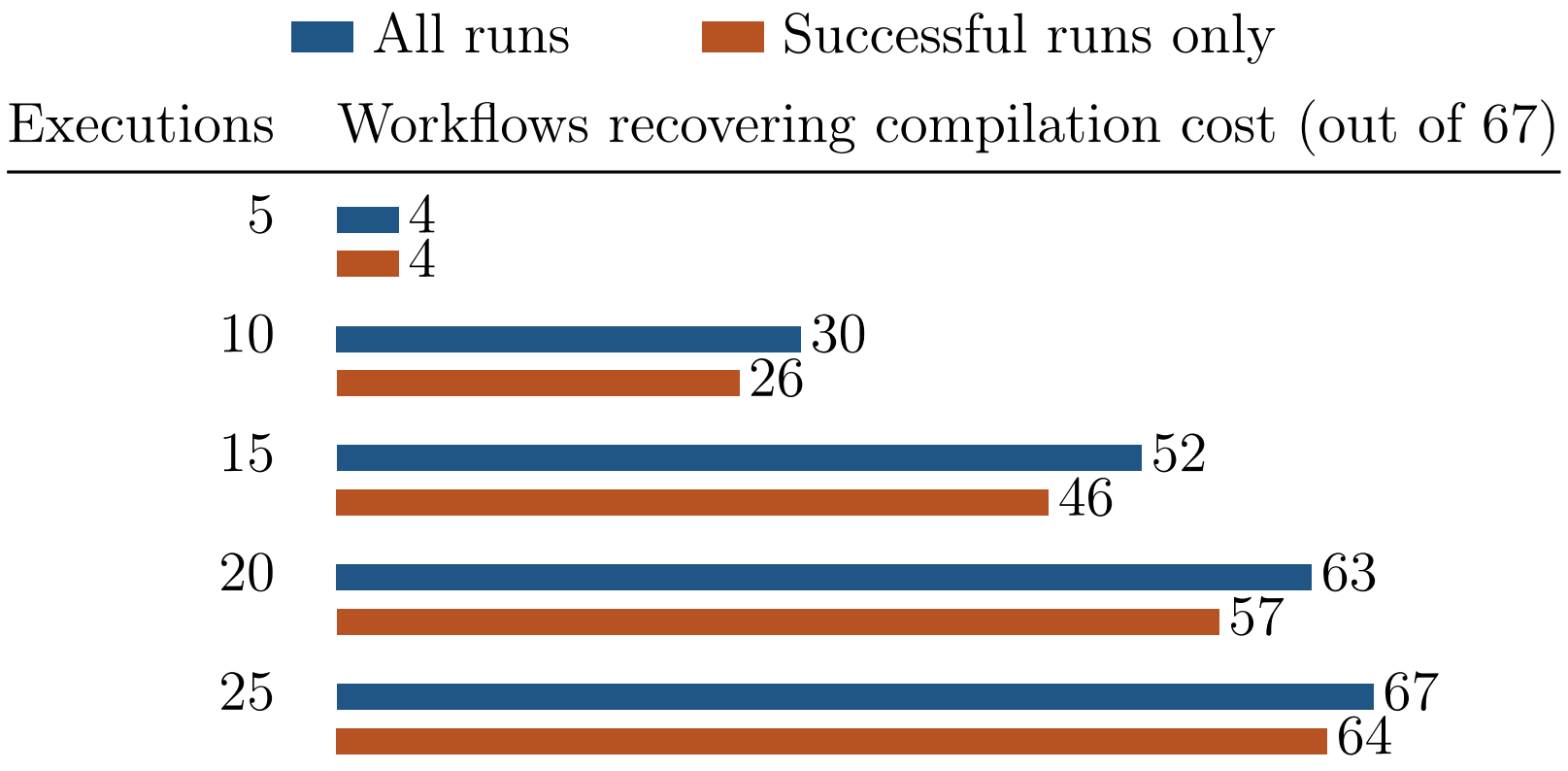

\centering\small
\definecolor{allruns}{HTML}{205685}
\definecolor{passruns}{HTML}{B75222}
\newcommand{\paybar}[2]{\textcolor{#1}{\rule{\dimexpr 3pt*#2\relax}{5pt}}\,#2}
\newcommand{\payrow}[3]{#1 & \paybar{allruns}{#2} \\[-3pt]
                         & \paybar{passruns}{#3} \\[3pt]}
\textcolor{allruns}{\rule{12pt}{6pt}} All runs \qquad
\textcolor{passruns}{\rule{12pt}{6pt}} Successful runs only\par\medskip
\begin{tabular}{@{}rl@{}}
Executions & Workflows recovering compilation cost (out of 67)\\
\midrule
\payrow{5}{4}{4}
\payrow{10}{30}{26}
\payrow{15}{52}{46}
\payrow{20}{63}{57}
\payrow{25}{67}{64}
\end{tabular}
\caption{Estimated payback for average linkage at $\rho=0.4$. Each pair
counts workflows whose estimated break-even point is at most the indicated
number of executions. The upper bar credits savings on every run, the
lower bar only on successful runs. Five workflows that never passed are
excluded from both series.}
\label{fig:payback}
\end{figure*}

Figure~\ref{fig:payback} shows how the expected frequency of a task
changes this assessment. After ten executions, 30 of the 67 workflows
would recover their compilation costs at the observed mean saving.
After twenty, this number rises to 63. Crediting savings only on
successful runs reduces the latter count to 57.

\section{Discussion}
\label{sec:discussion}
The advantage of lexical features on AppWorld raises a question about
how far the finding extends to less structured logs. To interpret the execution
results, it is useful to examine what happens when two similar requests
differ in a condition that changes the procedure.

\subsection{Why the instruction was informative}

In AppWorld, two requests from the same template can differ in genre,
date or account name while sharing nearly every other word. The mean
Jaccard similarity of instruction tokens was \M{group-lex-within} within
families and \M{group-lex-across} across families. A representation that
preserves the shared phrases can therefore distinguish many families
without inspecting a single API call. The result on families with four
distinct instructions shows that even without verbatim repetition, there
was enough common wording for TF-IDF to recover the groups.

Execution adds detail, but much of that detail serves a different purpose.
Looking up API documentation and signing in, for example, can appear in
traces of many unrelated tasks. Conversely, two attempts at the same task
can take different paths if one needs a retry. The small separation between
within-family and across-family similarities for embedded calls is consistent
with this explanation. We did not isolate the effect of individual operations,
and the encoder can truncate long sequences. The stronger performance of
structural features suggests that how we represent the calls matters.

These observations give a reason to try a lexical baseline when requests
come from forms or templates. They leave open what happens when different
users describe the same task in their own words. Even the instructions
that differed in our study came from the same generator.

\subsection{How a grouping error becomes a workflow failure}
\label{sec:disc-failures}

The music example in Section~\ref{sec:intro} illustrates what a grouping
score misses. Structural cosine clustering placed requests with and without
a minimum follower count in one cluster. One compiled workflow tried to
extract a number from every request. On an instruction that specified only
a genre, the extraction failed before the workflow could follow any artists.

A workflow with a branch for requests that omit the threshold could
in principle serve both families. The evaluation assigns each workflow
to a single family and tests it only on instances of that family.
Consequently, it cannot establish whether the same program would also
serve the other family. A test of such reuse would have to exercise
both branches on held-out requests from both families.

The cluster was identical across all three compiler seeds. The other two
workflows passed the same task, as did the workflow compiled from the
known family. The mixed cluster gave the compiler conflicting evidence
about whether a number was required. Only one of the three generated
programs made that requirement unconditional. In another case the hybrid
method grouped bill parsing with photo archiving. One compiler run
produced a parser for the wrong domain and another produced an incomplete
package.

A trace counts equally toward a grouping score whether it introduces a
harmless variation or a new precondition. A compiler can turn that
precondition into a check that every future request must pass. This helps
explain why the fraction of traces from other families tells us little
about which particular requests will fail. It also suggests a targeted
test for a candidate workflow. If a parameter appears in some examples
but is absent in others, try a held-out request of each kind.

\subsection{What to validate before deployment}
\label{sec:disc-costs}

A useful validation set includes requests for which discovery produced
no workflow. Otherwise a method can improve its reported accuracy simply
by leaving difficult families uncovered. Our fallback calculation gives
the system perfect knowledge of when to call the agent. A deployed
system would have to infer this from each new request, and it could send
an unfamiliar task to the wrong workflow.

For covered requests, a correct final state can conceal an unwanted
operation. In one refund task, a compiled workflow deleted the original
payment request before sending the refund. The native tests passed.
The extra check flagged the deletion because it was absent from the
allowed writes for that family. Investigating such a flag requires determining
whether the workflow did unnecessary work or the development
examples omitted a legitimate operation.

Finally, a workflow can recover its compilation cost in tokens while
consistently failing its task. The five average-linkage packages that
never passed a held-out run illustrate why the cost calculation in
Section~\ref{sec:cost} comes after validation. For a workflow that meets
the application's quality requirements, expected demand can be compared
with the estimated break-even count. That estimate changes with model
prices. Using the per-run prices from the compilation study
\citep{Carrasco2026compiling} and the mean compilation cost across packages
would give \D{econ-anchor} executions. Deployment estimates should therefore reflect local demand,
prices and validation costs.

\subsection{Threats to Validity}
\label{sec:threats}

We consider four threats to the interpretation of these results
\citep{Wohlin2024experimentation}.

\textbf{Construct validity.} We use a shared task template as evidence of a
shared procedure. Two instances may still require different branches.
The side-effect check can also reject legitimate writes that never occurred
in successful development runs. Our use of known labels to assign test
requests gives no estimate of routing accuracy.

\textbf{Internal validity.} Task identifiers visible to the compiler included
family prefixes in paths and an environment variable. We found no explicit
branch on those prefixes in the generated operations, but cannot rule out
their influence during compilation. We analyzed the records retained after infrastructure retries.
These include both direct DeepSeek and OpenCode Go calls, for which
identical serving conditions cannot be verified. The runtime correction used a different serving route and timing for
new calls, so its effect cannot be separated completely from variation in
model responses.

\textbf{Conclusion validity.} The number of compiler seeds, the families
covered and the fraction of one-off tasks varied together. Resampling
families accounts for repeated observations within a family but does not
remove these differences. The expanded set of statistical tests and the
supplementary comparisons were exploratory. The two grouping analyses also
score unassigned traces differently.

\textbf{External validity.} We studied one benchmark, one agent model family
and controlled mixtures of one-off requests. Production logs may have
less regular wording, uneven family sizes and different patterns of failure.

\section{Related Work}
\label{sec:related}
Discovering reusable procedures from agent logs draws on three lines of
research. Work on agent memory and compilation addresses what can be
reused from past executions. Trace clustering and process mining address
which executions belong together. Evaluating a compiled workflow connects
these problems because the consequences of a grouping decision become
observable when the program acts on a new request.

\subsection{Workflow compilation and skill induction}

Systems that reuse experience differ in what they expect to receive as
input. A compiler given several solutions to one task can concentrate on
which operations to retain. A system given a mixed log must also decide
which executions belong together. Table~\ref{tab:related-systems} compares
these starting points and the evidence each study reports.

\begin{table*}[t]
\centering\footnotesize
\setlength{\tabcolsep}{3.5pt}
\caption{How prior systems group traces, what they produce and how they are evaluated.}
\label{tab:related-systems}
\begin{tabular}{@{}p{0.17\textwidth}p{0.245\textwidth}p{0.215\textwidth}p{0.29\textwidth}@{}}
\toprule
System & Input and grouping & Output artifact & Evaluation and grouping scope \\
\midrule
\citet{Carrasco2026compiling} &
Successful traces already grouped by recurring task; no log-level grouping method. &
Typed workflow graph with EXECUTE, DECIDE and GENERATE nodes. &
Held-out AppWorld instances; cost and latency against the full agent; no representation-by-clusterer comparison or one-off/failure sweep. \\
TraceCompiler \citep{Yadouni2026tracecompiler} &
Noisy agent traces of an intent; behavioral clustering with a support floor sets low-support clusters aside. &
Executable, mostly deterministic typed workflow with auditable dependency evidence. &
Open corpora, dependency recovery and withheld execution; not a controlled comparison of trace representations or grouping quality versus compiled accuracy. \\
SKILL-DISCO \citep{Guo2026skill} &
Successful traces; subgoal-level operations are clustered into candidate procedural skills. &
Callable procedural skills synthesized as Python-like implementations and verified. &
ALFWorld and WebArena held-out task success and turns; no comparison of trace representations or noise sweep. \\
FlashScript \citep{Sabouri2026flashscript} &
A prior agent run and request template; no family discovery from an unlabeled mixed log. &
Neuro-symbolic program combining deterministic code with bounded LLM calls. &
Repeated, composite and unseen WorkBench tasks; consistency, accuracy and cost; not a family-discovery benchmark. \\
Progressive crystallization \citep{Malik2026progressive} &
Production cloud-network incident traces; evidence-based promotion and demotion lifecycle, not a controlled clustering benchmark. &
Deterministic or hybrid operational playbooks. &
Single production deployment over eight months; observational automation share, cost and safety; no controlled family-recovery comparison. \\
FlowScout \citep{Hao2026flowscout} &
Past queries, reference results and validated tool logs; mines a common coordination skeleton. &
Tool-integrated workflow graph with LLM nodes, tool-calling nodes and dependency edges. &
Four ToolBench domains; execution-guided graph search against PM4Py, ReAct and AFlow; starts from validated records rather than unlabeled family recovery. \\
\bottomrule
\end{tabular}
\end{table*}

The compiler evaluated by \citet{Carrasco2026compiling} starts with traces of a known recurring task. TraceCompiler clusters noisy executions
of an intent to identify recurring behavior \citep{Yadouni2026tracecompiler}.
SKILL-DISCO clusters operations at the level of subgoals
\citep{Guo2026skill}. When the log contains several intents, an additional
question arises. How does the representation of the same traces affect
both the recovery of task families and the usefulness of the groups for
compilation?

The unit of reuse also varies. ReAct and LLMCompiler organize reasoning
and tool calls during execution \citep{Yao2023react,Kim2024llmcompiler}.
Voyager, ExpeL and Agent Workflow Memory retain skills, insights or
workflows for later requests \citep{Wang2024voyager,Zhao2024expel,Wang2025awm}.
AgentReuse selects a cached plan using request intent \citep{Li2025plan}.
Other work learns skills from production traces or from human interaction
with graphical interfaces \citep{Kang2026mining,Huang2026work2skill}.
For a compiled program, reuse also depends on whether the operations and
preconditions inferred from earlier traces hold for a new request.

\subsection{Trace clustering and process discovery}

Process mining reconstructs behavior from event logs
\citep{vanderAalst2004workflow,vanderAalst2012manifesto}. Trace clustering
partitions those logs before discovery \citep{Song2009trace}. The resulting
groups can simplify the models produced by methods such as inductive and
fuzzy mining \citep{Leemans2013inductive,Guenther2007fuzzy}. Characteristics
of the log influence which discovery method works best
\citep{Maldonado2025shaining}. Studies of coding agents and computer use
likewise use traces to characterize behavior and infer task structure
\citep{Badertdinov2026interpreting,Jiang2026inducing}.

One-off requests complicate the choice of partition. Density-based methods
can leave isolated points unassigned, and the choice of neighborhood and
density threshold affects which traces remain
\citep{Ester1996dbscan,Ankerst1999optics,Campello2013hdbscan,Schubert2017dbscan}.
Measures of local outlier density and cluster validity help characterize
these decisions \citep{Breunig2000lof,Moulavi2014dbcv}. Yet an internal
score computed on assigned points can overlook the cost of rejecting
traces \citep{Beer2025internal}. That concern motivates separate
measurements of one-off detection and family coverage.

\subsection{Evaluating discovered workflows}

Partition measures such as the adjusted Rand index, V-measure and
B-cubed quantify agreement with reference labels
\citep{Hubert1985comparing,Rosenberg2007vmeasure,Amigo2009comparison}.
An executable workflow introduces a second criterion. Does the program
produce the requested change in a new environment? AppWorld and WorkArena
provide environments for testing agents on stateful tasks
\citep{Trivedi2024appworld,Drouin2024workarena}. Even a passing verdict
can miss unwanted changes, and replay depends on the state and randomness
of the environment \citep{Abrich2026finding,Liu2026replay}.

Following work on paired comparisons and rankings
\citep{Costa2026graphnetz}, this study examines how often the two criteria lead to
different choices. Comparisons of pass rates are restricted to shared families so that
a method's ability to recover a family can be distinguished from the
quality of the workflow it produces.

\section{Conclusion}
\label{sec:conclusion}
Compiling recurring tasks into workflows offers a way to reduce the
cost of repeatedly asking a language model to plan the same operations.
A prerequisite for compilation is a set of examples that describe the
procedure to be reused. In a log of unrelated requests and failed
attempts, finding these examples is itself a source of uncertainty.

This study examined that uncertainty on AppWorld by varying the
representation of execution traces and the algorithm used to cluster
them. A separate execution experiment assessed which task families
received a workflow and how often the resulting programs completed new
instances without unwanted changes to application state.

The wording of the request provided the strongest evidence of family
membership on average. Even when every instruction in a family was
distinct, a lexical representation could recover the common template.
The benefit of adding tool calls depended on how they were represented.
In particular, preserving the structure of the calls proved more useful
than embedding their textual descriptions alone.

The execution results qualify what can be inferred from these grouping
scores. A small change in the composition of a cluster may introduce a
condition that the compiler treats as mandatory. Conversely, a program
may accommodate differences between examples through a conditional
branch. Evaluating discovery therefore requires measuring family coverage
and testing the generated programs on instances that exercise those
differences.

An immediate direction for future work is to test how well lexical
representations generalize when different users describe the same task
in their own words. A further step is to integrate discovery and
compilation with a routing policy that decides, for each incoming
request, whether to invoke an existing workflow or delegate the task to
the full agent. Evaluating that policy end to end would establish how
routing errors, execution costs and the frequency of repeated requests
jointly determine the value of reuse.

\section*{Funding}
This work was supported by the Spanish Ministry of Science and Innovation
under the KOSMOS-UA project [PID2024-155363OB-C43] and by the Generalitat
Valenciana under the BALIDA-AA project [CIPROM/2024/13].

\section*{Data availability}
The replication package contains the data and analysis code for this study
(\url{https://doi.org/10.5281/zenodo.25499244}).

\section*{CRediT authorship contribution statement}
\textbf{Jorge García-Carrasco:} Conceptualization, Methodology, Software, Validation,
Investigation, Data curation, Writing -- original draft, Writing -- review \& editing,
Visualization.
\textbf{Alejandro Maté:} Supervision, Project administration, Conceptualization,
Writing -- review \& editing.
\textbf{Juan Trujillo:} Supervision, Project administration, Conceptualization,
Writing -- review \& editing.

\section*{Declaration of generative AI in scientific writing}
\label{sec:ai-disclosure}

The authors used OpenAI Codex for review, consistency checks and editing,
and DeepSeek and Mistral for drafting and revision. DeepSeek and Codex
also assisted with analysis and visualization code. The authors take full
responsibility for the manuscript.

\bibliographystyle{elsarticle-harv}
\bibliography{refs}

\end{document}